\documentclass[12pt]{llncs}
\usepackage{amsmath}
\usepackage{amssymb}
\usepackage{fullpage}
\usepackage[all]{xy}

\newcommand{\frametext}[2]
{
\noindent
\refstepcounter{figure}
\fbox
{ \parbox[t]{15cm}
{\vspace{-.10in} #1 \vspace{-.08in}}   }
{\vspace{-0.05in} \begin{center}{\small {Fig. \arabic{figure}.}\hspace{0.3cm}#2}\end{center}}
}

\newcommand{\lv}[1]{\langle#1|}
\newcommand{\rv}[1]{|#1\rangle}
\newcommand{\ip}[2]{\langle#1|#2\rangle}
\newcommand{\sper}{\rv{\hspace{-0.05in}\perp}}
\newcommand{\lper}{\lv{\perp\hspace{-0.05in}}}
\newcommand{\rper}{\rv{\hspace{-0.05in}\perp}}

\newcommand{\tr}{\operatorname{tr}}

\newcommand{\op}[1]{\rv{#1}\lv{#1}}
\newcommand{\opp}[2]{\rv{#1}\lv{#2}}

\newcommand{\remove}[1]{}
\newtheorem{fact}{Fact}
\usepackage{amsmath}

\usepackage[pdftex]{graphicx}

\begin{document}
\title{Quantum Authentication:  Security against Authentication and Verification Queries}
\author{Shaoquan Jiang}
\institute{School of Computer Science, University of Windsor, Windsor, ON, Canada}
\maketitle

\begin{abstract} 
We study the authentication of quantum message when a secret key is reused across multiple authentication instances and when an adversary can access  the verifier to verify his forgeries. We formulate a security model that explicitly captures multiple authentication queries and multiple verification queries, together with adversarial entanglement. The inclusion of multiple verification queries is essential: within our model, we construct a quantum authentication scheme that is secure in the absence of verification queries, but becomes completely insecure when multiple verification queries are permitted. This separation demonstrates that verification queries can fundamentally change the security of quantum authentication and should be explicitly incorporated into its security formulation. Within the proposed model, we develop an authentication framework, Auth-QFT-Auth, and prove its security. We further demonstrate the impact of key reuse on authentication security through a quantum polynomial-time attack on Clifford-based authentication under multiple authentication queries, without requiring verification queries. Our results reveal that the security of quantum authentication under key reuse can be undermined even in the absence of verification access.
\end{abstract}  

\section{Introduction}
As quantum communication technologies mature, ensuring the integrity and authenticity of transmitted quantum information has become a critical concern. In classical communication, message authentication codes (MACs) and digital signatures provide robust tools for detecting tampering and verifying sender identity. Authentication in the classical world has been extensively studied \cite{Can01,Can20,BCK98,CK01,SW08}. The quantum authentication is different. The unique properties of quantum information,  such as the no-cloning theorem and measurement disturbance, render classical techniques inadequate for quantum authentication. It requires different approaches of authentication.  Quantum message authentication schemes aim to protect quantum states transmitted over insecure channels, ensuring that the  modification of the state is either harmless  or detected. But before we can define any kind of security, we have to investigate what kind of adversarial power should be given. In this paper, we consider the setting where the adversary's state is entangled with the message to be authenticated. We also consider the authentication of multiple quantum messages with the same key.  In addition, we also allow an adversary to learn whether his  forgery of an authentication message is valid or not.

\subsection{Related Works}

Barnum et al. \cite{BCG+02} initiated the  study of quantum message  authentication. They formalized a security model that requires  a high fidelity between the sent message and the receiver decoded message. Oppenheim and Horodecki \cite{OH05} studied the key reuse issue. Hayden et al. \cite{HLM11} proved the universal composability \cite{Can01} of Barnum et al. \cite{BCG+02} which essentially implies the total authentication with key leakage in \cite{GYZ17}.   Portmann \cite{Portman17} further studied the full security of these protocols with key recycling in the universal composition model of Maurer and Renner \cite{MR11}. We stress that Barnum et al. \cite{BCG+02} and Garg et al. \cite{GYZ17} do not allow to authenticate multiple messages. The key reuse in \cite{OH05,Portman17} allows to further authenticate  messages but only under the assumption that no authentication has ever  failed. 
Boneh and Zhandry \cite{BZ13} studied the authentication model:  authentication  of $\ell$  messages should not allow an adversary to produce authentications of $\ell+1$ classical messages. This model is limited as it does not rule out the case where the adversary produces $\ell$ authentications that are not  identical to  the original authentications. Fehr and Salvail \cite{FS17} studied the authentication of classical messages with key reusability. As first observed by Bennett, Brassard and  Breidbart in 1982 \cite{BBB14} (used by celebrated BB84 protocol \cite{BB84} and also by Damg{\aa}rd et al. \cite{DPS05,DPS14} and  Fehr and Salvail \cite{FS17}),  if  the quantum message is not tampered by adversary, then we can reuse the key since the adversary does not learn anything about the key. Fehr and Salvail \cite{FS17} used the idea in \cite{BB84} to make the key reusable. But, for a failed execution, it requires an external procedure to share a new key if further authentication is needed.
Quantum message authentication in the sense of Barnum et al. \cite{BCG+02} implies the uncloneable encryption of Gottesman \cite{Gottes03}.  Aharonov et al. \cite{ABE10} proposed two authentication schemes provably secure in the model of Barnum et al. \cite{BCG+02}, using  a random Clifford operator and  random signed polynomial code \cite{ABO97} respectively. Broadbent et al. \cite{BGS13} proposed a new authentication method called trap code.  Broadbent and Wainewright \cite{BW16} studied  the simulation efficiency.
Garg et al. \cite{GYZ17} formalized the total  authentication security that requires an ideal adversary to simulate the real adversary, where the ideal adversary does not have an access to the register of the authentication message. They constructed a scheme from unitary $t$-design \cite{BHH12} with total authentication security. Dupuis et al. \cite{DNS12} studied the authentication model that is weaker than \cite{GYZ17}. Specifically, Dupuis et al. considered the reduction in the average over the secret key.  Haug et al. \cite{HB+25} proposed the quantum authentication from pseudo random unitary \cite{MH24} and $t$-design \cite{BHH12}.  Alagic and Majenz \cite{AM17} compared the results in \cite{DNS12} and \cite{GYZ17} and relaxed the condition of the authentication scheme in \cite{GYZ17} from unitary $8$-design to 2-design. Alagic et al. \cite{AMRS20} proposed a blind-unforgeability (BU) for MAC that avoids some attacks to   Boneh-Zhandry \cite{BZ13}. But they only consider the quantum authentication of  classical messages but with quantum signing oracle access that maps $\rv{m}_X\rv{0}_Y\mapsto   \rv{m}_X\rv{\mbox{MAC}'_k(m)}$, where $X$ is the query register, $Y$ is the tag register and $\mbox{MAC}'_k$ is the `blinded' MAC function. By the blinding filter, they guaranteed that the adversary forgery necessarily comes from a never signed classical message which is not implied in the Boneh-Zhandry model. Especially, the measurement attack in the computational basis  on a queried authentication is prevented. But their model did not consider a {\em quantum forgery} such as the authentication of a new  superposition of already signed non-blinded messages. 

Existing models do not directly capture the combination of multiple-message authentication, verification queries, and adversarial entanglement considered here.  They lie in the plus-one, or key reuse or blinded-unforgeability model, which, as discussed, is not sufficient for authentication security.  Especially, the key reuse will not work when  one failed or intercepted authentication occurs. Furthermore, we want to emphasize the importance of verification queries.  Classically, this was studied by Bellare, Goldreich and Mityagin \cite{BGM04} and Safavi-Naini and Wild \cite{SW08}. 
Bellare, Goldreich and Mityagin \cite{BGM04} showed that  there is  a simple MAC scheme that is secure without verification queries but  it is completely insecure when they  are permitted. Safavi-Naini and Wild \cite{SW08} presented an information theoretical bound on the attack success probability when the verification queries are allowed. 
The verification oracle  is useful only if  it  is not to re-compute the authentication code; otherwise,  the re-computing operation can be accessed by an authentication   query. Most classical  systems are deterministic and so this attack does not cause further impact  beyond authentication  queries. This is probably why the classical authentication literature does not pay much attention to  it. However, in the quantum  setting the situation is different: there is  no way to extract the message  from the authentication for re-computing without disturbing  the latter, due to the no-cloning theorem.  Thus, verifying   a quantum authentication by re-computing is simply not possible.  Hence, it is important to study quantum authentication  with   both authentication  and verification queries.

\subsection{Contribution}
In this work, we propose a new authentication model that captures the authentication of multiple quantum messages under  the same secret key. It also admits the verification queries. This verification query  is very important. We construct a general class of authentication system that is secure when the verification queries are disabled but it is completely insecure when this type of queries are allowed. This phenomenon is not captured by the models considered above.    Our model uses  a classical nonce. Introducing a nonce is not strange and it has been widely used in practice (e.g., in blockchain, IPSec and TLS) to prevent  a replay attack. The nonce has played a crucial role to avoid   the definitional and analytical complication for quantum authentication.   We also capture the concern that the adversary might know about the authentication message through entanglement. This concern was addressed  by  Garg et al. \cite{GYZ17}. We prove that a quantum  impersonation attack implies a quantum substitution attack in our model. To our knowledge, this is the first formal confirmation on it in a reasonable  authentication model. This question  was explicitly raised  in \cite{Portman17}. Next, we propose an authentication framework by abstracting the two-layered AQA protocol in \cite{GYZ17} and show that it is secure under our model as long as its underlying function satisfy certain properties. This reduces the active authentication security of the layered  authentication protocol to the properties of its component functions. We then give  several realizations of the authentication functions. We finally present a polynomial time  attack to the unitary $t$-design authentication scheme in case of unitary being Clifford \cite{ABE10}. This scheme is provably secure \cite{AM17,Web16} in the model of \cite{GYZ17} where no multiple authentication queries are allowed. We show that if multiple authentication queries are allowed, we can forge an authentication message in quantum polynomial time. This partially answers the question in \cite{GYZ17} (on  the negative side) whether their general scheme can be reused for multiple times. It is important as the authors conjectured that their scheme can be reused even if the tampered authentication is rejected which implicitly admits  the verification oracle. Since their provable security is information theoretic, one might hope this reuse is also valid in the information theoretical sense. Our result indicates it cannot be used many times  even against a quantum {\em polynomial} adversary with access to an authentication oracle but  without a verification oracle.

\subsection{Technique Overview}

\subsubsection{Authentication Model} 

\quad We formalize the model of multiple-message quantum authentication under a single secret key,  capturing {\em verification queries} and adversarial entanglement. It addresses  three practical concerns:
\begin{itemize}
\item[-] {\em Multiple-Message Authentication.}  \quad  Our model allows the secret key $k$  to be safely reused across multiple authentication queries, even if some authentications are intercepted or tampered with. We use a classical  but {\em unauthenticated} per-message  nonce $r$ to uniquely tag each message.  

\item[-] {\em Verification Queries. }  The model admits verification queries, where an adversary may send  a forged authentication message and learn if  it is valid. 

\item[-] {\em Entanglement between  Adversary and Authentication Message. }  Adversaries may maintain arbitrary entanglement between their private register $Z$ and the challenge authentication register $Y_1$. The security definition ensures that any such entanglement  cannot improve the success.
\end{itemize} 
The adversary  model  is formulated  as a game between a real  adversary   ${O}$ and a challenger. Challenger has  a secret key  $k$. The initial global  state is ${\omega_{0}}=\op{0}_{ZY_1}$.  After $q$ queries and $q$ intermediate operations from $O$, we can assume that the final state $\omega_q$ can be written as  
\begin{equation}
\omega_q=\mbox{Ver}^-\circ U_q\circ A_{q-1}\circ U_{q-1}\circ \cdots \circ A_1\circ U_1 (\omega_0),  
\end{equation} 
where  $A_i$ is the operator processing either an authentication or verification query and $U_i$ is the operator of $O$ between adjacent  queries. The interpretation follows. 
\begin{itemize}
\item The query w.r.t.  $A_i$ will include a nonce $r_i$. It can be a regular query (for learning) or a challenge query (for test). If it is a regular  authentication query $A_i$, it will be issued  on a register $Y_0$ (part of $Z$) with  some input $\omega$ and  results in  $(I_{\bar{Y}_0}\otimes \mbox{Auth}_k)(r_i, \omega)$ for an authentication function $\mbox{Auth}_k$ on register $Y_0$, where $\bar{X}$ is the register $ZY_1$ with register $X$ removed. If it is a challenge authentication query, then it is similar to the regular one, except that the authentication query is given on register $Y_1$ and so $\mbox{Auth}_k$ will operate on $Y_1$.  If $A_i$ is a regular verification query, then it will be given register $Y_0F_0$, where $F_0$ is the decision register (that is either accept or reject), mapping $\omega$ to $(I_{\overline{Y_0F_0}}\otimes \mbox{Ver}_k)(r_i, \omega)$ for a verification function $\mbox{Ver}_k$ on register $Y_0F_0$. The challenge verification query Ver$_k^-$ is similar to Ver$_k$ but it only outputs the accepted part of Ver$_k(r_q, \omega)$. There is only one challenge authentication query that can occur at $A_J$ for some $J<q$ and one challenge verification query that occurs only at  Ver$^-_k$.  
\item The query with  the same nonce $r$ in  two authentication queries, or, with  the same nonce $r$ in two  verification queries is prohibited.  But it allows the same  nonce in  an authentication query and a verification query. 
\item $U_i$ is the operator of $O$  between queries.   
\end{itemize}  

This gives the model for a real adversary. To quantify the security after  the real attack, We also define  an {\bf ideal adversary} ${\cal I}$ with respect to the real adversary $O$. It is identical to $O$, except the following:
\begin{itemize} 
\item If $A_{J}$ is a challenge authentication query, $U_i$ for $i>J$ is not allowed to operate on register $Y_1$. But,  as a compensation,  ${\cal I}$ is given the secret key $k$. 
\end{itemize} 

Here we note that  after the challenge  authentication query at $A_{J}$, the ideal adversary ${\cal I}$ is not allowed to operate on register $Y_1$.  That is, ${\cal I}$ cannot even `observe' the challenge authentication message and hence cannot tamper it. This well satisfies the intuition of   authentication,  even if ${\cal I}$ is given the secret key $k.$  So it is good to define the security of an authentication protocol as follows:   for any real adversary $O$, there is an ideal adversary ${\cal I}$ so that the final verification results by ${\cal I}$ and $O$ are indistinguishable. We remark that the formal definition will cause some subtle issues; see Section  \ref{sect: secure} for details.

\vspace{.10in}\noindent  {\bf The AQA Authentication Framework and Its Security Analysis} \quad 
In the following, we provide an overview of our  Auth-QFT-Auth (AQA) authentication framework which is an abstraction of the AQA scheme in \cite{GYZ17}.  We then outline the ideas for the security analysis. 

\vspace{.05in} \noindent \textbf{\em  The AQA Framework} \quad To authenticate state $\rv{\rho}_{Y}$ on register $Y$, we use secret key $k=(k_1, k_2)$ and nonce $r$ to proceed as follows. 
\begin{itemize}
\item {\bf Step 1} ({\em Inner Authentication}). \quad  First, $\rv{\rho}_{Y}$ goes through a pseudorandom function $g(k_1, \cdot)$ s.t. $\rv{m,0}_Y\mapsto \rv{m, g(k_1, m|r)}_Y.$    

\item {\bf Step 2} ({\em Fourier Transform}). \quad   Apply quantum Fourier Transform (QFT)  on $Y$ register. 

\item {\bf Step 3} ({\em Outer Authentication}). \quad   Finally, the result goes through function $f(k_2, \cdot)$ s.t., $\rv{x, 0}_Y\mapsto \rv{x, f(k_2, x|r)}_Y$, to get $\rv{\sigma}$.  The final output is $\rv{\sigma}$. 
\end{itemize}

\noindent \textbf{\em   Core Security Intuition. } In our security model, the challenge authentication will be tested on register $Y_1$. So our security outline will mainly focus on $Y_1$, although the regular authentication and verification queries will work on register $Y_0F_0$ of $Z$. In the AQA framework, the outer authentication is to make sure that under the computational basis representation, the adversary must leave  $\rv{x, f(k_2, x|r)}_{Y_1}$ unchanged  for each $x$. This restricted adversary is called {\em a computational-basis respecting adversary}. Function $f$ enforcing this is said  {\em computational-basis reducible}. With this protection, we only need to consider  a computational-basis respecting adversary.  To further enforce the authentication of  the state, we need to make sure the coefficient  of the challenge authentication $\rv{\sigma}_{Y_1}$ in the computational basis representation is not changed,  up to a global phase. The inner authentication will  guarantee this. Intuitively, if the coefficient of the authentication in the computational basis  is changed, this changed coefficient  remains after the outer verification. Then,  after the inverse QFT, it will create a component $\rv{m', t'}$ for some new $m'$, in comparison with the original inner authentication result. Since $g(k_1, \cdot)$ is pseudorandom, the adversary should not be able to figure out the correct $t'$ (i.e., $t'=g(k_1. m'|r)$)  and hence the verification will fail. To formally show  the adversary unable to figure out $t'$,  we replace $g(k_1, \cdot)$ with a random function $g$, by pseudorandomness of $g$. That goes to the random oracle model. We actually use the standard random oracle in \cite{Zha19}, which starts out with  the uniform superposition version of random function $g$: $\rv{\phi}_{D}:=\sum_{g}\frac{1}{\sqrt{N}}\rv{g}_D$ with multi-register $D$ for the random oracle, indexed by all the possible message-nonce pair $m|r$. If we only look at an input set $B$, then the random oracle state initially will be $\rv{\phi}_{D_B}$ (i.e., the uniform superposition of all functions with restricted domain $B$). To see the idea, assume we authenticate a classic input $\rv{m}_{Y_1}$ (with no  regular authentication or verification queries). Then,  the challenge authentication message is 
\begin{align} 
\sum_{ut} \frac{1}{\sqrt{MT_1^2}}(-1)^{(m, t)\cdot u} \rv{u, f(k_2, u|r)}_{Y_1}\rv{t}_{D_{m|r}}\rv{\phi}_{D_{\overline{\{m|r\}}}},
\end{align}   
where $D$ is separated into two parts: $D_{m|r}$ (for $g(m|r)$) and $D_{\over{\{m|r\}}}$ for $g(x)$ with all $x\ne m|r$ and message domain has size $M$ and nonce domain has size $T_1$. Now suppose adversary revises the coefficient for $u=u_0$ to $-\frac{1}{\sqrt{MT_1^2}}(-1)^{(m, t)\cdot u_0}$. Then, after the outer authentication and inverse Fourier transform, it will become
\begin{align} 
-\frac{2}{{MT_1^{1.5}}}\sum_{abt} (-1)^{(m+a, t+b)\cdot u_0} \rv{a, b}_{Y_1}\rv{t}_{D_{m|r}}\rv{\phi}_{D_{\overline{\{m|r\}}}}+ \sum_{abut} \frac{1}{{MT_1^{1.5}}}(-1)^{(m+a, t+b)\cdot u} \rv{a, b}_{Y_1}\rv{t}_{D_{m|r}}\rv{\phi}_{D_{\overline{\{m|r\}}}},
\end{align} 
The second part will be verified by Ver$_1$ to $\rv{m}_{Y_1}\rv{\phi}_{D}$ as it corresponds to the verification of the code for $\rv{m}_{Y_1}$ with no attack (alternatively, if $(a, b)\ne (m, t)$, the summation over $u$ gives zero).  The $\rv{a, b}_{Y_1}\rv{t}_{D_{m|r}}\rv{\phi}_{D_{\overline{\{m|r\}}}}$ for $a\ne m$ will be verified to $\frac{1}{\sqrt{T_1}}\rv{a}_{Y_1}\rv{t}_{D_{m|r}}\rv{b}_{D_{a|r}}\rv{\phi}_{D_{\overline{\{m|r, a|r\}}}}.$ The case with $a=m$ will be verified to $\rv{m}_{Y_1}\rv{t}_{m|r}\rv{\phi}_{D_{\overline{\{m|r\}}}}$. So the overall verification will output 

{\small 
\begin{align} 
-\frac{2}{{MT_1^{1.5}}}\sum_t \rv{m}_{Y_1}\rv{t}_{m|r}\rv{\phi}_{D_{\overline{\{m|r\}}}} -\frac{2}{{MT_1^{2}}}\sum_{abt: a\ne m} (-1)^{(m+a, t+b)\cdot u_0} \rv{a}_{Y_1}\rv{t}_{D_{m|r}}\rv{b}_{D_{a|r}}\rv{\phi}_{D_{\overline{\{m|r, a|r\}}}}+ \rv{m}_{Y_1}\rv{\phi}_D, \label{intro-1}
\end{align} 
} 
This differs from the original state $\rv{m}_{Y_1}\rv{\phi}_D$ with the Euclidean distance  of $\frac{3}{\sqrt{MT^2_1}}$, which is small. This small bounds relies on the independence between each error terms. 
This idea is only for the authentication of a classical message. For quantum message authentication, the error term in Eq. (\ref{intro-1})  needs to sum over $m$. So we need to rely on the orthogonality of error terms  over different $(m, a, t,  b)$. This is not actually true when we consider terms with the same  $(a, b)$  but different $m$. But it is not hard to show that their inner product will be at most $1/T_1$. So our ideal can still be used. Further, we have not considered the entanglement of $Z$ with $Y_1$. If this is induced, we will involve the register $Z$ but the idea will not change essentially, although  it will make the expression more complex. Finally, the coefficient change probably occurs at many  $u$'s instead of one in our example. To make the squared error small, the idea is that index $b$ is introduced in the final inverse Fourier transform so the summation over $b$ will only involve $\sum_{b} (-1)^{b\cdot(u'_2+u_2'')}$ when the error terms of  $u'=(u_1', u_2')$ has the inner product with the error term of  $u'=(u_1', u_2')$. This will cancel as long as $u'_2\ne u_2''$ and hence lower the bound.   This completes the idea of the security analysis.       
 
\vspace{.10in}\noindent  {\bf Security Separation of Authentication:  with and  without Verification Queries}  \quad We construct an authentication system that is secure without verification queries, while it is completely insecure when these queries are permitted. 

\noindent {\em Construction Outline. } Let  $(\textsf{Auth}_k, \textsf{Ver}_k)$ be a secure authentication without verification queries with secret key $k\in \{0, 1\}^n$. Then, we construct a new authentication system $(\textsf{Auth}'_s, \textsf{Ver}'_{s})$ with secret key $s\in \{0, 1\}^{n+1}$ as follows. It computes $k=(s_1\oplus s_{n+1}, s_2\oplus s_{n+1}, \cdots, s_n\oplus s_{n+1})$. Then, given message $\rv{m}_Y$ with nonce $r$,  $\textsf{Auth}'_{s}$ first invokes $\textsf{Auth}_k$ to generate the authentication message $\rv{\sigma}$ and then output $\rv{\sigma'}=\rv{\sigma, 0, 0, 0}$ as the authentication message in the new system.  Upon $\rv{\sigma, z, i, u}$ with nonce $r$, the verifier measures $z, i, u$ and then invokes $\textsf{Ver}_k$ to verify $\sigma$. If this succeeds, it then checks whether either $z=0$, or,  $z=1 \& s_i=u$, is valid. It accepts only if the said  verifications pass.   

\noindent {\em Security Analysis. }  In the new system, when there is {\em no attack}, the verification is essentially identical to the original system as $z=0$ always so the additional verification is  essentially not used. But when authentication and verification queries are allowed, an adversary can make an arbitrary authentication query  $\rv{\psi_i}$ for $i=1, \cdots, n+1$ and receive $\rv{\sigma_i, 0, 0, 0}$. It then modifies the authentication to $\rv{\sigma, 1, i, 0}$ and sends for verification. If $s_i=0$, the verification will be successful (so $s_i=0$); otherwise, the verification will fail (so $s_i=1$). No matter which  is the case, it has learned $s_i.$  By making $n+1$ queries, it will learn $s$ completely and hence fully break the system. On the other hand, if no  verification query (other than the challenge verification query) is allowed, then the adversary only sees the same as in the original system (except the dummy register $\rv{0, 0, 0}$). So the adversary view is determined by $k$ and hence any single $s_i$ is independent of the adversary view.   Now let the challenge verification query be  $\rv{\sigma^*, z^*, i^*, c^*}$. If $z^*=0$, this query obtains the same verification  result as the verification query $(\sigma^*, 0, 0, 0)$; if $z^*=1$, then $s_{i^*}$ is independent of $k$ (hence $s_{i^*}=c^*$ holds with probability 1/2) and so the verification result will be $\textsf{Ver}_k(\sigma^*)$ with probability 1/2 and be reject with probability 1/2. Consequently, this  can be simulated by the real adversary of scheme $(\textsf{Auth}_k, \textsf{Ver}_k)$. Since $(\textsf{Auth}_k, \textsf{Ver}_k)$ is secure without queries, this real adversary can be simulated by an ideal adversary. So the real adversary of $(\textsf{Auth}_s', \textsf{Ver}_s')$ can also be simulated by an ideal adversary of this new system.  This gives a separation for authentication with or without the verification queries. 

\vspace{0.05in} \noindent {\bf Analysis of Unitary $t$-design Authentication Scheme: the Clifford Case. }  We consider the unitary $t$-design authentication scheme in \cite{GYZ17}:  let $U$ be a secret unitary on a $n$-qubit system. To authenticate a $s$-qubit message $\rv{m}$, it computes $\rv{\omega}=U\rv{m}\rv{0^{n-s}}$. To verify $\rv{\omega}$, it computes $U^\dag \rv{\omega}$ and measures the last $n-s$ qubits in the computation basis to see if it equals  $0^{n-s}$. It accepts and outputs the first $s$ qubits, if and only if this is true. When $U$ is a random Clifford unitary, this scheme is proven  secure \cite{AM17,Web16} in the model of Garg et al. \cite{GYZ17}. We show that if it is allowed to make multiple authentication queries, then we can forge an authentication message.  We refer readers to Appendix \ref{app: Clifford} for the necessary  background on the stabilizer code needed in our attack. The idea is as follows.

First, we observe that $\{\rv{m}\rv{0^{n-s}}\}_m$  can be regarded as a basis of a code with  stabilizer generators  $Z_{s+1}, \cdots, Z_n$. Hence, $UZ_iU^\dag$ for $i=s+1, \cdots, n$ are the stabilizer generators of the code with basis $\{U\rv{m}\rv{0^{n-s}}\}_m.$ Our strategy is to first find out the parity-check matrix {\bf G} of its stabilizer group  ${\cal S}=<UZ_{s+1}U^\dag, \cdots, UZ_nU^\dag>$.   

Second, we observe that for $i=0, 1, \cdots, s$, the stabilizer group of a code generated by vector $U\rv{0^{i-1}}\rv{+}_i\rv{0^{n-i}}$ is  ${\cal S}_i:=<\{UZ_jU^\dag\}^n_{j=1, j\ne i}, UX_iU^\dag>$ (where $\rv{+}=(\rv{0}+\rv{1})/\sqrt{2}$), as $Z$ stabilizes $\rv{0}$ and $X$ stabilizes $\rv{+}$. Here by default, ${\cal S}_0=<\{UZ_j\}_{j=1}^n>$ is for $U\rv{0^n}$.   We can query authentication oracle to obtain many copies of $U\rv{0^{i-1}}\rv{+}_i\rv{0^{n-i}}$. For each $i$, we apply Montanaro algorithm \cite{Mont17} on $5n+2$ copies of $U\rv{0^{i-1}}\rv{+}_i\rv{0^{n-i}}$ to output parity-check matrix ${\bf G}_i$ of ${\cal S}_i$. Note that a row of ${\bf G}_i$  does not necessarily correspond to  $UZ_jU^\dag$ or $UX_iU^\dag$.  

Third, by linear algebra property, we can show that $\cap_{i=0}^s {\cal L}^{\mbox{\tiny row}}({\bf G}_i)={\cal L}^{\mbox{\tiny row}}({\bf G})$, where ${\cal L}^{\mbox{\tiny row}}(A)$ is the linear space spanned by the rows of matrix $A.$ The idea is that $$\{r(UZ_{s+1}U^\dag), \cdots, r(UZ_nU^\dag)\}\subseteq \cap_{i=0}^s {\cal L}^{\mbox{\tiny row}}({\bf G}_i),$$  where $r(P)$ is the parity-check vector of Pauli $P$, while  given $j\in [s]$, $r(UZ_jU^\dag)\in \cap_{i\ne j} {\cal L}^{\tiny \mbox{row}}({\bf G}_i)$ but not in ${\cal L}^{\tiny \mbox{row}}({\bf G}_j)$ (so $r(UZ_jU^\dag)\not\in \cap_{i=0}^s {\cal L}^{\tiny \mbox{row}}({\bf G}_i)$). By Gaussian elimination, we can  efficiently compute  a basis $\alpha'_{s+1}, \cdots, \alpha_n'$ of ${\cal L}^{\mbox{\tiny row}}({\bf G})$. Further, it  can also extend to a basis $(\alpha_1', \cdots, \alpha_n')$ of ${\cal L}^{\mbox{\tiny row}}({\bf G}_0)$ and find $\beta_i'\in {\cal L}^{\mbox{\tiny row}}({\bf G}_i)$ that is independent of $\{\alpha_i'\}_{i=1}^n$. All these tasks can be done by Gaussian elimination techniques in a basic linear algebra textbook.   

Fourth, once we obtain ${\bf G}$, we can recover ${\cal S}$. For example, if $\alpha$ is a row of ${\bf G}$,  let $\tilde{P}$ be the canonical  Pauli with $r(\tilde{P})=\alpha$, where ``canonical'' means $\tilde{P}$ has form of $A_1\otimes A_2\otimes \cdots \otimes A_n$ for $A_i\in \{I, X, Y, Z\}$.    Then, we measure $\tilde{P}$ on $U\rv{0^n}$. If the result is $\mu\in \{-1, 1\}$, then $P=\mu \tilde{P}$ is a Pauli in ${\cal S}$. This gives generators $P_{s+1}, \cdots, P_n$ of ${\cal S}$. We similarly find Pauli $Q_i\in {\cal S}_i$ with $r(Q_i)=\beta_i'$ for $i\in [s].$  Since ${\cal L}^{\mbox{\tiny row}}({\bf G}_i)$ differs from ${\cal L}^{\mbox{\tiny row}}({\bf G}_0)$ only by replacing $r(UZ_iU^\dag)$ with  $r(UX_iU^\dag)$, $\beta_i'=r(UX_iU^\dag)+\gamma_i$ for some $\gamma_i\in {\cal L}^{\mbox{\tiny row}}({\bf G}_0)$. So $Q_i=\mu_i'\cdot UX_iU^\dag \cdot Q_i'$ for some $Q_i'\in {\cal S}_0$ and phase $
\mu_i'$.   
 
Fifth,  the actual attack is to take $Q$ as a product of a random subset of $\{Q_1, \cdots, Q_s\}$ and output $QU\rv{0^n}$ as the forgery. Note the order of the product can only induce a phase $\pm 1$ factor which is not important to us. To see the validity of this forgery, we need to show two things. First, it is a valid authentication codeword. That is, it is stabilized by $P_{s+1}, \cdots, P_n$. To see this, notice that $\{Q_i, P_{s+1}, \cdots, P_n\}\subseteq {\cal S}_i$  (where $i\in [s]$) and so $Q_i$ commutes with $\{P_j\}_{j=s+1}^n$. Hence, $P_j QU\rv{0^n}=QP_jU\rv{0^n}=QU\rv{0^n}$ for $s+1\le j\le n$. That is,  all these $P_j$'s  stabilize $QU\rv{0^n}$. On the other hand, we observe that  $QU\rv{0^n}=\mu U\rv{0^n}$ for some phase $\mu$ implies  $Q=I.$ Indeed,  if $Q$ is a product containing $Q_i$ for some $i\in [s]$,  then $UZ_iU^\dag$ anti-commutes with $Q$ (as $UZ_jU^\dag$ for all $j$ and $UX_jU^\dag$ for $j\ne i$ commute with $UZ_iU^\dag$ and $Q_i$ is the only $Q_j$ has the component $UX_iU^\dag$) so that 
$UZ_iU^\dag\cdot  QU\rv{0^n}=-QU\rv{0^n}$ (with eigenvalue -1), while $UZ_iU^\dag$ stabilizes $U\rv{0^n}$ (with eigenvalue 1). Given an operator, its eigenvectors of different eigenvalues must be orthogonal.  So $U\rv{0^n}$ and $QU\rv{0^n}$ are orthogonal and cannot differ only by a phase factor. The impossibility of $QU\rv{0^n}=\mu U\rv{0^n}$ for a non-trivial $Q$ implies that there is at most one $Q$ s.t.  $QU\rv{0^n}=\mu U\rv{0^{i-1}}\rv{+}_i\rv{0^{n-i}}$ (for a given $i\in [s]\cup \{0\}$ and some $\mu$); otherwise, $Q'U\rv{0^n}=\mu Q''U\rv{0^n}$ implies $QU\rv{0^n}=\mu U\rv{0^n}$ for a non-trivial $Q$, contradicting our foregoing argument.  So in all $2^s$ possible $Q$, only $s+1$ choices of $Q$'s so that $QU\rv{0^n}$ has already been obtained by authentication queries in item two above. So $QU\rv{0^n}$ is a valid forgery with probability at least $1-(s+1)/2^s.$

\remove{ 
 Classically, this implication is simple: a substitution adversary can make a challenge authentication query with a random message and instead of really modifying it, it simply runs the impersonation adversary and outputs whatever the latter does, as his forgery. As long as the impersonation forgery is on a message different from the challenge query, it succeeds. This holds with at least half impersonation success probably as challenge message is chosen randomly. In the quantum setting, we cannot adapt this idea directly, because  }

\subsection{Organization}  This paper is organized as follows. Section \ref{sect: prel} introduces the basic notations and results. Section \ref{sect: lemmas} gives some fundamental lemmas.  Section \ref{sect: model} formalizes the  authentication model and its security model that captures the authentication  queries and verification queries.   Section \ref{sect: frame} introduces our  authentication framework. Section \ref{sect: sec} proves the security of the framework. Section \ref{sect: separate} constructs a quantum authentication system that is secure when no verification queries are allowed while it is completely insecure when they are additionally permitted. Section \ref{sect: realize} proves the reducibility of some functions including $t$-wise independent functions, hash functions as random oracle, and pseudorandom functions. Section \ref{sect: attack-t-design}  presents the attack to unitary $t$-design scheme when the unitary is a random  Clifford.   The last section is a conclusion with open questions.

\section{Preliminaries} \label{sect: prel}

\vspace{.10in} \noindent {\bf Notations. } $A|B$ stands for concatenation of $A$ and $B.$
 For a set $S$, $a\leftarrow S$ samples a purely random $a$ from $S$.
 We use $\nu  $ to denote the security parameter.
 Non-negative  function ${\bf negl}(\nu)$ is {\bf negligible} if ${\bf negl}(\nu)<1/poly(\nu)$ for any polynomial $poly(\nu)$ when $\nu$ large enough.  
 $A$ and $B$ are {\bf indistinguishable} (or $A\approx B$), if for any quantum polynomial time distinguisher ${\cal D}$,   $\Pr({\cal D}(A)=1)=\Pr({\cal D}(B)=1)+{\bf negl}(\nu)$.
 \remove{For ${\cal X}$-indexed vectors, we use   $(t)_x$, $x\in {\cal X}$,  to denote the  vector that is $t$ at index $x$ and $\perp$ at any  other  index.   For vector ${\bf y}$ with $y_x=\perp$, ${\bf y}\cup (t)_x$ is the combined vector ${\bf y}'$, where $y_u'=y_u$ for $u\ne x$ and $y_x'=t.$  We also use $\mathbb{X}({\bf y})$ to denote the set of index $x$ with $y_x\ne \perp. $ } 

\subsection{Introduction to Quantum Computing} \label{sect: quantum_intro} 

We give a brief introduction to quantum computing through a list of notations and basic properties. They mostly  can be found from \cite{NC00,Watrous25}. 

\begin{itemize}
\item A quantum system is a finite-dimensional complex vector space (called Hilbert space)  ${\cal H}$ with an inner product $\ip{\cdot}{\cdot}$.
\item The state of a quantum system is a unit vector $\rv{\psi}$. Its conjugate transpose is denoted by $\lv{\psi}.$
\item For a set ${\cal Y}$,   $\{\rv{y}\}_{y\in {\cal Y}}$ represents an orthonormal basis for ${\cal H}=\mathbb{C}^{|{\cal Y}|}$. Denote  ${\cal H}$ by $\mathbb{C}[{\cal Y}]$ to emphasize that ${\cal H}$ is generated by  $\{\rv{y}\}_{y\in {\cal Y}}$ and call $\rv{y}_{y\in {\cal Y}}$ the {\bf computational basis}.

\item For two quantum systems ${\cal H}_1$ and ${\cal H}_2$, the joint system is a tensor product ${\cal H}_1\otimes {\cal H}_2$.
\item For $\rv{\psi_1}\in {\cal H}_1$ and $\rv{\psi_2}\in {\cal H}_2$, their product state in ${\cal H}_1\otimes {\cal H}_2$ is $\rv{\psi_1}\otimes\rv{\psi_2}$, simplified as $\rv{\psi_1}\rv{\psi_2}$.

\item  A quantum register is a system holding the quantum state. It is the quantum analogue of a classical processor register.  We use $\rv{\psi}_A$ to denote  register $A$ with  state $\rv{\psi}. $
\item For a composite quantum register $Y=MT$ with two sub registers $M$ of domain ${\cal M}$ and $T$ of domain ${\cal T}$, we use $\rv{m}_Y$ with $m\in {\cal M}$  to represent $\rv{m}_M\rv{0}_T$.
\item If a  quantum system ${\cal H}$ has an orthonormal basis $\{\rv{\psi_1}, \cdots, \rv{\psi_n}\}$, then a quantum state $\rv{\psi}\in {\cal H}$ can be represented as $\rv{\psi}=\sum_{i=1}^n \lambda_i\rv{\psi_i}$ with $\sum_i|\lambda_i|^2=1.$
\item For an (unnormalized)  quantum state $\rv{\psi}$, $||\, \rv{\psi}\, ||$ is its Euclidean norm as a vector.
\item  A unitary $U$ on ${\cal H}$ is an operator  from ${\cal H}$ to ${\cal H}$ with $U^\dag U=UU^\dag=I$, where $U^\dag$ is the conjugate transpose of $U$. 
\item  An isometry $A$ from ${\cal H}_1$ to ${\cal H}_2$ with ${\cal H}_1\subseteq {\cal H}_2$  is an operator with  $A^\dag A=I$ (identity on ${\cal H}_1$).  An isometry can be regarded as a unitary on ${\cal H}_2$ with the input space restricted to ${\cal H}_1$.   
\item Measurement $M=\{M_i\}_i$ on a state $\rv{\psi}\in {\cal H}$ is the operator for extracting  the classical information from $\rv{\psi}$, where $\{M_i\}_i$ is required to satisfy the completeness $\sum_i M^\dag_i M_i=I.$ When $M$ is applied, it results in a post-measurement state $M_i\rv{\psi}/||M_i\rv{\psi}||$  with  probability $||M_i\rv{\psi}||^2$.
\item A quantum algorithm $A$ is represented by a list  of unitaries/measurements. Due to deferred measurement principle \cite[pp. 186]{NC00}, the measurement can be deferred to the end of operations of  $A$. Hence, whenever applicable, we always assume that $A$ before the final measurement is represented by a list of unitaries $U_1, \cdots, U_\ell.$
\item If $\{\rv{i}\}_{i=1}^n$ is an orthonormal basis of ${\cal H}$, then $P=\sum_{k\in A}\op{k}$ for $A\subset [n]$ is a projector from ${\cal H}$ onto the subspace expanded by $\{\rv{k}\}_{k\in A}$.
\item The norm of linear operator $A$ on ${\cal H}$ is defined as $||A||=\max_{{v}}||A\rv{v}||$, where $\rv{v}$ goes over all the possible unit vectors in ${\cal H}.$  By the singular value decomposition theorem, we can write $A=\sum_{i} \lambda_i\opp{v_i}{y_i}$, where $\{\rv{v_i}\}_i$ and $\{\rv{y_i}\}_i$ are respectively a set of orthonormal vectors in ${\cal H}$ and $\{\lambda_i\}_i$ is the set of singular values of $A$.  Hence, $||A||=\max_i \lambda_i$.
\item For orthonormal  states $\{\rv{\psi_i}\}_{i=1}^n$ and $0< \lambda_i\le 1$ with $\sum_{i=1}^n \lambda_i=1, $ $\rho=\sum_{i=1}^n \lambda_i \op{\psi_i}$ is called a {\bf density matrix}. If $n>1$, $\rho$ is a {\bf mixed state}; if $n=1$, $\rho$ is a {\bf pure state}.  We can interpret $\rho$ as a result of  sampling $\rv{\psi_i}$  with probability $\lambda_i. $
\item If    $\gamma$ is a pure state, we use $\rv{\gamma}$ to denote its vector format  without a mention. 

 \item For Hilbert space ${\cal H}$, $D({\cal H})$  denotes the collection of density matrix in ${\cal H}$.

\item Trace distance between two states $\rho, \sigma$ is $D_t(\rho, \sigma)=\frac{1}{2}{\tr}(|\rho-\sigma|),$ where $|A|:=\sqrt{A^\dag A}$. If $\rho=\sum_{i=1}^n p_i \op{\psi_i}$ and  $\sigma=\sum_{i=1}^n q_i \op{\psi_i}$ for orthonormal basis $\{\rv{\psi_i}\}_i$, then $D_t(\rho, \sigma)=\frac{1}{2}\sum_{i=1}^n |p_i-q_i|$, which coincides with the statistical distance of distributions $P=(p_1, \cdots, q_n)$ and $Q=(q_1, \cdots, q_n). $ The trace distance between $\rho$ and $\sigma$ is conveniently denoted by $\frac{1}{2}|\rho-\sigma|_1,$ where $|\cdot |_1$ is the trace norm: $|A|_1=\tr(\sqrt{A^\dag A})$. 
 \item for an operator $A$ on a register $Y$, we use $A_Y$ to explicitly indicate this. But when the context is clear, we always remove the subscript $Y$ for brevity.

 \item If an operator $A$ only operates on register $Y$ in a composite system $ZY$,   we always use  $A$ to represent  $I_Z\otimes A_Y$ for  the composite system.

 \item Register   $D$ is a {\bf control register} in the orthonormal basis $\{\rv{y}\}_y$ for an operator $B$ on  register  $WD$,  if $B$ can be written as $B=\sum_y B_y\otimes \op{y}_D$ where $B_y$ operates on register $W$. We have two properties for a control register. 
     \begin{itemize}
     \item  If  $A$ operates on registers $XD$ while $B$ operates on registers $YD$ with $D$ being a control register in the same basis $\{\rv{y}\}_{y\in D}$ for both $A$ and $B$, then $AB=BA.$ 
     
     \item If $A$ is a projector on $D$ in basis $\{\rv{y}\}_y$ and $B$ operates on $YD$ with $D$ a control register in the same basis, then $AB=BA.$
\end{itemize} 

 \item For $y\in \{0, 1\}^n$, $\phi_y$ is reserved in this paper to denote  $\textsf{QFT}\rv{y}$, where $\textsf{QFT}$ is the quantum Fourier transform and  $\{\phi_y\}_y$ is called the {\bf Fourier basis}.

\item For a keyed function $f_k: {\cal M}\rightarrow \{0, 1\}^\nu$ with $k\leftarrow {\cal K}$, we say $f_k$ is a {\bf pseudorandom function} if for any quantum polynomial time oracle algorithm ${\cal D}$, it holds that

\begin{align}
\Pr({\cal D}^{f_k}()=1)=\Pr({\cal D}^P()=1)+{\bf negl}(\nu), \label{eq: PRF}
\end{align}
where $P$ is a uniformly random  function from ${\cal M}$ to $\{0, 1\}^\nu$ and for ${\cal D}^F()$, the $F$ oracle receives   $\rv{x}_X\rv{y}_Y$ and returns $\rv{x}_X\rv{y+F(x)}_Y.$   Further,  $f_k$ is
{\bf $q$-pseudorandom} if Eq. (\ref{eq: PRF})  holds when ${\cal D}$ only makes at most $q$ queries.

\item A general quantum  operator $O$ can be described \cite[Theorem 1]{GYZ17} as $O(\rho)=\tr_{Z'}(\Pi V\rho V^\dag \Pi)$, where $V$ is unitary, $\Pi$ is a projector and $Z'$ is an ancilla register. In our paper, $O$ represents an adversarial operator. 

\end{itemize}

\subsection{Quantum Random Oracles}
In this section, we will introduce the quantum random oracles. We introduce standard random oracle. That is the classical random oracle extended to the quantum setting. 
\subsubsection{Random Oracle and Standard Random Oracle} \label{sect: StO}\quad  In the random oracle model, a cryptographic hash function $H: {\cal X}\rightarrow \{0, 1\}^n$ is treated as an external oracle so that whenever one needs to compute $H(x)$, it queries  $x$ to this oracle and receives $H(x)$. We assume ${\cal X}$ has a finite bit-length.  The oracle uses a random function from ${\cal X}$ to ${\cal Y}$ to answer the queries. Let ${\cal X}=\{x_1, \cdots, x_N\}$ be an ordered set with $x_1<x_2<\cdots<x_N.$ Function $H$ can be represented by its truth table $H(x_1), H(x_2),\cdots, H(x_N)$.  In the {\em quantum random oracle} model, $H$ is represented by state $\rv{H}$ (using its truth table). An algorithm ${\cal A}$  can query a superposition to random oracle ${RO}$. For query $\rv{x}\rv{y}$, $RO$ maps  $\rv{x}\rv{y}\rv{H}$ to $\rv{x}\rv{y\oplus H(x)}\rv{H}$.

The {\em standard random oracle} ${StO}$ has an initial   state in a uniform superposition $\frac{1}{\sqrt{2^{n|{\cal X}|}}}\sum_H\rv{H}.$ For query $\rv{x}\rv{y}$, $StO$ maps
$\frac{1}{\sqrt{2^{n|{\cal X}|}}}\sum_H\rv{x}\rv{y}\rv{H}$ to $\frac{1}{\sqrt{2^{n|{\cal X}|}}}\sum_H\rv{x}\rv{y\oplus H(x)}\rv{H}$. Notice that ${RO}$ can be obtained from ${ StO}$ by starting with a projective measurement on oracle register (resulting in $\rv{H}$).   Even though ${RO}$ and ${StO}$ are different, no adversary can distinguish them \cite{Zha19}.

\begin{fact}  Let ${\cal A}$ be a quantum algorithm with oracle access to the quantum random oracle. Then,  $\Pr({\cal A}^{{RO}}()=1)=\Pr({\cal A}^{{StO}}()=1)$. \label{fact: RO-StO}
\end{fact}

\section{Useful Lemmas}  \label{sect: lemmas} 

\subsection{From $2d$-wise Independent Function to Random Function}

The following lemma states that if a quantum oracle algorithm only makes $d$ queries to a $2d$-wise independent function, then the algorithm final output has no difference from one making  $d$ queries to a quantum random oracle. Consequently, we can always  replace a $2d$-wise independent function by a random oracle,  if only $d$ queries are made.

\begin{lemma} \cite{Zha12a}  Let $Q$ be an oracle taken from uniformly random $2d$-wise independent function. Then any algorithm ${\cal A}$ making at most $d$ queries in distinguishing $Q$ from a uniformly random function of the same domain and range will have a zero advantage. \label{le: Q=RF}
\end{lemma}

\remove{
We also need the relation  \cite[Eq. (9.100)]{NC00} between trace distance and the Euclidean distance.
\begin{lemma} For two quantum states $\rv{u}, \rv{v}$,
$D_t(\op{u}, \op{v})\le ||\, \rv{u}-\rv{v}\, ||.$  \label{le: DDt}
\end{lemma}
}

\subsection{Reduction  from $(H(\cdot), H(k, \cdot))$-oracle to $H(k, \cdot)$-oracle} \label{sect: 0RO} 

We consider random oracle  $H: \{0, 1\}^n \rightarrow \{0, 1\}^m$. Let   ${\cal K}=\{0, 1\}^\nu $    and  ${\cal M}=\{0, 1\}^{n-\nu }$.   
We consider a random oracle game between an adversary ${\cal A}$ and a challenger as follows.  ${\cal A}$ holds registers $XYMTZ$ with query register $X$, response register $Y$, tag query register $M$, tag register $T$ and the working register $Z$.    ${\cal A}$ has  access to the random oracle $O_H:  \rv{x}_X\rv{u}_Y\mapsto \rv{x}_X\rv{u+H(x)}_Y$  and a tag oracle $O_{H(k, \cdot)}: \rv{m}_M\rv{u}_T\mapsto \rv{m}_M\rv{u+H(k, m)}_T$, where $k$ is a secret key unknown to ${\cal A}$.  Both $O_H$ and $O_{H(k, \cdot)}$ are maintained by the challenger who holds the secret key $k\leftarrow {\cal K}$. Initially, the joint state is
$\rv{0}_{XYMTZ}.$  Then,  ${\cal A}$ makes a sequence of  oracle queries and applies some unitaries on the joint state, finishing with  a final measurement.  Between   oracle queries, ${\cal A}$ will apply a unitary on registers $XYMTZ$. The oracle query is  either a random oracle query or a tag query. For the former, it sends registers $XY$ to challenger; for the latter, it sends registers $MT$ to the challenger. The challenger then responds accordingly. The final measurement is on $XYMTZ$ with outcome either 0 or 1, which is denoted by ${\cal A}^{H,H(k, \cdot)}$. We also consider adversary ${\cal A}$ that only has access to tag oracle $O_{H(k, \cdot)}$ and denote its  output by  ${\cal A}^{H(k, \cdot)}$.  

The game with two oracles is a little annoying,  as ${\cal A}$ could query $\rv{k, u}_X\rv{0}_Y$ to $O_H$ and we must keep the two oracles  consistent.  Fortunately, we have  the following result that essentially states that $O_H$ does not contribute much to the output of ${\cal A}$ and so we can remove it safely.    
This can be proven using a generalized O2H lemma (Lemma \ref{le: O2H}) in Appendix \ref{app: 0RO}.

\begin{proposition}  Let ${\cal A}$ be an adversary in the above random oracle game. Assume it makes at most $q_0$ random oracle queries and $q_1$ tag queries. Then, there exists an adversary ${\cal B}$ that only makes $q_1$ tag queries so that 
\begin{align}
|\Pr({\cal A}^{H, H(k, \cdot)}=1)-\Pr({\cal B}^{H(k, \cdot)}=1)|\le 2q_0/\sqrt{K},   
\end{align}
where the probability is over  $k, H$ and the final measurement uncertainties for ${\cal A}$ and ${\cal B}$. Further,  if ${\cal A}$ is a quantum polynomial time oracle algorithm,  so is ${\cal B}$. \label{prop: 0RO}
\end{proposition}

\vspace{.10in} \noindent {\bf Proof. } We first prove that 
\begin{align}
|\Pr({\cal A}^{H, H(k, \cdot)}=1)-\Pr({\cal A}^{H, H'(k, \cdot)}=1)|\le 2q_0/\sqrt{K},   \label{eq: 0RO-1}
\end{align}
 where both $H$ and $H'$ are random oracles from $\{0, 1\}^n$ to $\{0, 1\}^m$ but they are completely independent. Let $S_k=\{k|u\}_{u\in \{0, 1\}^{n-\nu}}$  be a set alphabetically sorted according to $u$, where $\nu=\log K$ and $k\in \{0, 1\}^\nu$.  Then, 
 ${\cal A}^{H, H(k, \cdot)}$ can be simulated by an adversary ${\cal A}'$ with oracle access to $O_H$ and with inputs $k$ and set $H(S_k):=\{H(x)\mid x\in S_k\}$;    
 ${\cal A}^{H, H'(k, \cdot)}$ can be simulated by adversary ${\cal A}'$ with oracle access to $O_H$ and where inputs $k$ and  ${\bf y}$ for ${\bf y}=H'(S_k)$. The strategy of ${\cal A}'$ is as follows. Upon inputs ${\bf y}'$ (either $H(S_k)$ or $H'(S_k)$) and $k$,  ${\cal A}'$ forwards the random oracle query to his own oracle $O_H$ and answers the tag query $u$ with  $y'_u$.  Finally, ${\cal A}'$ outputs whatever ${\cal A}$ does. We note that $k$ is a representation of $S_k$ and  $H'$ is independent of $H$. Hence, the generalized O2H lemma (Lemma \ref{le: O2H}) in Appendix \ref{app: 0RO}   can be applied to bound the probability gap between the outputs of ${\cal A}'$ for  the two cases, which  is at most $2q_0\sqrt{\delta}$.  It remains to show that  $\delta$ in our setting is  $1/{K}$. By the description of ${\cal A}'$,  $\delta$ is actually the probability that $x'$ has a prefix $k$, where $x'$ is generated in the process: $i\leftarrow [q_0]$ and ${\bf y}$ uniformly random and run  ${\cal A}$ with access to $O_H$ and $O_{H'(k, \cdot)}$ (where $H'(S_k):={\bf y}$) and then measure the $i$th query of ${\cal A}$ with outcome  $x'. $ Here since ${\bf y}$ is uniformly random,  $H'$ is properly distributed (as independent of $H$). It is clear that,  prior to the measurement on the $i$th query, the view of ${\cal A}$ is independent of $k$ (as ${\bf y}$ is independent of $k$). Since $k$ is uniformly random, it equals the prefix of $x'$  with probability exactly  $1/K.$ Therefore, $\delta=\sum_{i=1}^{q_0} \frac{1}{q_0}\cdot \frac{1}{K}=1/K. $

To complete the theorem, it suffices to show that there exists ${\cal B}$ so that 
$\Pr({\cal A}^{H, H'(k, \cdot)}=1)=\Pr({\cal B}^{H(k, \cdot)}=1).$ Since $H$ and $H'$ are i.i.d, it  is equivalent to show that  
$\Pr({\cal A}^{H', H(k, \cdot)}=1)=\Pr({\cal B}^{H(k, \cdot)}=1).$ Since $H$ and $H'$ are independent, ${\cal B}$ can run  ${\cal A}$ and maintain $O_{H'}$ by himself. However, we want to make sure ${\cal B}$ simulates $O_{H'}$ with a polynomial sized  circuit. By Lemma \ref{le: Q=RF},  this can be done by a random polynomial of degree $2q_0$ degree. Then, a $H'$ query from ${\cal A}$ will be answered using the simulated $O_{H'}$ and tag query can be forward to his own tag oracle $O_{H(k, \cdot)}$. In this way, ${\cal B}$ simulates ${\cal A}$ with a circuit size  only polynomial additively more than ${\cal A}$, desired!     $\hfill\blacksquare$

\section{Authentication Model} \label{sect: model}

In this section, we introduce our  authentication model.  It allows adversary to have some side information about the message, as advocated in  \cite{DNS12,GYZ17}. It also captures the authentication of multiple quantum messages.  This explicitly indicates    the key reuse capability. We also allow the adversary to request to verify  his  authentication forgeries. This captures the concern that adversary could  learn the key information by observing if a forged authentication is accepted.

 \subsection{Syntax} \label{sect: syntax} 

\noindent {\bf Domains and Spaces. } Let ${\cal K}$ denote the {\em key} domain, ${\cal M}$ denote the (input) {\em message} domain, ${\cal F}=\{acc, rej\}$,  with $acc=0$ and $rej=1$,  denote the set of decision: acceptance ($acc$) and rejection ($rej$),  ${\cal Y}$  denote the {\em authentication  message} domain and ${\cal R}$ denote the domain of {\em nonce}.   For a set ${\cal G}$,  ${\cal H}_{{\cal G}}$ denotes  Hilbert space
${\cal H}[{\cal G}]$.  We also use ${\cal Z}$ to denote the domain for adversary's state. Hence, ${\cal H}_{{\cal M}}, {\cal H}_{{\cal Y}}$ and  ${\cal H}_{{\cal Z}}$, ${\cal H}_{\cal F}$ respectively denotes the message space, authentication  message space, adversary's state space and decision space. We remind the difference between space and domain: space stands for Hilbert space and domain stands for a set.

\vspace{.05in} \noindent {\bf Nonce. } In the classical  authentication, nonce is an element to avoid the replay attack.  In our model, we require that a nonce may occur at most once at an authentication sender  and at most once at a verifier, while the same nonce may occur at a sender and also a receiver. But the nonce evolving procedure is not authenticated. Sender can have an initial nonce $nonce$ and receiver can have  $nonce'$. Although the information given here about the nonce is enough for our model, still we give more details (e.g., how a nonce evolves) in  Appendix \ref{app: nonce}. 

\vspace{.10in} \noindent {\bf Authentication. } \quad An authentication system  is  an algorithm pair  (Auth$_k(r, \cdot)$, Ver$_k(r, \cdot))$ with secret $k\in {\cal K}$ and nonce $r$, where Auth$_k$ is the authentication    operator from ${\cal H}_{\cal M}\times {\cal R}$ to ${\cal H}_{\cal Y}$ and
Ver$_k$ is the verification operator from ${\cal H}_{\cal Y}\times {\cal R}$ to ${\cal H}_{{\cal M}}\otimes {\cal H}_{\cal F}.$ When the context is clear, we omit the nonce $r$.  The authentication scheme must be correct: for any $k\in {\cal K}, r\in {\cal R}$ and any $\rho\in D({\cal H}_{\cal M})$,  Ver$_k\circ \mbox{Auth}_k(r, \rho)=\rho\otimes \op{acc}$, where Auth$_k$ and Ver$_k$ use the same nonce $r$.
Assume that ${\cal H}_{\cal M}$ resides  in register $M$ and ${\cal H}_{\cal Y}$ resides  in register $Y$. For simplicity, assume ${\cal M}=\{0, 1\}^{\ell_1}$ for some $\ell_1$ and ${\cal Y}=\{0, 1\}^{\ell_2}$ with $\ell_2>\ell_1. $ Thus, ${\cal H}_{\cal M}\otimes \rv{0^{\ell_2-\ell_1}}\subseteq {\cal H}_{\cal Y}. $  By our convention in Section \ref{sect: quantum_intro}, $\rv{\psi}_M\in {\cal H}_{\cal M}$ can be written  as $\rv{\psi}_Y$. For fixed nonce $r\in {\cal R}$, Auth$_k$ is an isometry from ${\cal H}_{\cal M}$ to ${\cal H}_{\cal Y}$: $\mbox{Auth}_k^\dag\cdot  \mbox{Auth}_k=I$ (identity on ${\cal H}_{\cal M}$).   For given nonce $r$, let ${\cal V}_k$ be the space spanned by $\{\mbox{Auth}_k\rv{m}_Y\}_{m\in {\cal M}}$ and $\Pi_k$ be the projector from ${\cal H}_{\cal Y}$ onto ${\cal V}_k$.  If $\Pi_k$ can be efficiently implemented, we can naturally define   

{\small 
\begin{align}
\mbox{Ver}_k(\rho)=(\mbox{Auth}^\dag_k \cdot   \Pi_{k}) ({\rho})\otimes \op{acc}_F+\tr_Y\{(I-\Pi_{k}){\rho}(I-\Pi_{k})\}\otimes \rper\lper_Y \otimes \op{rej}_F,  \label{eq: syn-1}
\end{align}
}  
for ${\rho} \in D({\cal H}_{\cal M})\subseteq D({\cal H}_{\cal Y})$ (due to the embedding of state on $M$ to state on $Y$), where  $F$ is the register for verification decision and we assume for simplicity the verification input in $F$ is always $acc$ (i.e., 0).    When the input $\rho$ is an entanglement between  register $Y$ and other  registers $\bar{Y}$ (the set of registers in the global system, other than $Y$), $A\in \{\mbox{Auth}^\dag_k, \Pi_{k}, (I-\Pi_{k})\}$ should be understood as 
  $A_Y\otimes I_{\bar{Y}}$ by default.   We also define  Ver$^-_k(\rho)$ as  the accepted output:
\begin{align}
\rho\mapsto (\mbox{Auth}^\dag_k \circ  \Pi_{k})(\rho). \label{eq: syn-3}
\end{align}
In this paper, we will call Ver$_k$ and Ver$^-_k$ defined above {\em canonic}. 

This definition of canonical Ver$_k$ is restrictive. It needs to first validate the authentication codeword and then reverse $\mbox{Auth}_k$ back to its input. Broadly, a general verification function does not necessarily  work by reversing  $\mbox{Auth}_k$, just as  a classic verification of authentication does not necessarily re-compute the authentication message. Some  alternative ways might be more efficient. With this in mind, let ${\cal H}_{acc}^{(k)}\subset {\cal H}_{\cal Y}$ be the subspace (that is designated as the space acceptable by the verification procedure with key $k$). Then,  the verification operation Ver$_k$ can be defined in terms of a CPTP operator ${\cal D}_k: L({\cal H}_{acc}^{(k)})\rightarrow L({\cal H}_{\cal M})\otimes \op{0^{\ell_2-\ell_1}}$:  

{\small
\begin{align}
\mbox{Ver}_k(\rho)={\cal D}_k({Q}_k{\rho}{Q}_k)\otimes \op{acc}_F+\tr_Y\left\{(I-Q_{k}){\rho}(I-Q_{k})\right\}\otimes \rper\lper_Y \otimes \op{rej}_F,  \label{eq: gVer}
\end{align} 
}
where $Q_k$ is the projector from ${\cal H}_{\cal Y}$ to ${\cal H}_{acc}^{(k)}.$ Accordingly, Ver$^-_k$ will be defined as 
$\mbox{Ver}^-_k(\rho)={\cal D}_k({Q}_k{\rho}{Q}_k)$. We remark that Ver$_k$ needs to be complete: for any ${\rho}\in D({\cal H}_{\cal M})\otimes \op{0^{\ell_2-\ell_1}}$, it holds that $\mbox{Ver}_k\circ \mbox{Auth}_k(\rho)=\rho\otimes \op{acc}.$ 

\subsection{Security} \label{sect: secure} 

We now define  the security for quantum authentication.  We will capture the following adversarial behaviors. The adversary might try to learn the secret key through authentication and verification queries. Then, it will try to issue a challenge authentication  query and receive the response. Next, it will try to continue the learning queries. Finally, the adversary will use the learned knowledge to tamper the challenge authentication to an  authentication of another message. Toward this, we allow the adversary to  have side information about the challenge authentication  message,  through entanglement. The protocol is secure if the adversary  cannot do better than one who does not even ``read'' the challenge authentication message, not to say tampering it. We remind that the latter  can still impact  the authentication through operating on its own register that is entangled with the challenge authentication  message. But this will not cause an {\em authentication issue} and  is unavoidable. We also allow the adversary to forge an authentication message without a challenge authentication  query and succeed if this forgery is valid. Toward this, we need to make sure that the message in the forgery did not appear in any  authentication query.  In the literature, this is difficult as the challenger can not make a copy of a queried message due to no-clone theorem. In our model, this is easy as we only need to check if the nonce has been used or not. Especially, the authentication of  the same message with different nonces will be regarded as different authentications. This well matches the meaning of the  authentication in  the classical setting: the authentication of the same message at a different time is considered as a  different authentication.    

The formal model of authentication security is formulated  as a game between an adversary   ${O}$ and a challenger. Challenger initially takes $k\leftarrow {\cal K}$ and samples system parameters (such as  public-keys if any). Let $Z=Z_0Y_0F_0$ be the register for ${O}$ and  $Y_1$ be   the challenge register, where systems $Y_0$ and $Y_1$ are isomorphic to ${\cal H}_{\cal Y}$ and system $F_0$ is a qubit system for verification decision, isomorphic to ${\cal H}_{\cal F}$.  The initial state is ${\omega_{0}}=\op{0}_{ZY_1}$.   The model is specified as a sequence of operators updating the global state that is initially $\omega_0$; see Fig. \ref{fig: adv}.   In the model, we assume that $O$ will reset the $F_0$ register   to $\rv{acc}_{F_0}$ state after receiving each  verification response (e.g., by swapping  it with another unused qubit $\rv{0}$ in register $Z_0$) and  keep this state until the challenger changes it when processing   the next verification query.  Further, the authentication query uses the standard format of the superposition of $\rv{m, 0^t}_Y$ over  $m\in {\cal M}$ for some $t$.  This is for simplicity only as challenger can always measure  the last $t$ qubits and decline the query that is not in the format.   

\begin{table}
\centering 
\frametext{
\vspace{.10in} Adversary model is specified as  a sequence of operators updating the state (initially  ${\omega_{0}}$):
\begin{equation}
\omega_q=\mbox{Ver}^-\circ U_q\circ A_{q-1}\circ U_{q-1}\circ \cdots \circ A_1\circ U_1 (\omega_0),  
\end{equation} 
where  $A_i$ is the operator for  an authentication or verification query and $U_i$ is the operator of $O$ between adjacent  queries. Let $A_q=\mbox{Ver}_k^-$ for consistency.  Details follow. 
\begin{itemize}
\item  The query w.r.t.  $A_i$ will include a nonce $r_i$. A regular authentication  query is given on register $Y_0$  and a regular verification query is given on $Y_0$; a challenge authentication or verification query is given on $Y_1$. An authentication query will map its input $\omega$ (on $Y_0$ for a regular query, or, on  $Y_1$ for the challenge query) to $\mbox{Auth}_k(r_i, \omega)$. A regular verification query will map 
its input $\omega$ (on register $Y_0$) to $\mbox{Ver}_k(r_i, \omega)$  and a challenge verification query will map $\omega$ (on register $Y_1$) to $\mbox{Ver}^-_k(r_q, \omega)$. 

\item The same nonce $r$ cannot occur in two authentication   queries or two verification queries. But it can appear in  one authentication {\em and} one verification query.   

\item If the {\em challenge} authentication query occurs at query $A_J$ with variable $J\in [q-1]$, then the challenge verification query (to  Ver$^-_k$) needs to  have  $r_{q}=r_J$ (otherwise, the challenge authentication query loses its meaning). If no challenge authentication query is issued, then $r_q\ne r_i$ for any $i<q$.   

\item $U_i$ is the operator of $O$ between queries. $U_i$ for $i<q$ is a unitary on $Y_1Z$ register. $U_q$ is a unitary,  followed by a projector on $Y_1Z$ and possibly   tracing out part of $Z$ register to a dummy state.  
     
\item For convenience, denote the state right after  $U_i$ by $\omega'_{i}$ and the state right after $A_i$ by $\omega_i$.  
\end{itemize}    \label{fig: adv} 

}{Adversary Model}
\end{table}

When $q=1$, the adversary only makes one query (i.e., the challenge verification query). This is an {\em impersonation attack}. In this case, $U_1(\omega_0)$ is sent for verification.

The projector in $U_q$ is a natural way to capture the accumulated effect of some deferred adversarial measurements during the attack.  In the final challenge verification, we use Ver$^-_k$, instead of Ver$_k$,  to verify because  we only care about the accepted state in this query  and the game no longer continues after that. Before this, we use Ver$_k$ to verify because the game needs to continue even if the verification result is a reject. Our use of Ver$^-_k$ is in line with \cite{GYZ17}.

We call an adversary in  the above model  a {\bf full adversary}. We are only interested in a {\em quantum polynomial time} (QPT) oracle adversarial algorithm.  The  class of QPT full adversaries for an authentication protocol $\Xi$ is denoted by ${\cal FULL}(\Xi)$. When $\Xi$ is clear in the context, we denote it by ${\cal FULL}$  only. In addition, we denote the class of  adversaries that make at most  $q_s$ authentication and at most $q_v$ verification   queries for fixed $q_s, q_v,$  by ${\cal FULL}_{q_s, q_v}$.  We also define ${\cal FULL}_q=\cup_{q_s+q_v\le q} {\cal FULL}_{q_s, q_v}$.   

To define  the authentication security, we introduce   an {\em ideal adversary} w.r.t. ${O}\in {\cal FULL}$.
\begin{definition} A QPT oracle algorithm ${\cal S}$ is an {\bf  ideal adversary} for an authentication protocol $\Sigma$ w.r.t.  ${O}\in {\cal FULL}$, if it does the following. If $O$ makes a challenge authentication query at $A_J$ for some $J$, then ${\cal S}$ is identical to $O$ till $A_J$ and will not operate on  challenge register $Y_1$ after that. If $O$ never makes a challenge authentication  query, then ${\cal S}$ generates  the challenge verification query $\omega_q'$ by simply tracing  $Y_1$ in $\omega_{q-1}$ to a dummy invalid authentication message (say, $\op{\aleph}_{Y_1}$).  Further, ${\cal S}$ is initialized with secret key $k$.  The class of  ideal adversaries w.r.t.  ${O}$ is denoted by ${\cal IDEAL}_{O}$. The union of ${\cal IDEAL}_O$ over  $O\in {\cal FULL}$ is denoted by ${\cal IDEAL}$. 
\label{def: relative_adv}
\end{definition}

It is clear that an  ideal adversary cannot even read the  authentication register $Y_1$ if  a challenge authentication  query is indeed issued and hence cannot tamper it. If a challenge authentication  query is not issued, then ${\cal S}$ should not be able to succeed. This is well captured  by forcing ${\cal S}$ to reset  $Y_1$ register to an invalid dummy state. So the intuition of authentication security is well captured by our ideal adversary. We thus define the authentication security for an authentication  protocol as:   for any $O\in {\cal FULL}$, there is an ideal adversary ${\cal S}\in {\cal  IDEAL}_{O}$ that  can  do  as  well as $O$.

The ideal adversary is given the secret key intentionally, as the leakage model in \cite{GYZ17}. Our objective is to characterize authentication rather than key confidentiality. Since the ideal adversary is prohibited from accessing  the authentication register $Y_1$ after the challenge authentication query, providing him with the key does not enable him to violate the authentication  property. This restriction  isolates authentication from confidentiality and focuses solely on whether the adversary can produce a valid forgery, even if the  key might have been partially leaked in the real world. 

It should be emphasized that since ideal adversary is given $k$, the regular authentication and verification queries after the challenge authentication queries are no longer needed as it can do it with $k$ by himself. So $q$ in the ideal attack in fact is $J+1$, if a challenge  authentication query is issued. Further, if no challenge authentication query is issued, $q=1$.   

A careful reader might notice that the ideal adversary ${\cal S}$ is referenced to an adversary ${O}\in {\cal FULL}$. Our ideal adversary is intentionally defined relative to a concrete real adversary because our goal is to forge an authentication message, instead of  modelling   a full simulation-based ideal world. Further, we require the real and ideal adversaries  to  reach the same challenge authentication query  $A_{J}$ (if any). This is necessary. We cannot allow ${\cal S}$ to generate a challenge authentication  query freely (when Ver$_k$ is canonic): it can simulate the challenger interacting with ${O}$ and when ${O}$ outputs the final tampered authentication message to $\mbox{Ver}^-_k$, ${\cal S}$ verifies it using Ver$_k$ essentially (which will undo the authenticated part of the tampered authentication but keep the invalid part and tag the first part with  0 in register $F_0$ and the second part with  1). Then,  it  sends it as the challenge authentication query. After receiving the response, it traces out the part with mark 1 to a dummy state and sends the result to Ver$_k^-$.  It is easy to see that ${\cal S}$ will achieve the same result as ${O}$, no matter whether the authentication system is flawed or not.  In our definition, this attack is prevented as  they will issue  the same challenge authentication  query.

\begin{definition} An  authentication protocol $\Sigma=(\mbox{Auth}, \mbox{Ver})$ is {\bf secure} if the following holds.
\begin{itemize}
\item[\textbullet] \textsf{\em Correctness. }  For any $\rho\in D({\cal H}_{\cal M})$ and any $r\in {\cal R}$,   $$\mbox{\em Ver}_k(r, \mbox{\em Auth}_k(r, \rho))=\rho\otimes \op{acc}.$$

\item[\textbullet] \textsf{\em Soundness. } Let ${\omega_A}$ be $\omega_q$  involving  adversary $A$ in the adversary model. Then, for any QPT oracle algorithm ${O}\in {\cal FULL}$, there exists QPT oracle algorithm ${\cal I}\in {\cal IDEAL}_{O}$ so that ${\omega_{O}}$ and ${\omega_{\cal I}}$ on $Y_1Z$, viewed as ensembles over  sampled classical system parameters and the secret key $k$,   are indistinguishable for every QPT distinguisher $D$:  
  \begin{equation}
  |\Pr(D(\omega_O)=1)-\Pr(D(\omega_{\cal I})=1)|={\bf negl}(\nu),  \label{eq: sec-1}
  \end{equation}   
where the probability is over the measurement uncertainties of $D, O$ and ${\cal I}$ and the randomness of the sampled classical  system parameters and  the shared secret key.   
    
    \end{itemize}
Further, given $q\ge 1$,  $\Sigma$ is {\bf $q$-secure} if it is correct and sound w.r.t.  ${\cal FULL}_{q}$. \label{def: sec}
\end{definition}

\noindent {\bf Remark. }  Two  subtle issues in the definition deserve a discussion.

First, when a challenge authentication  query has never been issued,   the ideal adversary will define the query to Ver$^-$ to be a dummy state $\op{\aleph}_{Y_1}$ and hence the verification result is 0. Then, to be secure, it requires the real attack involving $O$ must result in   $\omega_{q}\approx 0$. That is, a forgery cannot pass the verification. Especially,  an impersonation adversary   (i.e., ${O}\in {\cal FULL}_{0, 1}$) must fail.

Second,  the  register of an ideal adversary might need extra ancilla register (other than $Z$ for $O$) in order to approximate $O$.  But before the challenge verification, the ideal adversary needs to trace out the ancilla register in order to be comparable with $O$.  

\subsection{Relating to   Known Security Models}  

Our goal  is to formulate a reasonable security model  that can support multi-authentication, multi-verification as well as the adversarial entanglement with the authentication message. We are not trying   to seek  the  strongest authentication model. 

Our model is quite motivated by Garg et al. \cite{GYZ17}.  The key leakage model in \cite{GYZ17} requires that  ${\bf E}_k(\op{k}\otimes \mbox{Verk}^-_k \circ O\circ \mbox{Auth}_k (\rho))$ with a real adversary  $O$ is close in trace distance to ${\bf E}_k(\op{k}\otimes \mbox{Verk}^-_k \circ {\cal I}_k\circ \mbox{Auth}_k (\rho))$ with an ideal adversary ${\cal I}_k$ that is given key $k$. This definition considers only a single authentication without verification query (other than the final challenge verification). Since states $\{\op{k}_k\}$ have mutually orthogonal supports, 
\begin{align} 
&|{\bf E}_k(\op{k}\otimes \mbox{Verk}^-_k \circ O\circ \mbox{Auth}_k (\rho))-{\bf E}_k(\op{k}\otimes \mbox{Verk}^-_k \circ {\cal I}_k\circ \mbox{Auth}_k (\rho))|_1\\
=&{\bf E}_k(|\mbox{Verk}^-_k \circ O\circ \mbox{Auth}_k (\rho)- \mbox{Verk}^-_k \circ {\cal I}_k\circ \mbox{Auth}_k (\rho)|_1). \label{dis-1}
\end{align}
 Dupuis et al. \cite{DNS12} has a similar adversary model as \cite{GYZ17} but quantifies  by average over $k$ inside the trace distance at Eq. (\ref{dis-1}). Our model, when reduced to {\em exactly} one authentication, requires   $\mbox{Verk}^-_k \circ O\circ \mbox{Auth}_k (\rho)$ and  $\mbox{Verk}^-_k \circ {\cal I}_k\circ \mbox{Auth}_k (\rho)$, viewed as ensembles over $k$ (broadly also over the sampled system parameters), are indistinguishable by QPT. Thus, our formulation uses computational indistinguishability of ensembles rather than the average trace-distance criterion used in \cite{GYZ17} or the  trace distance of the average state in \cite{DNS12}.   In the general model, we require that the indistinguishability holds when adversary $O$ can issue multi-authentication queries and multi-verification queries. Further, to distinguish the queries, we use nonce.  The ideal adversary in the total-authentication formulation of \cite{GYZ17} is not given the secret key, whereas our ideal adversary is allowed to use \(k\). Thus, our ideal-adversary class is larger. Nevertheless, the ideal adversary is still restricted from modifying the authenticated register after the challenge authentication query. Giving him the key therefore does not allow him to violate the authentication property.  

The quantum accessible MAC that maps $\sum_{m} \alpha_m \rv{m, 0}\mapsto  \sum_{m} \alpha_m \rv{m, \mbox{MAC}_k(m)}$  in Boneh and Zhandry \cite{BZ13} demands that the adversary with $q$ authentication queries cannot produce $q+1$ pairs of $(m, \mbox{MAC}_k(m)).$ This model does not consider the measurement attack that measures $\sum_m \alpha_m \rv{m, \mbox{MAC}_k(m)}$ in the computational basis, which gives the authentication of a message $m$ that is not directly queried.  Our model (also \cite{GYZ17,DNS12})  avoids this attack. Given $\sum_m \alpha_m \mbox{Auth}_k\rv{m}$, under the ideal adversary, the authentication message will be verified to $\sum_m \alpha_m \rv{m}$. By our  security requirement, the tampered authentication message under the real adversary  has to be verified   to the same result. That is, under the real adversary, the message to be authenticated cannot be changed and hence it is impossible to output a projected input.  We remark that for the entangled message $\sum_i \rv{\psi_i}_{Y_1}\rv{i}_Z$ (with $\{\rv{i}\}_i$ being the computational basis on register $Z$) that is authenticated to $\sum_i \mbox{Auth}_k\rv{\psi_i}\otimes \rv{i}$, the ideal adversary can measure $Z$ register to result in authenticating that is verified to $\rv{\psi_i}$ and hence the real adversary $O$ also can do the same thing. But this is not an attack because the authenticated input in view of receiver is still $\sum_i \op{\psi_i}$, which is the same before and after the attack. 

Alagic et al \cite{AMRS20} proposed a blind-unforgeability notion that requires the forgery to authenticate  a classical message $m$ that has not been queried in a superposition. This model avoids the measurement attack on Boneh-Zhandry model.  However, since their required  forgery is on a classical message, it does not capture the attack that  the forgery is on a queried superposition with modified  weights. For example, the adversary might make a challenge authentication query on $\rv{\psi}=\frac{1}{\sqrt{2}} (\rv{0}+\rv{1})$ but creates a valid forgery on message $\rv{\psi'}=\frac{1}{2}\rv{0}+\frac{\sqrt{3}}{2}\rv{1}$. Their model does  not classify the protocol suffering  this attack as insecure. In our model, this missing event is avoided because the decoded messages under the ideal adversary and under the real adversary respectively are $\rv{\psi}$ and $\rv{\psi'}$,  which  are certainly distinguishable and  does not meet our security requirement.

\subsection{An Impersonation Attack Implies a Substitution Attack } \quad  In the classical setting, an  impersonation attack implies a substitution attack: the adversary can first take a random message $m\in {\cal M}$ and submit for an authentication   query; then, it activates an impersonation adversary to generate an authentication $\sigma_0$ and outputs it as his forgery. It is successful if $\sigma_0$ is valid and $\mbox{Ver}_k(\sigma_0)\ne m$. This occurs with probability at least $\Pr(\mbox{Ver}_k(\sigma_0)\ne \perp)/2$ (i.e., the half  impersonation success probability), as $m$ is random and $|{\cal M}|\ge 2$ (note: $|{\cal M}|=1$ does not need an authentication at all). Motivated by this classical idea, we transform a quantum impersonation attack to a quantum substitution attack. This formally  answers the question in \cite{Portman17} under  our security model.  

\begin{theorem} Let $(\mbox{\em Auth}, \mbox{\em Ver})$ be a quantum  authentication protocol with message ${\cal M}$ with $|{\cal M}|\ge 2$. If there exists some  ${\cal O}\in {\cal FULL}_{0, 1}$ that breaks the authentication protocol for every fixed nonce, then there exists  some ${\cal A}\in {\cal FULL}_{1, 1}\backslash {\cal FULL}_{0,1}$ that breaks it for every fixed nonce too.     \label{thm: im2sub}
\end{theorem}

\vspace{.05in} \noindent \noindent {\bf Proof. } We consider a full adversary  ${\cal A}_0\in {\cal FULL}_{1, 1}\backslash {\cal FULL}_{0, 1}$ that uses ${\cal O}\in {\cal FULL}_{0, 1}$ as a subroutine. We fix  nonce $r$.  ${\cal A}_0$ sends $\op{0}_{Y_1}$ with $r$ for a challenge authentication   query and obtains $\op{c_{0k}}_{Y_1}$, where $k$ is the secret. Then, it invokes  ${\cal O}$ to generate a forgery ${\varphi}_{Z'Y'_1}$ w.r.t. nonce $r$ and ${\cal O}$'s challenge register $Y_1'$ and ${\cal O}$'s register $Z'$, which is assumed to result in  ${\varphi'}_{Z'Y'_1}$ after $\mbox{Ver}^-_k.$  Let ${\psi_0}_{Z'Y'_1Y_1}={\varphi}_{Z'Y'_1}\otimes \op{c_{0k}}_{Y_1}$. ${\cal A}_0$ applies a swap gate on ${\psi_0}_{Z'Y'_1Y_1}$ to obtain ${\psi'_0}_{Z'Y'_1Y_1}={\varphi}_{Z'_1Y_1}\otimes \op{c_{0k}}_{Y'_1}$. It outputs ${\psi'_0}_{Z'Y'_1Y_1}$ as his forgery. The verification using $\mbox{Ver}_k^-$ (on $Y_1$) will turn it to  ${\Psi_0}={\varphi'}_{Z'Y_1}\otimes \op{c_{0k}}_{Y'_1}$, which is the final output of the real game with ${\cal A}_0$.    Now we consider any ideal adversary ${\cal I}\in {\cal IDEAL}_{{\cal A}_0}.$ Since ${\cal A}_0$ has made the challenge authentication query $\op{0}$, the forgery of ${\cal I}$, after verification (using  Ver$^-_k$),   must have a format of $\Psi_0'=\op{0}_{Y_1}\otimes {\omega}$. Finally, we define a distinguisher ${\cal D}_0$ that, given  a state $\Psi$,  does the following. It measures $\Psi$ on register $Y_1$ in the computational basis and obtains an outcome $i$. If $i\ge 2$, it outputs 0/1 randomly; otherwise, it outputs $i.$ Let $Z=Z'Y'_1$ and $p_i:={\bf E}_{\Theta}(\tr_{Z}(\lv{i}\Psi_0\rv{i}_{Y_1}))={\bf E}_\Theta(\tr_{Z'}(\lv{i}\varphi'_{Z'Y_1}\rv{i}_{Y_1})),$  where $\{\rv{i}_{Y_1}\}_i$ is the computational basis of the system on  $Y_1$ and  $\Theta$ is the set, consisting of sampled classical system parameters and secret key $k$ and the equality holds as $\op{c_{0k}}_{Y'_1}$ is traced to 1. Notice that ${\cal D}_0$, given $\Psi_0'$, never outputs 1. Thus, 
\begin{equation}
\textsf{Adv}^{{\cal A}_0}({\cal D}_0):=|\Pr({\cal D}_0(\Psi_0)=1)-\Pr({\cal D}_0(\Psi_0')=1)|=\frac{1}{2}\sum_{i\ge 2} p_i+p_1. 
\end{equation} 

Similarly, we can consider an adversary ${\cal A}_1$ that sends $\op{1}$ for an authentication query and follows the strategy of ${\cal A}_0$, obtains $\Psi_1=\varphi'_{Z'Y_1}\otimes \op{c_{1k}}_{Y_1'}$ after the final verification by Ver$_k^-$. Notice $p_i={\bf E}_\Theta(\tr_{Z'}(\lv{i}\varphi'_{Z'Y_1}\rv{i}))={\bf E}_{\Theta}(\tr_{Z}(\lv{i}\Psi_1\rv{i})),$ where the equality holds as $\op{c_{1k}}_{Y'_1}$ in $\Psi_1$ is traced to 1.   We also define a distinguisher ${\cal D}_1$, upon input $\Psi$, acts similarly as ${\cal D}_0$, except whenever the measurement outcome $i<2$, it outputs $1-i.$  Then, we have 

\begin{equation}
\textsf{Adv}^{{\cal A}_1}({\cal D}_1):=|\Pr({\cal D}_1(\Psi_1)=1)-\Pr({\cal D}_1(\Psi_1')=1)|=\frac{1}{2}\sum_{i\ge 2} p_i+p_0, 
\end{equation} 
where $\Psi_1'$ is the verified state involving an arbitrary  ideal adversary and ${\cal D}_1(\Psi_1')$ will never output 1 (similar to the case of ${\cal D}_0$ on $\Psi_0'$). 

Notice that $\sum_{i\ge 0} p_i={\bf E}_{\Theta}(\tr(\varphi'_{Z'Y'_1})).$  Hence, if $p_0\le p_1$,  then $\textsf{Adv}^{{\cal A}_0}({\cal D}_0)\ge \frac{1}{2} {\bf E}_{\Theta}(\tr(\varphi'_{Z'Y'_1}))$; otherwise, $\textsf{Adv}^{{\cal A}_1}({\cal D}_1)\ge \frac{1}{2} {\bf E}_{\Theta}(\tr(\varphi'_{Z'Y'_1})).$  Then, for a {\em fixed} impersonation adversary  ${\cal O}$, it is determined which of them will hold. W.L.O.G., assume $p_0\le p_1$ so   $\textsf{Adv}^{{\cal A}_0}({\cal D}_0)\ge \frac{1}{2} {\bf E}_{\Theta}(\tr(\varphi'_{Z'Y'_1})).$
Then, given ${\cal O}$, there exists ${\cal A}$ (which is ${\cal A}_0$) so that for any ideal adversary ${\cal I}$, there exists a QPT distinguisher ${\cal D}$ (which is ${\cal D}_0$) with advantage at least $\frac{1}{2}{\bf E}_{\Theta}(\tr(\varphi'_{Z'Y'_1})),$ where the QPT runtime of ${\cal D}_0$ is evident as it mainly only measures $\Psi$ in the computational basis of  $Y_1$.  

Finally,   ${\bf E}_{\Theta}(\tr(\varphi'_{Z'Y'_1}))$ is non-negligible, because  the distinguisher's  advantage of the impersonation attack of ${\cal O}$  over an ideal adversary (who will simply output an invalid authentication, resulting in zero after verification), where the distinguisher can simply measure $Y_1'$ register of the given output of either 0 (for the ideal output) or $\varphi_{Z'Y_1'}$ (for the output due to ${\cal O}$) and output 1 for any non-empty outcome. Since the ideal attack always has the empty measurement outcome,  ${\bf E}_{\Theta}(\tr(\varphi'_{Z'Y'_1}))$ is the distinguisher's distinguishing advantage. Thus, $\textsf{Adv}^{\cal A}({\cal D})$ is non-negligible. This contradicts the security of (Auth, Ver). $\hfill\square$

\subsection{Alternative Formulation of Canonical Ver$_k$} \label{sect: alter-ver}

The security model admits verification queries on register $Y_0F_0$. The verification operation results in a mixed state, even if the input state is pure. This is not convenient  for our analysis later. We are concerned with the canonical verification at Eq. (\ref{eq: syn-1}) as it will be used in analyzing the AQA framework later. In this section, we try to formulate it in two stages: a unitary and a project measurement. The measurement can be delayed arbitrarily due to the deferred measurement principle. In our analysis of AQA,  we will use this unitary verification  during a game hopping transit. This makes the intermediate states in the security model pure.  Toward this,  we will consider the verification on $Y_0F_0$ of state $\rho$ on registers $ZY_1=Z_0Y_0F_0Y_1$ in the security model.  Define   
\begin{align}
\mbox{Ver}'_k&=\mbox{Auth}_k^\dag\circ \Pi_k\otimes I_{F_0}+(I_{Y_0}-\Pi_k)\otimes X_{F_0},  \quad \mbox{on registers } Y_0F_0   \label{eq: syn-6}\\
 \mbox{cSWAP}_{BY_0F_0}&=I_{BY_0}\otimes \op{0}_{F_0}+\mbox{SWAP}_{BY_0}\otimes \op{1}_{F_0}, \label{eq: syn-7}  
\end{align} 
where $B$ is a new  ancilla register (external to   $ZY_1$) that  is initialized to $\sper$ and $X_{F_0}$ is the NOT gate on $F_0$ and $\mbox{SWAP}_{BY_0}$ is the SWAP gate on $BY_0$ registers, and Auth$_k$, $\Pi_k$ operate on $Y_0$.   

Then,  Ver$_k$ can be obtained by first applying unitary   $\mbox{Ver}_k'$ on $Y_0F_0$ and then unitary $\mbox{cSWAP}_{BY_0F_0}$ and finally tracing  out $B$ register.   
To see this, assume that we want to verify the  $Y_0$ system in $\rv{\psi}_{Z_0Y_0Y_1}$. First,  
\begin{align} 
\mbox{Ver}'_k\rv{\psi}\rv{0}_{F_0}=(\mbox{Auth}_k^\dag\circ \Pi_k)_{Y_0}\rv{\psi}\rv{0}_{F_0}+(I-\Pi_k)_{Y_0}\rv{\psi}\rv{1}_{F_0},  \label{eq: syn-2}
\end{align} 
where $(A)_{Y_0}$ is the operator $A$, applied on $Y_0$ register. 
Then,  after $\mbox{cSWAP}_{BY_0F_0}$,  it becomes 
 \begin{align}
(\mbox{Auth}^\dag_k\circ  \Pi_k)_{Y_0}\rv{\psi}_{Z_0Y_0Y_1}\rv{0}_{F_0}\sper_{B}+[(I-\Pi_k)_{B}\rv{\psi}]_{Z_0BY_1}\rv{1}_{F_0}\sper_{Y_0},    \label{eq: syn-4}
\end{align} 
where $(I-\Pi_k)_B$ is the operator on $B$ register. 
Finally, since $\perp\not\in {\cal Y}$, applying $\tr_{B}$ gives  
{\small 
 \begin{align}
\mbox{Auth}^\dag_k \circ  \Pi_k(\op{\psi})\otimes \op{0}_{F_0}+\tr_{Y_0}\Big{(}(I-\Pi_k)\op{\psi}_{Z_0Y_0Y_1}(I-\Pi_k)\Big{)}\otimes \op{1}_{F_0}\otimes \rper\lper_{Y_0},    \label{eq: syn-5}
\end{align}
}    
 where the unspecified $\mbox{Auth}^\dag_k,  \Pi_k$ and $1-\Pi_k$ operate on $Y_0$ by default. This is exactly $\mbox{Ver}_k$ on $\op{\psi}$.

\section{The AQA Framework} \label{sect: frame}

In this section, we present an  Auth-QFT-Auth (AQA) authentication framework, which generalizes   the AQA protocol  \cite{GYZ17} by replacing   the original  Wegman-Carter functions with general functions and introducing a nonce. We show that as long as these functions satisfy certain conditions, the framework will be secure.

Let $k=(k_1, k_2)\leftarrow {\cal K}^2$ be the secret.  Let $g(k_1, \cdot): {\cal M}\times \{0, 1\}^{\nu}\rightarrow {\cal T}_1 $ be a keyed function with secret $k_1$ and  $f(k_2, \cdot): {\cal M}\times {\cal T}_1\times  \{0, 1\}^{\nu}\rightarrow {\cal T}_2 $ be a keyed function with secret $k_2$. Let $\rv{\rho}_{YZ}$ be the authentication input that is an entanglement on register $Z$ and $Y$ with $Y=MT_1T_2$, where $M$ is the message register and $T_1, T_2$ are the tag registers for $g$ and $f$ respectively. Let the Schmidt decomposition of $\rv{\rho}_{YZ}$ be

\begin{align}
\rv{\rho}_{YZ}=\sum_{z} \sqrt{\lambda_z} (\sum_{m\in {\cal M}} \alpha_{zm} \rv{m}_{Y})\otimes \rv{\psi_z}_Z,
\end{align}
where $\{\rv{\psi_z}\}_z$ is a set of orthonormal states of cardinality  at most $|{\cal M}|$ and $\sum_z\lambda_z=1$ and  Recall that, as a convention,  $\rv{m}_Y$ represents $\rv{m}_M\rv{0}_{T_1T_2}$. Assume that  Alice will authenticate $\rv{\rho}_{YZ}$ to Bob using  nonce $r\in \{0, 1\}^\nu$. The protocol proceeds as follows. 
\begin{itemize}

\item[1.] ({\em inner authentication}) \quad Upon input $\rv{\rho}_{YZ}$, Alice uses $k_1$ to update it  as
\begin{align}
\sum_{z} \sqrt{\lambda_z} (\sum_{m\in {\cal M}} \alpha_{zm} \rv{m, g(k_1, m|r)}_Y)\otimes \rv{\psi_z}_Z,
\end{align}
 \item[2.] ({\em Fourier transform}) \quad Alice then makes a QFT on $Y$ register, giving 
\begin{align*}
\frac{1}{\sqrt{MT_1}} \sum_{z} \sqrt{\lambda_z} (\sum_{m\in {\cal M}, x\in {\cal M}\times {\cal T}_1} \alpha_{zm} (-1)^{(m, g(k_1, m|r))\cdot x} \rv{x}_Y)\otimes \rv{\psi_z}_Z,
\end{align*}
where we overload registers $MT_1T_2$ as $M=|{\cal M}|$ and $T_b=|{\cal T}_b|$ for $b=1, 2$ with no confusion.

\item[3.] ({\em outer authentication}) \quad Alice finally uses $k_2$ to update the state as $\rv{\sigma}=$ 
\begin{align}
\frac{1}{\sqrt{MT_1}} \sum_{z} \sqrt{\lambda_z} (\sum_{m, x} \alpha_{zm} (-1)^{(m, g(k_1, m|r))\cdot x} \rv{x, f(k_2, x|r)}_Y)\otimes \rv{\psi_z}_Z \label{eq: AQA-1} 
\end{align}
 and sends it to Bob.  Bob then verifies $\rv{\sigma}$ and outputs Ver$_k(\op{\sigma})$.

\end{itemize}

\section{Security of the AQA Framework}  \label{sect: sec}

In this section, we analyze  the security of  the AQA framework. Our main result is to reduce the full adversary against AQA to certain properties of $f$ and $g$.    
\subsection{Definitions}

We first define a {\em computational-basis-respecting adversary} for an authentication protocol. This is a passive adversary against the protocol that only reads the authentication message of the challenge register in the computational basis.    
\begin{definition}
 A computational basis-respecting authentication adversary ${\cal A}$  is a QPT oracle algorithm similar to a full adversary, except the following. If ${\cal A}$ makes a challenge authentication query at $A_J$, then $U_j$ for $J<j\le q$ is a unitary  of  form  $V=\sum_i  \op{i}_{Y_1}\otimes V_i$ with $V_i$ being unitary on his register $Z$. In case of $j=q$, it can be  further followed by a projector  on $Z$ register and possibly also by a tracing operation on part of $Z$,  where $\{\rv{i}\}_i$ is the computational basis on  register $Y_1$.  If ${\cal A}$ does not make a challenge authentication query, then it is identical to a full adversary. 
 The class of all such adversaries is denoted by ${\cal COMP}.$ \label{def: basis-resp}
\end{definition}
Recall in Fig. \ref{fig: adv}, the state right after $U_i$ is $\omega'_{i}$ and the state right after $A_i$ is $\omega_i$. 
 Similar to ${\cal IDEAL}_{O}$, we can also define ${\cal COMP}_{O}$ for any ${O}\in {\cal FULL}:$  the adversary's operators and queries,   till the challenge authentication query at $A_J$, collide with that of $O$. We emphasize that  ${\cal COMP}_O$ and ${\cal COMP}$ adversaries are not given the secret key $k$, unlike ${\cal IDEAL}_O$ or ${\cal IDEAL}$. When we mention ${\cal COMP}$ or ${\cal FULL}$, it is with respect to a specific authentication protocol $\Xi$. Formally, we should write ${\cal COMP}(\Xi)$ for    ${\cal COMP}$  and  ${\cal FULL}(\Xi)$ for ${\cal FULL}$. But when the context is clear, we omit $\Xi$. 

We then introduce the class ${\cal FULL}^G$. This is similar to ${\cal FULL}$ adversaries, except that it can also query   the (quantum or classical) oracle $G$. Similarly, we can define ${\cal COMP}^G$, ${\cal COMP}_O^G$. It is also straightforward to adapt to the case of  two or more accessible oracles.

A keyed function $f(k,\cdot)$ naturally {\em induces}  an authentication protocol: given a nonce $r$,  Auth$_k\rv{m}_Y=\rv{m, f(k, m|r)}$  and Ver$_k\rv{m, t}_Y=\rv{m}_Y\rv{acc}_F$ or $\rper_Y\rv{rej}_F$, depending on whether $t$ is valid. We use ${\cal FULL}(f), {\cal FULL}_O(f), {\cal FULL}^G(f),  {\cal FULL}^G(f)$ to represent the corresponding adversary class with respect to the authentication protocol induced by $f$. Similarly, we can define the corresponding variants for    ${\cal COMP}$.    

We next  introduce  the  notion of  {\em reduction} to relate  ${\cal FULL}^G$  and ${\cal COMP}^G$. This is to formalize the intuition: whatever achievable  by  $O\in {\cal FULL}^G$, can  be achieved by some adversary from    ${\cal COMP}^G_O$. 

\begin{definition}  Let $f(k,\cdot): {\cal M}\times {\cal R}\rightarrow {\cal T}$ be a keyed function with $k \leftarrow {\cal K}$ and $G$ be a classical or quantum oracle. We say $f$ is {\bf $({\cal FULL}^{G}, {\cal COMP}^{G})$-reducible} if for any ${O}\in {\cal FULL}^{G}(f)$, there exists ${\cal I}\in {\cal COMP}^{G}_O(f)$ so that  ${\omega_{O}}$ and ${\omega_{\cal I}}$ are indistinguishable, where the key of $f$ is independent of $G$,  both $O$ and ${\cal I}$ will not make a query of $*|r_J$ to $G$ if a challenge authentication query is made by $O$ (and ${\cal I}$) at some $A_J$ with nonce $r_J$, and  the  distinguisher can make a single query to $G$.  \label{def: reduc}
\end{definition}

In this reducibility, the restriction of no query of form $*|r_J$ from ${\cal I}$ to $G$ while  allowing one query from the distinguisher to $G$  is awkward. However, we need  these restrictions in the game hopping reduction for our security theorem.    

\subsection{Security Theorem}
In this section, we prove  the security theorem for the AQA authentication framework. A high-level overview is given in the introduction. Here we give a more technical outline. 

\vspace{.05in} \noindent {\em The Idea. }  \quad 
 For any adversary $O\in {\cal FULL}$, we need to present an ideal adversary ${\cal I}_{ideal}\in {\cal IDEAL}_O$ so that the challenge verification query from ${\cal I}_{ideal}$ will lead to a similar final output as from $O$. The proof uses the sequence of game technique. First of all, $O$ can be simulated by $O_f \in {\cal FULL}^{g(k_1, \cdot)}(f)$, by simulating  the authentication and verification queries for AQA through accessing to  $f(k_2, \cdot)$ and $g(k_1, \cdot)$ oracles. Then, since $f(k_2, \cdot)$ is $({\cal FULL}^{g(k_1, \cdot)}, {\cal COMP}^{g(k_1, \cdot)})$-reducible, this $O_f$ can be simulated by ${\cal I}_f\in {\cal COMP}_{O_f}^{g(k_1, \cdot)}$. Since $O, O_f, {\cal I}_f$ reaches the same global state right after the challenge authentication query, ${\cal I}_f$ can be interpreted as an adversary ${\cal I}\in {\cal COMP}_O^{f(k_2,\cdot), g(k_1, \cdot)}$, where the oracles $g, f$ can only be called after the challenge authentication queries.  Then, we try to prove that this ${\cal I}$ can actually be simulated by an ideal adversary ${\cal I}_{ideal}\in {\cal IDEAL}_O$.  Toward this, we do the analysis of ${\cal I}$. Firstly,  since $g(k_1, \cdot)$ is pseudorandom, we replace it with a complete random function (i.e., random oracle)  $g(\cdot ).$  Secondly, since a random oracle is perfectly indistinguishable from its superposition version (i.e., standard random oracle in \cite{Zha19}), we can replace $g(\cdot)$ by its standard random oracle counterpart.  Suppose ${\cal I}$ will issue a challenge authentication query $\omega_{J}'$. Further, the authentication oracle is isometry and the verification oracle can be made unitary from the alternative verification at Section \ref{sect: alter-ver}. Hence, we can assume that the intermediate global state is always a pure state. Then, by Schmidt decomposition,  we can especially write the challenge authentication query $\rv{\omega'_J}$  into a format:   

\begin{align}
\rv{\omega'_{J}}=&\sum_{zg}\sqrt{\lambda_{zg}}\left(\sum_{{m}} \alpha_{zmg} \rv{m}_{Y_1}\right) \rv{\psi_{zg}}_{Z}\rv{g}_D,  \label{eq: gQf-02.PRE-1}
\end{align} 
After the query, it becomes 
\begin{align} 
\rv{\omega_{J}}=&\frac{1}{\sqrt{MT_1}}\sum_{zg}\sqrt{\lambda_{zg}}\sum_{{mu:\ g(m|r_q)=t}} \alpha_{z{mg}} (-1)^{({m}, {t})\cdot u}\rv{u, f(k_2, u|r_q)}_{Y_1} \rv{\psi_{zg}}\rv{g}_D,  \label{eq: gQf-02.PRE-2}
\end{align}
where we have used the fact the nonce $r_J$ in the challenge authentication query is equal to the nonce $r_q$ in the challenge verification query. 
Then, it applies the computational-basis-preserving unitary $V$ with respect to $Y_1$ register, which integrates all the regular authentication and verification queries after query $A_J$ and the intermediate unitaries. Notice that random oracle query only reads $\rv{g}_D$ and does not modify it. So  $V$ can be written as a format of  $\sum_{i, g} \op{i}_{Y_1}\otimes V_{ig}\otimes \op{g}$ with unitaries $V_{ig}$ on $Z$ and this, together with the final projector $\Pi$ (on $Z$),   transforms $\rv{\omega_J}$ to  
\begin{align} 
\rv{\omega_{\cal I}'}=&\frac{1}{\sqrt{MT_1}}\sum_{zg}\sqrt{\lambda_{zg}}\sum_{{mu:\ t=g(m|r_q)}} \alpha_{z{mg}} (-1)^{({m}, {t})\cdot u}\rv{u, f(k_2, u|r_q)}_{Y_1} \rv{\psi_{uzg}}_Z\rv{g}_D,  \label{eq: gQf-02.PRE-3}
\end{align}
After verifying the outer authentication, it will change $\rv{u, f(k_2, u|r_q)}_{Y_1}$ to $\rv{u}_{Y_1}.$ Further, the inverse Fourier transform on $\rv{u}_{Y_1}$ and the verification of the inner authentication on register $Y_1$ will change $\rv{\omega_{\cal I}'}$ to 
\begin{align} 
\rv{\omega_{\cal I}}=&\frac{1}{{MT_1}}\sum_{zg}\sqrt{\lambda_{zg}}\sum_{{mu:\ t=g(m|r_q) \& b=g(a|r_q)}} \alpha_{z{mg}} (-1)^{({m+a}, {t+b})\cdot u}\rv{a}_{Y_1} \rv{\psi_{uzg}}_Z\rv{g}_D,  \label{eq: gQf-02.PRE-4}
\end{align}
We can write $\rv{\omega_{\cal I}}=\rv{\omega_{ideal}}+\rv{\omega_{error}}$, where $\rv{\omega_{ideal}}$ corresponds to the part with $m=a$ (so only item with $b=t$ kept) and $\rv{\omega_{error}}$ corresponds to the part with $m\ne a$. Specifically, 
\begin{align}
\rv{\omega_{ideal}}&=\sum_{zg}\sqrt{\lambda_{zg}}\sum_{{m}} \alpha_{z{m}g} \rv{m}_{Y_1}\otimes  \frac{1}{MT_1}\sum_u\rv{\psi_{uzg}}_{Z}\rv{g}_D \\ 
\rv{\omega_{error}}&=\frac{1}{MT_1}\sum_{zg}\sqrt{\lambda_{zg}}\sum_{{uma:  m\ne a, t=g(m|r_q) \& b=g(a|r_q)}} \alpha_{z{m}g} (-1)^{({m+a}, {t+b})\cdot u}\rv{a}_{Y_1} \rv{\psi_{uzg}}_{Z}\rv{g}_D.     \label{eq: gQf-10}
\end{align}
  Comparing $\rv{\omega_{ideal}}$ with Eq. (\ref{eq: gQf-02.PRE-1}), we can see that they differ only in the register $Z$, which can be achieved by an ideal adversary ${\cal I}_{ideal}\in {\cal IDEAL}_O$. That is, there exists an ideal adversary ${\cal I}_{ideal}$  that follows the real adversary $O$, up to the challenge authentication query and then follows its own strategy to achieve $\rv{\omega_{ideal}}$. If we can show that $||\rv{\omega_{error}}||$ is small, then this ideal adversary reaches the output that is close to the output reached by adversary ${\cal I}$. Now we show that $||\rv{\omega_{error}}||$ is small. The key point is that $V$ only makes a random oracle query of  $*|r$ with $r\ne r_q$, which is required in the $({\cal FULL}^{g(k_1, \cdot)}, {\cal COMP}^{g(k_1, \cdot)})$-reduction of $f$ to adversary ${\cal I}_f$, inherited by ${\cal I}$ (when it tries to simulate ${\cal I}_f$). Let $ B={\cal M}\times \{r_q\}$ and we separate $g$ as functions over $\{a|r_q\}, \{b|r_q\}, B-\{a|r_q, b|r_q\}$ and $\bar{B}={\cal M}\times {\cal R}-B$ and also split  the random oracle register $D$ of $g$ according to the partitioned subsets. With this in mind, we can rewrite $\rv{\omega_{error}}$ as 

{\small 
\begin{align} 
\rv{\omega_{error}}&=\frac{1}{MT_1^2}\sum_{zg_{\bar{B}}}\sqrt{\lambda_{zg_{\bar{B}}}}\sum_{{umab, m\ne a}} \alpha_{z{m}g_{\bar{B}}} (-1)^{({m+a}, {t+b})\cdot u}\rv{a}_{Y_1} \rv{\psi_{uzg}}_{Z}\rv{g_{\bar{B}}}_{D_{\bar{B}}}\rv{t}_{D_{m|r_q}}\rv{b}_{D_{a|r_q}}\otimes \rv{\phi}_{D_B},    \label{eq: gQf-11}
\end{align}
} 
where $\rv{\phi}_{D_{B}}$ is the uniform superposition over all functions from $B$ to ${\cal T}_1$ and the additional  factor $\frac{1}{T_1}$ comes from the superposition coefficients (i.e., $\frac{1}{\sqrt{T_1}}$) of $\rv{t}$ and $\rv{b}$. Our observation is that $\rv{a}_{Y_1}\rv{g_{\bar{B}}}_{D_{\bar{B}}}\rv{t}_{D_{m|r_q}}\rv{b}_{D_{a|r_q}}\rv{\phi}_{D_B}$ and $\rv{a'}_{Y_1}\rv{g'_{\bar{B}}}_{D_{\bar{B}}}\rv{t'}_{D_{m'|r_q}}\rv{b'}_{D_{a'|r_q}}\rv{\phi}_{D_B}$ are almost orthogonal when $(a, b, m, t, g_{\bar{B}})\ne (a', b', m', t', g'_{\bar{B}})$. From this, tedious computations allow us to show  that $||\rv{\omega_{error}}||^2 $ is small by expanding it and looking at the inner products of the summation   terms. This completes the idea and details are in Appendix \ref{app: gQf}. 

\begin{theorem} For keyed functions $g(k_1, \cdot): {\cal M}\times \{0, 1\}^\nu\rightarrow {\cal T}_1$ and $f(k_2, \cdot): {\cal M}\times {\cal T}_1\times \{0, 1\}^\nu\rightarrow {\cal T}_2$ with $k_1, k_2\leftarrow {\cal K}$,  $g(k_1, \cdot)$ is  a pseudorandom function with $M=O(T_1^{1/3}2^{-\log^2 \nu})$  and  $f(k_2, \cdot)$ is $({\cal FULL}^{g(k_1, \cdot)}, {\cal COMP}^{g(k_1, \cdot)})$-reducible. Then,  the $AQA$ framework with $f$ and $g$ is secure.    \label{thm: gQf}
\end{theorem}

\vspace{.10in} When the pseudorandomness of $g(k_1, \cdot)$ holds only for $q$ queries, we immediately have the following corollary.

\begin{corollary} For keyed functions $g(k_1, \cdot): {\cal M}\times \{0, 1\}^\nu\rightarrow {\cal T}_1$ and $f(k_2, \cdot): {\cal M}\times {\cal T}_1\times \{0, 1\}^\nu\rightarrow {\cal T}_2$ with $k_1, k_2\leftarrow {\cal K}$,  let $f(k_2, \cdot)$ be  $({\cal FULL}^{g(k_1, \cdot)}_q, {\cal COMP}^{g(k_1, \cdot)}_q)$-reducible  and that  $g(k_1, \cdot)$ be  $q$-pseudorandom, where $|{\cal M}|=O(|{\cal T}_1|^{1/3}2^{-\log^2 \nu})$. Then,  the $AQA$ framework is secure against ${\cal FULL}_q$.  \label{cor: gQf}
\end{corollary}

\section{Security Separation of Quantum Authentication with and without   Verification Queries} \label{sect: separate} 

  In this section, we show that there exists a quantum authentication system that is secure when the verification queries are disabled but completely insecure when they are permitted.  We define ${\cal FULL}^\text{-}$ (resp. ${\cal COMP}^\text{-}$) to be a subset of ${\cal FULL}$ (resp. ${\cal COMP}$) that does not make a verification query other than the final challenge verification query. Also,  ${\cal FULL}^{\text{-}g(k_1, \cdot)}$ (resp. ${\cal COMP}^{\text{-}g(k_1, \cdot)}$) is adapted from ${\cal FULL}^{g(k_1,\cdot)}$ (resp. ${\cal COMP}^{g(k_1,\cdot)}$) similarly.

\subsection{A Crafted Authentication   Protocol} 

 \quad Assume that $\textsf{Prot}=(\textsf{Auth}_k, \textsf{Ver}_k)$ with $k\leftarrow \{0, \}^n$ with canonical $\textsf{Ver}_k$ is a secure protocol against ${\cal FULL}^{\text{-}}$. We construct a protocol $\textsf{Prot}'=(\textsf{Auth}_s', \textsf{Ver}_s')$ with $s\leftarrow \{0, 1\}^{n+1}$ that is secure against ${\cal FULL}^{\text{-}}$ but not ${\cal FULL}$. $\textsf{Prot}'$  proceeds as follows.  
\begin{itemize} 
\item \textsf{Setup. } Take  $s=(s_1, \cdots, s_{n+1})\leftarrow \{0, 1\}^{n+1}$ as the secret key. Define $k=(s_1\oplus s_{n+1}, \dots, s_{n}\oplus s_{n+1})$ and uses $k$ as the secret key in \textsf{Prot}.  

\item $\textsf{Auth}'_s$.\quad  Let $\textsf{Auth}$ operate on register $Y$ and $\textsf{Auth}'$ operate on  $Y'=YA$, where $A$ is a $(2+\lceil \log (n+2)\rceil)$-qubit register.  To authenticate $\rv{m}_Y\rv{0, 0, 0}_A$ for $m\in {\cal M}$ and nonce $r$,  $\textsf{Auth}_s'$ computes and returns $\rv{\sigma}=(\textsf{Auth}_k\rv{m}_Y)\otimes \rv{0, 0, 0}_A$.  

\item $\textsf{Ver}_s'$. \quad   To verify  ${\sigma}_{YA}$, it first measures $A$ register in the computational basis,   resulting in ${\sigma_{ziu}}\otimes \op{z, i, u}_A$. If  $z=0$ or ($z=1\ \&\ s_i=u$), it returns $\textsf{Ver}_k({\sigma_{ziu}})$; otherwise, it rejects.  Formally, let ${\cal G}_s=\{(0, i, u)\mid \forall i, u=0, 1\}\cup \{(1, i, s_i)\mid \{1, \cdots, n+1\}\}.$  Let $Q_{ziu}=\textsf{Auth}_k^\dag\cdot \Pi_k\otimes \rv{0,0,0}\lv{z, i, u}_A$ for $(z, i, u)\in {\cal G}_s$ and $P_k= \Pi_k\otimes \sum_{(z, i, u)\in {\cal G}_s} \op{z, i, u}_A$, where $\Pi_k$ is the projector from ${\cal H}_{\cal Y}$ onto the codespace of \textsf{Auth}$_k$ (i.e., generated by basis $\{\textsf{Auth}_k\rv{m}\}_m$) and implicitly $\Pi_k$ depends on $r$ (since we deal with the verification of a specific $r$, there is no confusion here).   
   Then, the verification result of $\sigma_{YA}$ is 
{\tiny  
   \begin{align}
   \mbox{Ver}_s'(\sigma_{YA})=\sum_{(z, i, u)\in {\cal G}_s} Q_{ziu} \sigma_{YA} Q_{ziu}^\dag \otimes \op{acc}_F+\tr_{YA}((I_{YA}-P_k)\sigma_{YA})\otimes \rper\lper_Y\otimes\op{0, 0, 0}_A\otimes \op{rej}_{F} \label{eq: ver'}
   \end{align} 
}    
It is routine to show that  $Q_{ziu} \sigma_{YA} Q_{ziu}^\dag$ gives  \textsf{Ver}$_k(\Pi_k\sigma_{ziu}\Pi_k)\otimes\op{0,0,0}_A $ for $(z, i, u)\in {\cal G}_s$ and that the acceptable space by \textsf{Ver}$'_s$ is the projected space by $P_k$ (from ${\cal H}_{\cal Y}\otimes {\cal H}_A$).  Hence, $I_{YA}-P_k$ is exactly the projector to the rejected subspace. Hence,  
Eq. (\ref{eq: ver'}) is consistent with the informal  description at the beginning of   \textsf{Ver}$_s'$. From Eq. (\ref{eq: ver'}), it is immediate that 
   \begin{align}
   \textsf{Ver$'_s$}^-(\sigma_{YA})=\sum_{(z, i, u)\in {\cal G}_s} Q_{ziu} \sigma_{YA} Q_{ziu}^\dag.   \label{eq: ver'-}
   \end{align} 

\end{itemize}

\subsection{Security Analysis} 
In this section, we analyze the security of \textsf{Prot}$'$. We show that if $\textsf{Prot}$  is secure when no verification queries (other than the challenge one) are allowed, then $\textsf{Prot}'$ also has this security but  it is completely insecure when $n+1$ verification queries are additionally permitted. The general idea is presented in the introduction. In the following, we give the formal security analysis. We first prove that it is secure  when no verification queries, other than the challenge one, are allowed.

\begin{lemma} If $\textsf{\em Prot}$ is secure against ${\cal FULL}^{\text{-}}(\textsf{\em Prot})$, then $\textsf{\em Prot}'$ is secure against ${\cal FULL}^{\text{-}}(\textsf{\em Prot}')$.  \label{le: prot2prot'} 
\end{lemma}
\noindent {\bf Proof. }  Let ${O}'\in {\cal FULL}^{\text{-}}(\textsf{Prot}')$ against $\textsf{Prot}'$, we construct adversary $O\in {\cal FULL}^{\text{-}}(\textsf{Prot})$. Assume the global state of \textsf{Prot} is on $ZY_1$ and the global state for $\textsf{Prot}'$ is on $Z'Y_1A_1$, where $Z=Z'A_1$ (so they have the same register) but $O$ will assign $A_1$ as part of the challenge register $Y_1A_1$ for $O'$. Similarly, $O$ parses $Z'=Z_0' Y_0F_0A_0$ and assigns $Y_0F_0A_0$ for the regular queries of $O'$ (thus $Z_0$ in the original security model for \textsf{Prot} is $Z_0=Z_0'A_0A_1$). The code of $O$ is as follows. Let $k$ be the secret key of $\textsf{Prot}$ hidden in the hand of $O$'s challenger. $O$ leaves  $s_{n+1}$ undetermined and sets (unknown) $s_1\cdots s_{n}=(k_1\oplus s_{n+1}, \cdots, k_n \oplus s_{n+1})$. This setup is perfectly consistent with $\textsf{Prot}'$ and $\textsf{Prot}.$ Now when $O'$ sends $Y_1A_1$ register of  ${\rho}_{Z'Y_1}\otimes \op{0, 0, 0}_{A_1}$ for a challenge authentication  query (as is consistent with our security model),  $O$ holds  $A_1$ register  and forwards $Y_1$ register  to his own challenger as a challenge  authentication query. When the challenger replies with the  $Y_1$ register in  ${\sigma}_{Z'Y_1}=\textsf{Auth}_k(\rho_{Z'Y_1})$, $O$ sends $Y_1A_1$ register of ${\sigma}_{Z'Y_1}\otimes \op{0, 0, 0}_{A_1}$ to $O'$. The regular authentication queries are similar, except they are queried and processed  on $Y_0A_0$ registers.  

Finally, upon the challenge verification query $\omega'_{Z'Y_1A_1}$, $O$  measures $A_1$, resulting in $\omega'_{ziu}\otimes \op{z, i, u}_{A_1}$ (with $\omega'_{ziu}$ on $Z'Y_1$) and does the following to produce  {Ver$'_s$}$^-(\omega)$ at Eq. (\ref{eq: ver'-}). 
\begin{itemize}
\item  if $z=0$, it leaves ${\omega'}_{ziu}$ unchanged and forwards it for verification (using the canonical verification function  \textsf{Ver}$_k^-=\textsf{Auth}_k^\dag\cdot \Pi_k$). When receiving the verification result $\omega_{ziu}$, it sends $\omega_{ziu}\otimes \op{0, 0, 0}_A$ back to $O'$.  This is perfectly consistent with $Q_{ziu}\omega'_{Z'Y_1A_1}Q_{ziu}^\dag$ for $z=0$ in Eq. (\ref{eq: ver'-}).
\item If $z=1$, first assume $i\in \{1, \cdots, n+1\}$. In this case, it flips a coin $b$ and sets $s_i=u\oplus b$  and then all the bits of $s$ are determined (if $1\le i<n+1$, then $s_{n+1}=k_i\oplus s_i$ is determined, although hidden; if $i=n+1$, then $s_{n+1}=u\oplus b$ is determined directly; once $s_{n+1}$ is determined, we have that  $s_j=s_{n+1}\oplus k_{j}$ for $j\ne n+1$ is determined). The assignment for $s_i$ perfectly follows the real distribution (given the adversary current view), as $s_{i}$ remains uniformly random before the final verification  query (because the authentication query only uses  $k$ to respond while $k$ is independent of $s_{j}$  in  $\textsf{Prot}'$ for any single index $j$).    In this case, $s_i=u$ if and only if $b=0.$ Since $b=0$ holds with probability 1/2, $(z, i, u)\in {\cal G}_s$ with probability exactly 1/2. That is, for the consistent half of $s$ ($s_i=u$), the verification result of $\omega'_{ziu}\otimes \op{z, i, u}_{A_1}$ will be  $\mbox{Ver}_k^-(\omega_{ziu})\otimes \op{0, 0, 0}_{A_1}$ and for the inconsistent half of $s$, the verification result will be 0. Thus, $O$ does the following to make a query to his own challenger: if $b=1$, it traces $Y_1$ register in $\omega'_{ziu}$ to invalid state $\op{\Xi}_{Y_1}$ and the verification result 0 will be consistent with Eq. (\ref{eq: ver'-}) as  $(z, i, u)\not\in {\cal G}_s$; otherwise, it keeps  $\omega'_{ziu}$ unchanged and the verification result will equal to $Q_{ziu}\omega'_{Z'Y_1A_1}Q_{ziu}^\dag$ as  $(z, i, u)\in {\cal G}_s$. If $z=1$ with  $i=0$ or $i>n+1$, then $(1, i, u)\not\in {\cal G}_s$, independent of $(i, u)$. Thus, in this case, $O$ does the same as case $b=1$ above, where   it traces $Y_1$ register to an invalid state $\op{\Xi}_{Y_1}$.  Finally,  $O$  sends the modified $\omega'_{ziu}$  (as above) to his own challenger and when receives the result $\omega_{ziu}$, it forwards $\omega_{ziu}\otimes \op{0, 0, 0}_{A_1}$, to $O'$. As explained above, the received result of $O'$  will be consistent with Eq. (\ref{eq: ver'-}), whether $(z, i, u)\in {\cal G}_s$ or not. 
 \end{itemize} 
          From our description of $O$, the view of $O'$ is perfectly consistent with the real game. Also, from the simulation (of cases $z=0$ and $z=1$), we can see that   $\omega_{O'}=\omega_O$ on $ZY_1=Z'Y_1A_1$ and $\omega_O=(\omega_O)_{Z'Y_1}\otimes \op{0, 0, 0}_{A_1}.$  Now according to the security of $\textsf{Prot}$, there exists ideal adversary ${\cal I}\in {\cal IDEAL}_O^{\text{-}}(\textsf{Prot})$ so that $\omega_O\approx \omega_{\cal I}$ for $\textsf{Prot}.$ 
          
          Then, we construct an ideal adversary ${\cal I}'\in {\cal IDEAL}^{\text{-}}_{O'}$ for $\textsf{Prot}'$ as follows. When receiving the key $s$ of $\textsf{Prot}'$, ${\cal I}'$ computes $k$ and invokes ${\cal I}$ with it. Assume ${\cal I}$ uses registers $ZY_1=Z'A_1Y_1$ and ${\cal I}'$ uses $ZY_1A_1'$ registers (where $A_1'$ is part of challenge register of ${\cal I}'$ to be distinguish from $A_1$ in $Z$).  
           \begin{itemize}
           \item If  ${\cal I}$ issues a challenge  authentication query on $Y_1$ register in state  $\rho_{ZY_1}$ (we remind that  $Z=Z'A_1$), ${\cal I}'$  forwards  $Y_1A_1'$ in $\rho_{ZY_1}\otimes \op{0, 0, 0}_{A_1'}$ to his own challenger. Upon  the reply on  $Y_1A_1'$ register of  $\sigma_{ZY_1}\otimes \op{0, 0, 0}_{A'_1}$, ${\cal I}'$    forwards $Y_1$ register in $\sigma_{ZY_1}$ back to ${\cal I}$. The regular authentication queries will be handled similarly, except that it is operated on register $Y_0A'_0$ for a new register $A_0'$ (which is not operated on at all and hence can be ignored for a mention). Since $A_1'$ remains $\rv{0, 0, 0}_{A_1'}$, introducing $A_1'$  for the  challenge authentication query  is equivalent to for  ${\cal I}$ to provide $\rv{0, 0, 0}_{A_1}$ to ${\cal I}'$ by swapping $A'_1$ to unused part of $Z$ and after the authentication it swaps back. Similarly, the regular authentication queries can be resolved. 
             \item  When ${\cal I}$ sends a challenge verification query of $Y_1$ register in state $\omega'_{ZY_1}$, ${\cal I}'$ sends $Y_1A_1'$ register in $\omega'_{ZY_1}\otimes \op{0, 0, 0}_{A'_1}$ to the challenger.  When it receives the verification result of $Y_1A'_1$ register in  $\omega_{ZY_1}\otimes \op{0, 0, 0}_{A'_1}$, it forwards $Y_1$ in $\omega_{ZY_1}$ to ${\cal I}$. Note that since $O$ has $\op{0, 0, 0}_{A'_1}$ after the verification, $\omega_{ZY_1}$ must have the format of $\omega_{Z'Y_1}\otimes \op{0, 0, 0}_{A_1}$, which is isomorphic to $\omega_{Z'Y_1}\otimes \op{0, 0, 0}_{A'_1}$ (the output of ${\cal I}'$ by tracing out $A_1$). 
           \end{itemize}
Now we have $\omega_{{\cal I}'}\approx \omega_{\cal I}\approx \omega_O=\omega_{O'}$, it follows $\omega_{{\cal I}'}\approx \omega_{O'}$, desired!  $\hfill\blacksquare$

\begin{theorem} If \textsf{\em Prot} scheme is secure against ${\cal FULL}^{\text{-}}$, then \textsf{\em Prot}$'$ scheme is secure against ${\cal FULL}^{\text{-}}$ but completely insecure against ${\cal FULL}$ adversary.  \label{thm: w-o_verify}
\end{theorem}
\noindent {\bf Proof. } We first show that it is insecure when $n+1$ verification queries are additionally allowed, besides the authentication queries. The strategy is as follows. For $i=1, \cdots, n+1$, the adversary  issues a regular  authentication query for an arbitrary message ${\rho_i}$ with nonce $r_i$  and upon receiving the authentication message  $\omega_i\otimes \op{0, 0, 0}_{A_0}$, it modified it to $\omega_i\otimes \op{1, i, 0}_{A_0}$ as the verification query. The response is  {\em acc} if and only if $s_i=0$. So one query determines one bit of $s$. After $n+1$ authentication queries and verification queries, $s$ is recovered and the adversary can forge the  authentication of any quantum state. On the other hand, if no verification other than the challenge verification query is made, then by Lemma \ref{le: prot2prot'}, $\textsf{Prot}'$ is secure. The conclusion  follows. $\hfill\square$

\vspace{.10in} Since AQA is secure (given $f$ and $g$ satisfy the respective property), then we have the following corollary, where   we have adapted the $({\cal FULL}^{g(k_1, \cdot)}, {\cal COMP}^{g(k_1, \cdot)})$-{reducibility} of $f$ to the restricted setting:   $f(k, \cdot)$ is $({\cal FULL}^{\text{-}g(k', \cdot)}, {\cal COMP}^{\text{-}g(k', \cdot)})$-{\bf reducible}  if the induced  authentication protocol of  $f$ is $({\cal FULL}^{\text{-}g(k_1, \cdot)}, {\cal COMP}^{\text{-}g(k_1, \cdot)})$-reducible. Taking \textsf{Prot} as AQA and let its \textsf{Prot}$'$ as AQA$'$  gives  the following corollary.

\begin{corollary} If $f$ is $({\cal FULL}^{\text{-}g(k_1, \cdot)}, {\cal COMP}^{\text{-}g(k_1, \cdot)})$-reducible and $g$ is pseudorandom, then  AQA$'$ scheme is secure without verification queries but insecure when $2\nu+1$ verification queries are additionally allowed.  \label{cor: AQA'-insec}
\end{corollary}

\section{Some Reducible  Functions} \label{sect: realize}

In this section, we show that if $f(k, \cdot): {\cal M}\rightarrow {\cal T}$ for $k\leftarrow {\cal K}$ is $2q$-wise independent function, then its induced authentication protocol can be reduced to a computational-basis-preserving adversary that makes at most $q$ oracle queries. The idea is as follows. Since $f$ is $2q$-wise independent, by Lemma \ref{le: Q=RF}, we can replace it with a random oracle without changing its reducibility. Furthermore, the quantum random oracle and its uniform superposition version (i.e., standard random oracle $StO$) are indistinguishable \cite{Zha19}. We can change to work with $StO$ without changing the reducibility. So we only need to prove the reducibility when the random oracle is $StO.$ The non-trivial part is to show the reducibility when adversary   
makes  a challenge authentication  query (say, at some $A_J$). Again, due to the alternative verification at Section \ref{sect: alter-ver} and the deferred measurement principle, we can assume the global state before and after each query is a pure state. By Schmidt decomposition and similar to Theorem \ref{thm: gQf},  the challenge authentication query   $\rv{\omega_{J}'}$ can be written as 
\begin{align} 
\rv{\omega_{J}'}=\left(\sum_{zf_{\bar{B}}}\sqrt{\lambda_{zf_{\bar{B}}}}\Big{(}\sum_{{m}} \alpha_{z{m}f_{\bar{B}}} \rv{{m}, 0}_{Y_1} \Big{)}\rv{\psi_{zf_{\bar{B}}}}_{Z}\rv{f_{\bar{B}}}_{D_{\bar{B}}}\right)\otimes \rv{\phi}_{D_B},
\end{align} 
where $B={\cal M}\times \{r_q\}, \bar{B}={\cal M}\times {\cal R}-B$ and  the distribution of $f_{\bar{B}}$ is absorbed into $\lambda_{zf_{\bar{B}}}$ (i.e., $\sum_{zf_{\bar{B}}}\lambda_{zf_{\bar{B}}}=1$) and $\{\rv{\psi_{zf_{\bar{B}}}}\}_z$ for each $f_{\bar{B}}$ is a set of orthonormal states of size at most $M$ and $\sum_{m}|\alpha_{zmf_{\bar{B}}}|^2=1$ for each $z, f_{\bar{B}}$. 
 After the query, it becomes
\begin{align}
\rv{\omega_{J}}=\frac{1}{T^{1/2}}\sum_{zf_{\bar{B}}}\sqrt{\lambda_{zf_{\bar{B}}}}\sum_{{mt}} \Big{(}\alpha_{z{m}f_{\bar{B}}} \rv{{m}, t}_{Y_1} \Big{)}\rv{\psi_{zf_{\bar{B}}}}_{Z}\rv{f_{\bar{B}}}_{D_{\bar{B}}}\rv{t}_{D_{m|r_q}}\otimes \rv{\phi}_{D_{B-\{m|r_q\}}}.  \label{eq: gcomp-PRE-1}
\end{align}
Then, $O$ applies a unitary $V$ on registers $Y_1ZD_{\bar{B}}D_{m|r_q}$ (integrating the authentication and verification queries after query $A_J$ and the intermediate unitaries on $Y_1Z$), followed by a final projector $\Pi$ on $Z$.  Since $V$ only reads $D_{\bar{B}}D_{m|r_q}$ register in the computational basis, $\Pi V$ collectively maps $\rv{{m}, {t}}_{Y_1}\otimes \rv{\psi_{zf_{\bar{B}}}}_{Z}\otimes \rv{f_{{\bar{B}}}}_{D_{\bar{B}}}\rv{t}_{D_{m|r_q}}\mapsto \rv{\Gamma_{{m t}zf_{\bar{B}}}}_{Y_1Z}\otimes \rv{f_{{\bar{B}}}}_{D_{\bar{B}}}\rv{t}_{D_{m|r_q}}.$  Write
\begin{align}
\rv{\Gamma_{mtzf_{\bar{B}}}}=\sum_{ab} \beta_{ab}^{mtzf_{\bar{B}}}\rv{a, b}_{Y_1}\otimes \rv{\gamma_{ab}^{mtzf_{\bar{B}}}}_{Z},
\end{align}
where $\{\rv{\gamma_{ab}^{mtzf_{\bar{B}}}}\}_{a, b}$  is a collection of vectors for register $Z$ with norm at most 1 (due to projector  $\Pi$ that only acts on $Z$) and $\sum_{ab}|\beta_{ab}^{mtzf_{\bar{B}}}|^2=1$.  So the joint state after $\Pi V$ is 
\begin{align}
\rv{\omega_q'}=\left(\frac{1}{T^{1/2}}\sum_{zf_{\bar{B}}}\sqrt{\lambda_{zf_{\bar{B}}}} \sum_{mtab} \alpha_{z{m}f_{\bar{B}}}\beta_{ab}^{mtzf_{\bar{B}}}\rv{a, b}\otimes \rv{\gamma_{ab}^{mtzf_{\bar{B}}}} \rv{f_{\bar{B}}}_{D_{\bar{B}}}\rv{t}_{D_{m|r_q}}\right)\otimes \rv{\phi}_{D_{B-\{m|r_q\}}}.   \label{eq: gcomp-PRE-2}
\end{align}

 We divide $\rv{\omega_q'}$ into two parts: $\rv{\omega_q'}=\rv{\omega'_{ideal}}+\rv{\omega'_{error}}$, where $\rv{\omega'_{ideal}}$ is  the part with $a=m$ while $\rv{\omega'_{error}}$ is the remaining part (i.e., $m\ne a$). 
 Then, after the verification, it becomes $\rv{\omega_O}=\rv{\omega_{ideal}}+\rv{\omega_{error}}$
{\small 
\begin{align}
\rv{\omega_{ideal}}=&\left(\frac{1}{T^{1/2}}\sum_{zf_{\bar{B}}}\sqrt{\lambda_{zf_{\bar{B}}}} \sum_{mt} \alpha_{z{m}f_{\bar{B}}}\beta_{mt}^{mtzf_{\bar{B}}}\rv{m}_{Y_1}\otimes \rv{\gamma_{mt}^{mtzf_{\bar{B}}}} \rv{f_{\bar{B}}}_{D_{\bar{B}}}\rv{t}_{D_{m|r_q}}\right)\otimes \rv{\phi}_{D_{B-\{m|r_q\}}}.   \label{eq: gcomp-PRE-4} \\
=&\left(\frac{1}{T^{1/2}}\sum_{zf_{\bar{B}}}\sqrt{\lambda_{zf_{\bar{B}}}} \sum_{mt} \alpha_{z{m}f_{\bar{B}}}\rv{m}_{Y_1}\otimes \beta_{mt}^{mtzf_{\bar{B}}}\rv{\gamma_{mt}^{mtzf_{\bar{B}}}} \rv{f_{\bar{B}}}_{D_{\bar{B}}}\rv{t}_{D_{m|r_q}}\right)\otimes \rv{\phi}_{D_{B-\{m|r_q\}}}.   \label{eq: gcomp-PRE-4.1}
\end{align}
}
and 
{\small 
\begin{align}
\rv{\omega_{error}}=\left(\frac{1}{T}\sum_{zf_{\bar{B}}}\sqrt{\lambda_{zf_{\bar{B}}}} \sum_{mtab: m\ne a} \alpha_{z{m}f_{\bar{B}}}\beta_{ab}^{mtzf_{\bar{B}}}\rv{a}\otimes \rv{\gamma_{ab}^{mtzf_{\bar{B}}}} \rv{f_{\bar{B}}}_{D_{\bar{B}}}\rv{t}_{D_{m|r_q}}\rv{b}_{D_{a|r_q}}\right)\otimes \rv{\phi}_{D_{B-\{m|r_q, a|r_q\}}}.   \label{eq: gcomp-PRE-5}
\end{align}
} 

For $\rv{\omega_{ideal}}$, if we directly verify $\rv{\omega_{J}}$ in Eq. (\ref{eq: gcomp-PRE-1}) (i.e., with no attack presented after the challenge authentication query) and compare it with $\rv{\omega_{ideal}}$, we find that the difference is only at register $Z$ and the change on $Z$ only depends on $D_{\bar{B}}D_{m|r_q}Y_1$ {\em passively} (i.e., it only reads these registers  in the computational basis),  which can be realized by computational-basis-preserving adversary (w.r.t. $Y_1$) with random oracle query of $*|r$ for $r\ne r_q$. If we can show that $||\,\rv{\omega_{error}}\,||$ is small, then we conclude that the real adversary can be approximated by a computational-basis-preserving adversary. On the other hand, our bounding on $||\,\rv{\omega_{error}}\,||$ makes use of the observation that   the inner product  
\begin{align}
    &\rv{a}_{Y_1}\rv{f_{\bar{B}}}_{D_{\bar{B}}}\rv{t}_{D_{m|r_q}}\rv{b}_{D_{a|r_q}}\otimes \rv{\phi}_{D_{B-\{m|r_q, a|r_q\}}} \mbox{ and } \\
    &\rv{a'}_{Y_1}\rv{f'_{\bar{B}}}_{D_{\bar{B}}}\rv{t'}_{D_{m'|r_q}}\rv{b'}_{D_{a'|r_q}}\otimes \rv{\phi}_{D_{B-\{m'|r_q, a'|r_q\}}},
\end{align}
 with $m\ne a$ and $m'\ne a'$, is almost zero when $(a, b, m, t, f_{\bar{B}})\ne (a', b', m', t',  f'_{\bar{B}}).$ With this in mind, we expand $||\,\rv{\omega_{error}}\,||^2$ and can confirm that it is small after tedious calculations  on the expanded inner product terms.   This gives the proof idea. See   Appendix \ref{app: gcomp} for details.

\begin{theorem} Let ${\cal R}$ be the domain of nonce and ${\cal M}$ be the domain of message. If $f(k, \cdot):  {\cal M}\times {\cal R}\rightarrow {\cal T}$ is a $2q$-wise independent function with $k\leftarrow {\cal K}$ and $|{\cal M}|=O(|{\cal T}|^{1/2} 2^{-\log^2\nu})$, then  $f(k, \cdot)$   is $({\cal FULL}_q^{W}, {\cal COMP}_q^{W})$-reducible with  $W$ independent of $k$.  \label{thm: gcomp}
\end{theorem}

\begin{corollary} Let ${\cal R}$ be the domain of nonce and ${\cal M}$ be the domain of message.  If $f(k, \cdot): {\cal M}\times {\cal R} \rightarrow {\cal T}$ is  pseudorandom with $k\leftarrow {\cal K}$ and  $|{\cal M}|=O(|{\cal T}|^{1/2}2^{-\log^2\nu})$, then it  is $({\cal FULL}^W, {\cal COMP}^W)$-reducible for any oracle $W$ that is independent of $k$. \label{thm: PRF}
\end{corollary}
\noindent {\bf Proof. } The proof almost follows Theorem \ref{thm: gcomp}. There, we replace $2q$-wise independent function with random oracle $f$ without changing the final verified state as the adversary only makes $q$ queries while   the pseudorandomness of $f(k, \cdot)$ in our setting allows us to do this for any polynomially bounded  $q$ with only changing the final verified state by a negligible distinguishing gap. Once $f(k, \cdot)$ is replaced by purely random $f$, the remaining proof follows Theorem \ref{thm: gcomp}.  $\hfill\blacksquare$

\begin{corollary} If $H: {\cal K}\times {\cal M}\times {\cal R} \rightarrow {\cal T}$ is a random oracle and $q=O(|{\cal K}|^{1/2}2^{-\log^2\nu})$ and $|{\cal M}|=O(|{\cal T}|^{1/2}2^{-\log^2\nu})$, then
$H(k, \cdot)$   is $({\cal FULL}^W, {\cal COMP}^W)$-reducible for $k\leftarrow {\cal K}$ and any oracle $W$ independent of $k$, where $q$ is the number of random oracle queries from adversary.  \label{thm: Auth-Hash}
\end{corollary}

\noindent {\bf Proof. } This again (as in Corollary \ref{thm: PRF}) follows the proof of Theorem \ref{thm: gcomp}. Since $H$ is already a random oracle, the proof can start from ${\bf G}_1$. Further, by Proposition \ref{prop: 0RO}, we can assume that adversary $O$ does not make any random oracle queries (note: queries to $H(k, \cdot)$ from authentication and verification queries are made by challenger). This assumption only induces a negligible distinguishing gap due to $q=O(|{\cal K}|^{1/2}2^{-\log^2\nu})$. Under this assumption, the proof exactly follows Theorem \ref{thm: gcomp} and the final distinguishing gap between $O$ and ${\cal I}$ constructed there is negligible, due to $|{\cal M}|=O(|{\cal T}|^{1/2}2^{-\log^2\nu})$.     $\hfill\blacksquare$

\section{Analysis of Unitary $t$-design Authentication Scheme: the Clifford Case} \label{sect: attack-t-design}
Garg et al. \cite{GYZ17} constructed a unitary $t$-design authentication scheme for $t\ge 8$, generalizing the Clifford scheme in \cite{ABE10}, and proved its security in their model where  no authentication and verification queries, other than the challenge authentication and verification query,   are allowed. Later, Alagic et al. \cite{AM17} relaxed the restriction of $t$ to $t\ge 2$ under the same model. Since Clifford is $3$-design \cite{Web16}, the Clifford scheme \cite{ABE10} is secure in this model.  In this section, we show that this Clifford scheme is not quantum polynomial time secure in the model \cite{GYZ17} (where no nonce is used), except  a number of    authentication queries are allowed. Our strategy is to manipulate the properties of the stabilizer code (see Appendix \ref{app: Clifford} for the necessary background).  

\subsection{the Clifford Authentication Scheme}
Let $U$ be a random Clifford operator on $n$-qubit. Let message domain ${\cal M}=\{0, 1\}^s$. Then,  to authenticate $\rv{m}$ for $m\in {\cal M}$, it computes $\rv{\omega}=U\rv{m}\rv{0^{n-s}}$. To verify $\rv{\omega}$, it computes $U^\dag \rv{\omega}$ and measures the last $n-s$ qubits in the computation basis to see if it equals  $0^{n-s}$. If yes, it accepts and outputs the first $s$ qubits; otherwise, it rejects. 

\subsection{Preparation}
In this section, we present some results that are necessary for our attack; see Appendix \ref{app: Clifford} for proof details. The first one gives some linear space properties. 

\begin{lemma} Let $\alpha_1, \cdots, \alpha_n, \beta_1, \cdots, \beta_s$ with $s\le n$ be linearly independent row vectors in a $2n$-dimensional linear space $V$ over field $F$. Let subspace $V_0=\langle \alpha_1, \cdots, \alpha_n\rangle$. For $b=1, \cdots, s$, let  $V_b$ be a variant space of  $V_0$ with basis vector $\alpha_b$ replaced by $\beta_b$.  Then, the following holds. 
\begin{itemize}
\item[1.]   $\cap_{i=0}^s V_i=< \alpha_{s+1}, \cdots, \alpha_n>.$  
\item[2.] For each $i$, if we  are given a  basis $(\alpha_{i1}, \cdots, \alpha_{in})$ of $V_i$, then  $\cap_{i=0}^s V_i$ can be computed in $O(sn^3)$ time by outputting   a basis  $\alpha_{s+1}', \cdots, \alpha_n'$ (s.t. $\cap_{i=0}^s V_i=<\alpha_{s+1}', \cdots, \alpha_n'>$). 
 \item[3.] In Item 2, we   can further find  $(\alpha_1', \cdots, \alpha_s')$ and $\beta_1', \cdots, \beta_s'$ in $O(sn^4)$ time with  $\beta_i'\in V_i$ so that  $(\alpha_1', \cdots, \alpha_n', \beta_1', \cdots, \beta_s')$ are linearly independent and $V_0=<\alpha_1', \cdots, \alpha_n'>$.  
\end{itemize}     
        \label{le: cap} 
\end{lemma}

\vspace{.05in} Next, we give two simple results concerning the stabilizer code. 

\begin{fact} Let $U$ be a Clifford unitary and $g_i=UZ_iU^\dag$ for $i=1, \cdots, n$ and $A_i=UX_iU^\dag$ for $i=1, \cdots, s$. Then,  $g_1, \cdots, g_n, A_1, \cdots, A_s$ are linearly independent.  \label{fact: ind} 
\end{fact}

\begin{lemma} Let $U$ be a $n$-qubit Clifford unitary  and $g_i=UZ_iU^\dag$ for $i=1, \cdots, n$ and $A_i=UX_i U^\dag$ for $i=1, \cdots, s$.  Let $\rv{\theta_i}=\rv{0^{i-1}}\rv{+}_i\rv{0^{n-i}}$ for $i=1, \cdots, s$ and $\rv{\theta_0}=\rv{0^n},$ where $\rv{+}_i=\frac{1}{\sqrt{2}}(\rv{0}+\rv{1})$ (on the $i$ qubit).   Then, the following holds. 
\begin{itemize}
\item[1.] the stabilizer group for $U\rv{\theta_i}$ is ${\cal S}_i:=< \{g_j\}_{j=1, j\ne i}^n, A_i> $ for $i\ge 0$, where $A_0=I.$ 
\item[2.]  The stabilizer group ${\cal S}'$ for the code spanned by $U\rv{\theta_i}$ for $i=0, \cdots, s$ and the stabilizer group ${\cal S}$ for the code generated by $U$ both are $< g_{s+1}, \cdots, g_n>$. 
\item[3.] 
    If ${\bf G}$ is the parity-check matrix of ${\cal S}$ and ${\bf G}_i$ is the parity check matrix of ${\cal S}_i$, then ${\cal L}^{\mbox{\tiny row}}({\bf G})=\cap_{i=0}^s {\cal L}^{\mbox{\tiny row}}({\bf G}_i)$, where ${\cal L}^{\mbox{\tiny row}}(A)$ of a matrix $A$  is the linear space spanned by the rows of $A$.   
\end{itemize}
\label{le: basisG}
\end{lemma}

\subsection{The Attack} 
Now we present an attack to the Clifford scheme. Our  major tool is the algorithm by Montanaro \cite{Mont17} that uses Bell measurement to recover the parity-check matrix of a stabilizer state
(i.e., any state that can be generated using a Clifford circuit). Although this algorithm has been used in literature  \cite{LC22,SG26}, none of them are applicable to our setting. For instance, 
Lai and Cheng \cite{LC22} (also Low \cite{Low09}) required to query $U$ with input of last $n-s$ bits containing  bit 1 (instead of all zeros in our setting); Skaras and  Ginsparg \cite{SG26} require to query $U^\dag$ but without measuring  the last $n-s$ bits. In our setting, the verification will measure the last $n-s$ qubits and hence destroy the state and so oracle $U^\dag$ cannot be provided.  Our attack idea can be seen in the introduction section. We now describe the details. If not mentioned, we use  notations in  Lemma \ref{le: basisG}.

\vspace{.10in} \noindent {\bf Step 1. }  For $i=0, 1, \cdots, s$, make $5n+3$ authentication queries  with $\rv{\theta_i}$ and receive $5n+3$ copies of $U\rv{\theta_i}$,  where $\rv{\theta_i}=\rv{0^{i-1}}\rv{+}_i\rv{0^{n-i}}$.  Then, for each  $\rv{\theta_i}$,  run Montanaro algorithm \cite{Mont17} with  $5n+2$ copies of  $U\rv{\theta_i}$ to compute a basis for ${\cal L}^{\mbox{\tiny row}}({\bf G}_i)$ ({\bf note}: the rows of ${\bf G}_i$ may  not correspond to $\{g_j\}_{j\ne i}, A_i$ in ${\cal S}_i$), where the success probability is at least $1-(s+1)2^{-n}$.  
 
\vspace{.05in} \noindent  {\bf Step 2. } Use the algorithm in  Lemma \ref{le: cap}(2) to compute a basis $\alpha_{s+1}', \cdots, \alpha_n'$  of $\cap_{i=0}^s {\cal L}^{\mbox{\tiny row}}({\bf G}_i)$. By Lemma \ref{le: basisG}(3),  ${\cal L}^{\mbox{\tiny row}}({\bf G})=\cap_{i=0}^s {\cal L}^{\mbox{\tiny row}}({\bf G}_i)=<\alpha_{s+1}', \cdots, \alpha_n'>. $  Further, use the algorithm in  Lemma \ref{le: cap}(3)  with  $V_i={\cal L}^{\mbox{\tiny row}}({\bf G}_i)$,  to  compute  $\alpha_1', \cdots, \alpha_s',\beta_1', \cdots, \beta_s'$ so that  ${\cal L}^{\mbox{\tiny row}}({\bf G}_0)=<\alpha_1', \cdots, \alpha_n'>$ and $\beta_i'\in {\cal L}^{\mbox{\tiny row}}({\bf G}_i)$ for each $i=1, \cdots, s$ and $\alpha'_1, \cdots, \alpha_n', \beta_1', \cdots, \beta_s'$ are linearly independent. As asserted in Lemma \ref{le: cap}(2)(3), this step needs $O(sn^4)$ time in total.

\vspace{.05in} \noindent  {\bf Step 3. }  For $i=s+1, \cdots, n$, let $\tilde{P}_i$ be the canonical $n$-qubit Pauli operator (see Appendix \ref{app: Clifford}) with $r(\tilde{P}_i)=\alpha_i'$ and phase factor 1 (i.e.,  $11\mapsto Y_j, 10\mapsto X_j, 01\mapsto Z_j, 00\mapsto I$ in the $j$th qubit mapping from $\alpha_i'$ to $\tilde{P}_i$).  Measure $\tilde{P}_i$ on one unused copy of $U\rv{0^n}$ (from Step 1), resulting in $\mu_i\in \{-1, 1\}.$ Since $\tilde{P}_i$ for $i=s+1, \cdots, n$ are commuting and $U\rv{0^n}$ is a common eigenvector of these observables, they can be measured sequentially on the same copy in any order. Each measurement returns the corresponding eigenvalue deterministically, and repeating any of these measurements does not change its outcome. Define $P_i=\mu_i \tilde{P}_i.$  Then, $P_{s+1}, \cdots, P_{n}$ will be the stabilizer generators of ${\cal S}$,  due to ${\cal L}^{\mbox{\tiny row}}({\bf G})=<\alpha_{s+1}', \cdots, \alpha_n'>$.   Similarly, for $i=1, \cdots, s$, let $\tilde{Q}_i$ be the canonical  Pauli operator corresponding to $\beta_i'$ (with phase factor 1) and measure $\tilde{Q}_i$ on $\rv{\theta_i}$ will result in $o_i\in \{-1, 1\}$ and then define $Q_i=o_i \tilde{Q}_i$. Then, $Q_i\in {\cal S}_i$ (i.e., it stabilizes $U\rv{\theta_i}.$  The independence  of $\beta_i'$ from ${\cal L}^{\mbox{\tiny row}}({\bf G}_0)=<\alpha_1, \cdots, \alpha_n>$ and the definition of ${\cal S}_i$ implies $\beta_i'=r(UX_iU^\dag)+\gamma_i$ for some $\gamma_i\in {\cal L}^{\mbox{\tiny row}}({\bf G}_0)$ and hence $Q_i=\mu'_i UX_iU^\dag \cdot Q_i'$ for some $Q_i'\in {\cal S}_0$ and some phase $\mu'_i$. 

\vspace{.05in} \noindent {\bf Step 4. } Let $Q$ be a product of a purely random set of $\{Q_1, \cdots, Q_s\}$. Then, output $Q U\rv{0^n}$ as the forgery. 

\noindent /* To see the validity of the forgery,  we need to show two things: first, it is a valid authentication codeword; second, it is not equal to $\mu U\rv{\theta_t}$ for any $t$ and any phase $\mu.$  The first condition is straightforward: each $P_j\in {\cal S}_i$ for $s+1\le j\le n$ and hence it commutes with $Q_i$ and thus $Q$ commutes with these $P_j$.  So $P_jQU\rv{0^n}=QP_jU\rv{0^n}=QU\rv{0^n}$. That is, these $P_j$'s  (hence ${\cal S}$) stabilize $QU\rv{0^n}.$  To show the second condition, we first show that  $QU\rv{0^n}\not\in <U\rv{0^n}>$ for any choice of $Q\ne I$. This is true, as $U\rv{0^n}$ is stabilized by each $UZ_iU^\dag$ for $i=1, \cdots, s$, while  $UZ_iU^\dag$ anti-commutes with $Q_i$, due to the fact $Q_i=\mu_i'\cdot UX_iU^\dag \cdot Q_i'$ for some $Q_i'\in {\cal S}_0$ above and phase $\mu_i'$. Since $Q\ne I$, there exists $Q_i$ that occurs in the product of $Q$. So $UZ_iU^\dag$ anti-commutes with $Q$  and hence $QU\rv{0^n}$ is an eigenvector of eigenvalue -1 of $UZ_iU^\dag$  while $UZ_iU^\dag$ stabilizes $U\rv{0^n}$. So they are orthogonal and so cannot differ only by a phase. That is, it is impossible that $QU\rv{0^n}= \mu U\rv{0^n}$ for any choice of $Q\ne I$ and some phase $\mu$.   This implies that for two different choices  $Q', Q''$ of $Q$, it must hold that $Q'U\rv{0^n}\ne \mu Q''U\rv{0^n}$ for any phase $\mu$.   Therefore, we know that there is at most only one $Q$ so that  $QU\rv{0^n}\in <U\rv{\theta_t}>$ for any given  $t$. Since there are $2^s$ choices of $Q$, it maps into  $<U\rv{\theta_t}>$ for some $t$ with probability at most $(s+1)/2^s.$ That is, the success probability is at least $1-(s+1)/2^s.$ */

\vspace{.05in} \noindent {\em Performance. } From our  analysis, $QU\rv{0^n}$ is a valid forgery with probability at least $1-(s+1)2^{-s}$. Considering Montanaro algorithm failure event, the attack succeeds with probability at least $1-(s+1)(2^{-s}+2^{-n})$.  It remains to look at the time complexity. Step 1 is dominated by Montanaro algorithm for each $i=0, \cdots, s$ and $(s+1)(5n+3)$ authentication queries, where Montanaro consumes $5n+2$ copies of $\rv{\theta_i}$ for each $i$ and the remaining copy is used in Step 3. This needs $O(sn^4)$ time.  Step 2 is completed in $O(sn^4)$ time. Step 3 needs $n$ measurements of $P_i$ or $Q_i$. Thus, our attack needs $(s+1)(5n+3)$ authentication queries and $O(sn^4)$ time of computation and $O(n^2)$ measurements for  $P_i, Q_i$ and Montanaro algorithm.  We summarize this result into the following theorem. 

\begin{theorem}
 With $O(sn)$ authentication queries and $O(sn^4)$ classical computation and $O(n^2)$ measurements but  without a verification query, a QPT adversary produces a valid authentication of a message that was not authenticated in any previous query, with probability $1-(s+1)(2^{-s}+2^{-n})$.
\end{theorem}

Finally, it is useful to compare the adversarial power assumed in our attack and that assumed in the security proof in \cite{GYZ17}. This is listed in the following table. 
\begin{figure}
	\centering
\begin{tabular}{|c|c|c|c|c|c|}  \hline
		     & Auth Queries    &  Verify Queries & nonce & Attacker Time \\ \hline
		\cite{GYZ17} & 1   & 1 & 0 & unbounded \\ \hline
		Our attack  & $O(sn)$ & 0  & 0 &  QPT \\ \hline
	\end{tabular}
 	\vspace{.10in} \caption{Adversarial Power Comparison} \label{tab: performance}	
\end{figure}

From this table, we can see that our attack only costs more authentication queries in comparison with the power admitted in \cite{GYZ17}. Especially, no verification queries are required and the adversary is only a quantum polynomial time algorithm.

\section{Conclusion}
 We proposed a new model for quantum authentication that  captures several concerns: the adversary entanglement with the authentication message, multiple message authentication using the same key and the verification queries. We proposed an authentication  framework for this model and  proved that there exists a quantum authentication system that is secure when no verification queries are allowed while it is completely insecure when some verification queries are additionally admitted. We also gave an attack to show that the Clifford authentication scheme is insecure against multiple authentication queries. Some questions deserve further investigations. For example, can we find other authentication frameworks?  It is also interesting to study the composition security from an authenticated channel to an unauthenticated channel, as the  classical counterpart \cite{CK02}.

\appendix

\section{Generalized O2H Lemma}  \label{app: 0RO} 

\remove{In this section, we will consider an adversary that has oracle access to random oracle $H$ and tag oracle $H(k, \cdot)$ (where $k$ is a secret). Our result is that  $H(\cdot)$ is redundant and thus  can be removed without affecting the adversary's  output distribution. } The following lemma  is a generalization of the  O2H lemma in \cite{Unruh14} to the  vector input setting. The proof is similar to the original one. Here we emphasize that algorithms in this lemma do not need to be efficient and could be unbounded.  

\begin{lemma}  Assume that $(S_1, \cdots, S_K)$ is an equipartition of $\{0, 1\}^n$ with  $|S_i|=2^n/K$ for all $i$. Let $H: \{0, 1\}^n \rightarrow \{0, 1\}^m$ be a quantum random oracle and $A^H({\bf x}, {\bf y})$ be a quantum algorithm with input ({\bf x}, {\bf y}), where  ${\bf x}\subseteq \{0, 1\}^n$ of size $2^n/K$ and $y_i\in \{0, 1\}^m$ and it makes  at most $q$ queries to $H$.  Let $B$ be a quantum algorithm with input ${\bf x}=S_t$ for some $t$: take $i\leftarrow \{1, \cdots, q\}$,  ${\bf y}\leftarrow (\{0, 1\}^{m})^{2^n/K}$ and run $A^H({\bf x, y})$ till the $i$-th query to $H$ in which case $B$ measures the query in the computational basis and outputs the measurement result. If $A$ makes less than $i$ queries to $H$, $B$ outputs $\perp.$ Then, for ${\bf x}=S_k$ with $k\leftarrow [K]$, ${\bf y}\leftarrow (\{0, 1\}^{m})^{2^n/K}$ and a purely random  $H$, 
\begin{align}
|\Pr(A^H({\bf x}, H({\bf x}))=1)-\Pr(A^H({\bf x}, {\bf y})=1)|\le 2q\sqrt{\delta}. 
\end{align}
where $\delta=\Pr(x'\in {\bf x}: x'=B^H({\bf x})).$ \label{le: O2H}
\end{lemma}

\vspace{.015in} \noindent {\bf Proof. } Let the state of $A$ consist of three quantum systems on registers  $X, Y, W$  respectively for query, response and working.  Let $\rv{\Psi}_{{\bf xy}}$ be the initial state prepared by  $A$ when it is given input ${\bf x, y}$. Let $O_H: \rv{x, y, w}\mapsto \rv{x, y+H(x), w}$ be the quantum random oracle.  For simplicity, let $U$ be the unitary operator between two random oracle queries.
Let $\rv{\Psi_{{\bf xy},H}^i}:=(UO_H)^i\rv{\Psi_{\bf xy}}$. Then, the state of $A$ before  the final measurement is $\rv{\Psi^q_{{\bf xy},H}}.$ Let $p_1=\Pr(A^H({\bf x}, H({\bf x}))=1)$ and $p_2=\Pr(A^H({\bf x}, {\bf y})=1)$.  Then,  $p_2$ is the probability of measurement on $\rv{\Psi^q_{{\bf xy},H}}$ with outcome 1 for fixed ${\bf xy}H$, followed by averaging over ${\bf xy}H$. Also,  
$p_1$ is the probability of  the measurement on $\rv{\Psi^q_{{\bf x} H({\bf x}), H}}$ with outcome 1 for fixed ${\bf x}H$, followed by  averaging  over ${\bf x}H$. Define  $H_{\bf xy}$ to be   a variant of $H$  so that $H_{\bf xy}({\bf x})={\bf y}$ while $H_{\bf xy}(x')=H(x')$ for $x'\not\in  {\bf x}.$   Then, $p_1$  can be also described as the probability of  the measurement on $\rv{\Psi^q_{{\bf xy}, H_{\bf xy}}}$ with outcome 1 for fixed ${\bf xy}H$, followed by  averaging  over ${\bf xy}H$, as $H_{\bf xy}({\bf x})={\bf y}$ and $H({\bf x})$ is not used in this modification (so averaging with or without $H({\bf x})$ does not change $p_1$).   Therefore, $|p_1-p_2|$ is the distinguishing gap between  ${\bf E}_{{\bf xy}H}(\op{\Psi^q_{{\bf xy}, H_{\bf xy}}})$ and  ${\bf E}_{{\bf xy}H}(\op{\Psi^q_{{\bf xy}, H}})$, which is bounded by their trace distance, due to 
\cite[Theorem 9.1]{NC00}.   By triangle inequality, 
\begin{align}
|p_1-p_2|\le {\bf E}_{{\bf xy}H}(D_t(\op{\Psi_{{\bf xy},H}^q}, \op{\Psi_{{\bf xy},H_{\bf xy}}^q})).  
\end{align} 
Let  $\rv{\Psi_{{\bf xy},H}^{iq}}:=(UO_{H_{\bf xy}})^{ q-i}(UO_H)^i\rv{\Psi_{\bf xy}}.$ Notice that $\rv{\Psi_{{\bf xy}, H}^{0q}}=\rv{\Psi_{{\bf xy}, H_{\bf xy}}^{q}}$ and $\rv{\Psi_{{\bf xy}, H}^{qq}}=\rv{\Psi_{{\bf xy}, H}^{q}}$.

By triangle inequality again, we have    
\begin{align}
&|p_1-p_2|\\ 
\le& {\bf E}_{{\bf xy}H}\Big{(}\sum_{i=0}^{q-1} D_t(\op{\Psi_{{\bf xy},H}^{iq}}, \op{\Psi_{{\bf xy},H}^{i+1, q}})\Big{)}\\
\nonumber 
=& {\bf E}_{{\bf xy}H}\Big{(}\sum_{i=0}^{q-1} D_t(UO_{H_{\bf xy}}\op{\Psi_{{\bf xy},H}^{i}}O_{H_{\bf xy}}U^\dag,\\
&\hspace{.50in} UO_{H}\op{\Psi_{{\bf xy},H}^{i}}O_{H}U^\dag)\Big{)}\\
\nonumber 
&(\mbox{unitarty $(UO_{H_{\bf xy}})^{q-i-1}$ doesn't  change trace distance})\\
=& {\bf E}_{{\bf xy}H}\Big{(}\sum_{i=0}^{q-1} D_t(O_{H_{\bf xy}}\op{\Psi_{{\bf xy},H}^{i}}O_{H_{\bf xy}}, O_{H}\op{\Psi_{{\bf xy},H}^{i}}O_{H})\Big{)} \label{eq: O2H-1}\\
\nonumber 
& (\mbox{applying $U$ dos not change the trace distance})
\end{align}
 Let $O_{\bf xy}(x)$ be the function such that  if $x=x_i$ then the output is $y_i$; otherwise, it outputs 0. Also let $\neg{\bf x}=\{0, 1\}^n-{\bf x}$.  
Notice that $H=O_{{\bf x}H({\bf x})}+O_{(\neg{\bf x})H(\neg{\bf x})}$ and  ${H_{\bf xy}}=O_{\bf xy}+ O_{(\neg{\bf x})H(\neg{\bf x})}$.  To  proceed, we need to the following claim. 

\vspace{.10in} \noindent {\bf Claim.}  \cite[Lem. 11]{Unruh14} {\em Let two states $\rv{\psi_i}=\rv{\omega}+ \rv{\psi'_i}$ ($i=0, 1$) with $\rv{\psi'_i}$ orthogonal to $\rv{\omega}.$ Then,
$$D_t(\op{\psi_0}, \op{\psi_1})\le 2 ||\, \rv{\psi'_0}\, ||.$$ }  
 
From   this claim, we know that
$$D_t(O_{H_{\bf xy}}\op{\Psi_{{\bf xy},H}^{i}}O_{H_{\bf xy}}, O_{H}\op{\Psi_{{\bf xy},H}^{i}}O_{H})$$ is upper bounded by $2||\mathbb{O}_{\bf xy}\rv{\Psi^i_{{\bf xy}, H}}||,
$
where $\mathbb{O}_{\bf xy}$ is the quantum operator $\rv{x, u}\mapsto \rv{x, u+O_{\bf xy}(x)}$, followed by a projector $\sum_{u\in {\bf x}} \op{u}_X.$ 
Hence, Eq. (\ref{eq: O2H-1}) is upper bounded by
\begin{align}
& {\bf E}_{{\bf xy}H}\Big{(}\sum_{i=0}^{q-1} 2||\mathbb{O}_{\bf xy}\rv{\Psi^i_{{\bf xy}, H}}||\Big{)} 
\le 2\sqrt{q{\bf E}_{{\bf xy}H}\Big{(} \sum_{i=0}^{q-1}||\mathbb{O}_{\bf xy}\rv{\Psi^i_{{\bf xy}, H}}||^2\Big{)}}=2q\sqrt{\delta},
\end{align}
where the last inequality is due to Cauchy-Schwarz inequality (using the fact: if ${\bf xy}H$ in ${\bf E}$ has the probability weight $\alpha_{{\bf xy}H}$, then $\sum_{i{\bf xy}H}\frac{\alpha_{{\bf xy}H}}{q}=1$) and the final equality  has used the fact that $\delta={\bf E}_{{\bf xy}H}\Big{(} \frac{1}{q} \sum_{i=0}^{q-1}||\mathbb{O}_{\bf xy}\rv{\Psi^i_{{\bf xy}, H}}||^2\Big{)}$, which comes from the fact that the projector $\sum_{u\in {\bf x}}\op{u}_X$ commutes with unitary $\rv{x, u}\mapsto \rv{x, u+O_{{\bf xy}}(x)}$ and the norm is not changed if unitary (in our case, $\rv{x, u}\mapsto \rv{x, u+O_{\bf xy}(x)}$)  is applied finally. 
This completes our proof. $\hfill\square$

\vspace{.10in} \noindent {\bf Remark. } In this lemma, the circuit sizes of $A$ and $B$ can be  unbounded. Especially, they do not need to be quantum polynomial time algorithms. Actually, if $|S_t|$ is exponential, then a polynomial time algorithm cannot have enough time to  read it.  Now we will use Lemma \ref{le: O2H} to prove Proposition \ref{prop: 0RO}.

\section{Proof of Lemma \ref{le: error-bound}} \label{app: error-bound} 

\vspace{.10in} \noindent {\bf Lemma  \ref{le: error-bound}. }   {\em ${\bf E}_{g, k_2}(||\, \rv{\omega_{error}({\bf G}_1')}\, ||^2)$ is negligible. }

\vspace{.10in} \noindent {\em Proof. } We assume that adversary will make a challenge authentication  query and will deal with the other case later. After the final verification in ${\bf G}'_1$,  the state is shown in  Eq. (\ref{eq: gQf-5}) and we have decomposed   $\rv{\omega_{\cal I} }=\rv{\omega_{ideal}}+\rv{\omega_{error}}$.  We need to show that $||\rv{\omega_{error}}||$ is small.  To analyze $\rv{\omega_{\cal I}}$ in ${\bf G}_1'$, we start from the review of the challenge authentication query at some  $A_J$.   From Eq. (\ref{eq: gQf-2.0})(\ref{eq: gQf-2.05}), the query and response can be assumed to be    
\begin{align}
\rv{\omega'_{J}({\bf G}'_1)}=&\sum_{z}\sqrt{\lambda_{z}}\left(\sum_{{m}} \alpha_{zm} \rv{m}_{Y_1}\right) \rv{\psi_{z}}_{Z'},  \label{eq: gQf-02.0}\\
\rv{\omega_{J}({\bf G}'_1)}=&\frac{1}{\sqrt{MT_1}}\sum_{zu}\sqrt{\lambda_{z}}\sum_{{m}} \alpha_{z{m}} (-1)^{({m}, {t})\cdot u}\rv{u, f(k_2, u|r_q)}_{Y_1} \rv{\psi_{z}}_{Z'},  \label{eq: gQf-02.05}
\end{align}
where $t=g(m|r_q)$ and $g$ is a purely random function. 
After this, ${\cal I}$ will continue with queries to $f, g$ oracles with $m'|r$ for $r\ne r_q$, intermediate unitaries,   and finally the projector $\Pi$ (on $Z$). Queries to $f,g$ oracles  are operated on $Y_0F_0$ (of $Z$); intermediate unitaries are  computational-basis-respecting (w.r.t. $Y_1$). So if we integrate these operations prior to $\Pi$, as unitary $V$, then 
$V$ is  the computational-basis-preserving unitary  w.r.t. $Y_1$. That is, $V$ can be written as $\sum_{i} \op{i}_{Y_1}\otimes V_i$ with unitaries $V_i$ on $Z'$ (parameterized by $g$) and $\{\rv{i}_{Y_1}\}_i$ the computational basis on $Y_1$. Then, $\Pi V$ will transforms $\rv{\omega_J({\bf G}'_1)}$ to  
\begin{align}
\rv{\omega'_{\cal I}({\bf G}'_1)}=\frac{1}{\sqrt{MT_1}}\sum_{zu}\sqrt{\lambda_{z}}\sum_{{m}} \alpha_{z{m}} (-1)^{({m}, {t})\cdot u}\rv{u, f(k_2, u|r_q)}_{Y_1} \rv{\psi_{uz}}_{Z'},  \label{eq: gQf-02.06}
\end{align}
where $t=g(m|r_q)$. After Ver$_k^-$, it becomes
\begin{align}
\rv{\omega_{{\cal I}}({\bf G}'_1)}{=} \frac{1}{{MT_1}}\sum_{zu}\sqrt{\lambda_{z}}\sum_{{ma}} \alpha_{z{m}} (-1)^{({m+a}, {t+b})\cdot u}\rv{a}_{Y_1} \rv{\psi_{uz}}_{Z'},  \label{eq: gQf-5}
\end{align}
where  $t=g(m, r_q)$ and $b=g(a, r_q)$. 

\vspace{.05in} \noindent {\bf Game } {\bf G}$_2$. \quad We modify ${\bf G}'_1$ to {\bf G}$_2$ so that $g$ appears in  a superposition (instead of first sampling $g$). Under this modification,  we can write 
\begin{align}
\rv{\omega_{\cal I}({\bf G}_2)}&=\frac{1}{MT_1}\sum_{zg}\sqrt{\lambda_{zg}}\sum_{{uma}} \alpha_{z{m}g} (-1)^{({m+a}, {t+b})\cdot u}\rv{a}_{Y_1} \rv{\psi_{uzg}}_{Z}\rv{g}_D, \\
\rv{\omega_{ideal}({\bf G}_2)}&=\sum_{zg}\sqrt{\lambda_{zg}}\sum_{{um}} \alpha_{z{m}g} \rv{m}_{Y_1}\otimes  \frac{1}{MT_1}\sum_u\rv{\psi_{uzg}}_{Z}\rv{g}_D \\ 
\rv{\omega_{error}({\bf G}_2)}&=\frac{1}{MT_1}\sum_{zg}\sqrt{\lambda_{zg}}\sum_{{uma:\ m\ne a}} \alpha_{z{m}g} (-1)^{({m+a}, {t+b})\cdot u}\rv{a}_{Y_1} \rv{\psi_{uzg}}_{Z}\rv{g}_D,    \label{eq: gQf-10}
\end{align}
where $t=g(m|r_q)$ and $b=g(a|r_q)$ and the distribution of $g$ is absorbed into $\lambda_{zg}$ so $\sum_{zg}\lambda_{zg}=1$.  Since $\rv{g}_D$ is a computational basis (hence orthonormal) on $D$ and is not changed (formally a control register of other operations including $V$ and challenge verification), measuring $D$ in this basis at the start of the game (resulting in game ${\bf G}_1'$) is the same as measuring at the end of game ${\bf G}_2$. This indicates that  
\begin{align}
{\bf E}_{g, k_2}(||\rv{\omega_{error}}({\bf G}'_1)||^2)={\bf E}_{k_2}(||\,\rv{\omega_{error}({\bf G}_2)}\,||^2). \label{eq: G1'G2} 
\end{align}

However, this format of $\rv{\omega_{error}({\bf G}_2)}$ does not allow us to bound its norm. We need a more specific expression. Toward this, we re-inspect the challenge authentication query and its response in ${\bf G}_2$. Since ${\cal I}$ did not make queries of form $*|r_q$ to oracle $g$ (prior to the challenge authentication query), Eq. (\ref{eq: gQf-02.0})(\ref{eq: gQf-02.05}) can be adaptively can be written as      

{\tiny
\begin{align}
\rv{\omega'_{J}({\bf G}_2)}=&\left(\sum_{zg_{\bar{B}}}\sqrt{\lambda_{zg_{\bar{B}}}}\left(\sum_{{m}} \alpha_{zmg_{\bar{B}}} \rv{m}_{Y_1}\right) \rv{\psi_{zg_{\bar{B}}}}_{Z'}\rv{g_{\bar{B}}}_{D_{\bar{B}}}\right)\otimes \rv{\phi}_{D_B},  \label{eq: gQf-02.001}\\
\rv{\omega_{J}({\bf G}_2)}=&\frac{1}{\sqrt{MT_1^2}}\sum_{zg_{\bar{B}}}\sqrt{\lambda_{zg_{\bar{B}}}}\sum_{{mut}} \alpha_{z{m}g_{\bar{B}}} (-1)^{({m}, {t})\cdot u}\rv{u, f(k_2, u|r_q)}_{Y_1} \rv{\psi_{zg_{\bar{B}}}}_{Z'}\rv{g_{\bar{B}}}_{D_{\bar{B}}}\rv{t}_{D_{m|r_q}}\otimes \rv{\phi}_{D_{B-\{m|r_q\}}},  \label{eq: gQf-02.002}
\end{align}
} 
where $B=\{m|r_q: m\in {\cal M}\}\subseteq {\cal M}\times {\cal R}$, $\bar{B}={\cal M}\times {\cal R}-B,$ $g_A$ is a function from $A\rightarrow {\cal T}_1$ and $\rv{\phi}_{D_E}=\frac{1}{T_1^{|E|/2}}\sum_{g_E}\rv{g_E}_{D_E}$ with $g_E$ enumerated over every function from $E$ to ${\cal T}_1$ and the distribution of $g_{\bar{B}}$ is absorbed into $\lambda_{zg_{\bar{B}}}$ (so $\sum_{zg_{\bar{B}}}\lambda_{zg_{\bar{B}}}=1$) and $\sum_{m\in {\cal M}} |\alpha_{zmg_{\bar{B}}}|^2=1$ for any $z, g_{\bar{B}}$.  Then, ${\cal I}$ applies the computational-basis-preserving (w.r.t $Y_1$) operator $V$ on $Y_1Z'D_{\bar{B}}$ (integrating the  queries to $f(k_2, \cdot|r), g(k_1, \cdot|r)$ oracles with $r\ne r_q$ that operate on $Z'D_{\bar{B}}$, intermediate unitaries  on $Y_1Z'$ that is computational-basis-preserving w.r.t $Y_1$), followed by the final projector $\Pi$ on $Z$. We know that $V$ can be written as a form of $\sum_{ig_{\bar{B}}}\op{i}_{Y_1}\otimes V_{ig_{\bar{B}}}\otimes \op{g_{\bar{B}}}_{D_{\bar{B}}}$ with unitary $V_{ig_{\bar{B}}}$ operating on $Z'$. This transforms Eq. (\ref{eq: gQf-02.002}) to 

{\tiny
\begin{align} 
\rv{\omega'_{\cal I}({\bf G}_2)}=&\frac{1}{\sqrt{MT_1^2}}\sum_{zg_{\bar{B}}}\sqrt{\lambda_{zg_{\bar{B}}}}\sum_{{mut}} \alpha_{z{m}g_{\bar{B}}} (-1)^{({m}, {t})\cdot u}\rv{u, f(k_2, u|r_q)}_{Y_1} \rv{\psi_{uzg_{\bar{B}}}}_{Z'}\rv{g_{\bar{B}}}_{D_{\bar{B}}}\rv{t}_{D_{m|r_q}}\otimes \rv{\phi}_{D_{B-\{m|r_q\}}},  \label{eq: gQf-02.003}
\end{align}
} 
where $||\rv{\psi_{uzg_{\bar{B}}}}_Z||\le 1$ (due to projector $\Pi$).  Thus, verifying $\rv{\omega'_{\cal I}{\bf G}_2)}$ will give 
$\rv{\omega_{\cal I}({\bf G}_2)}=\rv{\omega_{ideal}({\bf G}_2)}+\rv{\omega_{error}({\bf G}_2)},$ where  

{\tiny
\begin{align} 
\rv{\omega_{error}({\bf G}_2)}=&\frac{1}{{MT_1^2}}\sum_{zg_{\bar{B}}}\sqrt{\lambda_{zg_{\bar{B}}}}\sum_{{mutab: m\ne a}} \alpha_{z{m}g_{\bar{B}}} (-1)^{({m+a}, {t+b})\cdot u}\rv{a}_{Y_1} \rv{\psi_{uzg_{\bar{B}}}}_{Z'}\rv{g_{\bar{B}}}_{D_{\bar{B}}}\rv{t}_{D_{m|r_q}}\rv{b}_{D_{a|r_q}}\otimes \rv{\phi}_{D_{B-\{m|r_q, a|r_q\}}},  \label{eq: gQf-02.004} \\
\rv{\omega_{ideal}({\bf G}_2)}=&\sum_{zg_{\bar{B}}}\sqrt{\lambda_{zg_{\bar{B}}}}\sum_{{mut}} \alpha_{z{m}g_{\bar{B}}}\rv{m}_{Y_1} \left(\frac{1}{{MT_1}}\sum_u\rv{\psi_{uzg_{\bar{B}}}}_{Z'}\right)\rv{g_{\bar{B}}}_{D_{\bar{B}}}\otimes \rv{\phi}_{D_{B}}.  \label{eq: gQf-02.004}
\end{align}
} 
Here $\rv{\omega_{ideal}}$ has used the facts that when $m=a$, the component $\rv{a,b}_{Y_1}$ for $b\ne t$ will be removed in the verification Ver$^-_k$ and that 
$\frac{1}{\sqrt{T_1}} \sum_{t} \rv{t}_{D_{m|r_q}}=\rv{\phi}_{D_{m|r_q}}.$

In the following, we upper bound $||\,\rv{{\omega}_{error}({\bf G}_2)}\,||^2$ which will turn out to be small.
Toward this, we first consider the 
inner product of 
\begin{center} 
$\rv{a}\rv{g_{\bar{B}}}_{D_{\bar{B}}}\rv{t}_{D_{m|r_q}}\rv{b}_{D_{a|r_q}} \rv{\phi}_{D_{B-\{m|r_q, a|r_q\}}}$ and

 $\rv{a'}\rv{g'_{\bar{B}}}_{D_{\bar{B}}}\rv{t'}  _{D_{m'|r_q}}\rv{b'}_{D_{a'|r_q}}\rv{\phi}_{D_{B-\{m'|r_q, a'|r_q\}}}. $  
\end{center}  
This inner product will   result in  several cases:
 \begin{itemize}
\item If $(a, b)\ne (a', b')$ or $g_{\bar{B}}\ne g'_{\bar{B}}$, the inner product is 0. 
\item If $(a, b)=(a', b')$,   $g_{\bar{B}}=g'_{\bar{B}}$ but $m'\ne m$,  the inner product  is  $1/T_1$. 
\item If $(a, b)=(a', b')$,  $g_{\bar{B}}=g'_{\bar{B}}$ and  $m'=m$ but $t\ne t'$, the inner product is 0.
\item If $(a, b)=(a', b')$,  $g_{\bar{B}}=g'_{\bar{B}}$ and $(m, t)=(m', t')$, the inner product  is at most  1. 
 \end{itemize} 
 Therefore, we can write $||\,\rv{{\omega}_{error}({\bf G}_3)}\,||^2=\frac{1}{M^2T_1^4} (A_0+A_1)$, where  

{\small
\begin{align}
\nonumber 
A_0=&\frac{1}{T_1}\sum_{uu'zz'mm'att'g_{\bar{B}}: |\{a, m, m'\}|=3} \sqrt{\lambda_{zg_{\bar{B}}}\lambda_{z'g_{\bar{B}}}} \bar{\alpha}_{z{m}g_{\bar{B}}} {\alpha}_{z'{m'}g_{\bar{B}}}\times \\
&\sum_b (-1)^{({m+a}, {t+b})\cdot u+({m'+a}, {t'+b})\cdot u'}\ip{\psi_{uzg_{\bar{B}}}}{\psi_{u'z'g_{\bar{B}}}},   \label{eq: gQf-11} \\
\nonumber 
A_1=&\sum_{uu'zz'matg_{\bar{B}}: a\ne m} \sqrt{\lambda_{zg_{\bar{B}}}\lambda_{z'g_{\bar{B}}}} \bar{\alpha}_{z{m}g_{\bar{B}}} {\alpha}_{z'{m}g_{\bar{B}}} \times \\
&\sum_b (-1)^{({m+a}, {t+b})\cdot (u+u')}\ip{\psi_{uzg_{\bar{B}}}}{\psi_{u'z'g_{\bar{B}}}}.   \label{eq: gQf-11.0}
\end{align}
}

Consider $A_0$ first. 
Write $u=(u_1, u_2)$ and $u'=(u_1', u_2')$. Consider
\begin{align}
f_{amm'uu'}&\stackrel{def}{=}\sum_{b} (-1)^{(a+m, b+t)\cdot (u_1, u_2)+(a+m', b+t')\cdot (u_1', u_2')}\\
&=(-1)^{(a+m, t)\cdot (u_1, u_2)+(a+m', t')\cdot (u_1', u_2')} \sum_b (-1)^{b\cdot(u_2+u_2')}.
\end{align}
So if $u_2\ne u_2'$, then $f_{amm'uu'}=0.$ Thus, Eq. (\ref{eq: gQf-11}) can be simplified as

{\small
\begin{align}
\nonumber 
A_0=&\sum_{uu'_1zz'mm'att'g_{\bar{B}}: |\{a, m, m'\}|=3} \sqrt{\lambda_{zg_{\bar{B}}}\lambda_{z'g_{\bar{B}}}} \bar{\alpha}_{z{m}g_{\bar{B}}} {\alpha}_{z'{m'}g_{\bar{B}}}\times \\ 
&(-1)^{({m+a}, {t})\cdot (u_1, u_2)+({m'+a}, {t'})\cdot (u'_1, u_2)}\ip{\psi_{uzg_{\bar{B}}}}{\varphi_{u'z'g_{\bar{B}}}}.   \label{eq: gQf-12}
\end{align}
}

Further, given  $m\ne m'$, let 
\begin{align}
f'_{mm'uu_1'}&:{=}\sum_{a\not\in \{m, m'\}} (-1)^{(a+m, t)\cdot (u_1, u_2)+(a+m', t')\cdot (u_1', u_2)}\\
&=(-1)^{(m, t)\cdot (u_1, u_2)+(m', t')\cdot (u_1', u_2)} \sum_{a\not\in \{m,m'\}} (-1)^{a\cdot(u_1+u_1')}.
\end{align}

If $u_1=u_1'$, then $f'_{mm'uu_1'}=(M-2)(-1)^{(m+m', t+t')\cdot (u_1, u_2)}. $

If $u_1\ne u_1',$ then 
\begin{align}
f'_{mm'uu_1'}=-(-1)^{(m, t)\cdot (u_1, u_2)+(m', t')\cdot (u_1', u_2)} \sum_{a\in \{m,m'\}} (-1)^{a\cdot(u_1+u_1')}.
\label{eq: gQf-13}
\end{align}

Therefore, we can write $A_0=\Delta_0+\Delta_1$, where $\Delta_0 $ (resp. $\Delta_1$) corresponds to the summation in $A_0$ with $u_1=u_1'$ (resp. $u_1\ne u_1'$). Notice that 
\begin{align}
|\Delta_0|&\le  ({M-2})\sum_{uzz'mm'g_{\bar{B}}tt'} \sqrt{\lambda_{zg_{\bar{B}}}\lambda_{z'g_{\bar{B}}}} |\alpha_{z{m}g_{\bar{B}}} \bar{\alpha}_{z'{m'}g_{\bar{B}}} \ip{\psi_{uzg_{\bar{B}}}}{\psi_{uz'g_{\bar{B}}}}|\\
\le& MT_1^3({M-2})\sum_{zz'mm'g_{\bar{B}}} \sqrt{\lambda_{zg_{\bar{B}}}\lambda_{z'g_{\bar{B}}}} |\bar{\alpha}_{z{m}g_{\bar{B}}}{\alpha}_{z'{m'}g_{\bar{B}}}|    \\
\le& M^3T_1^3({M-2})\sum_{zz'g_{\bar{B}}} \sqrt{\lambda_{zg_{\bar{B}}}\lambda_{z'g_{\bar{B}}}} \quad\quad  \mbox{/* $\sum_{m}|\alpha_{zmg_{\bar{B}}}|^2=1$ for any $zg_{\bar{B}}$, and, }   \label{eq: gQf-14}\\
& \mbox{$\sum_{mm'}\beta_m\gamma_{m'}=(\sum_m\beta_m)(\sum_{m'} \gamma_{m'})\le M^2 (\sum_m\beta^2_m)(\sum_{m'} \gamma^2_{m'})$ */}  \label{eq: mm'cauchy}\\ 
 =& M^3T_1^3(M-2)\sum_{g_{\bar{B}}} (\sum_{z} \sqrt{\lambda_{zg_{\bar{B}}}})^2 \\
\le& M^3T_1^3({M-2})\sum_{g_{\bar{B}}}M\sum_{z}\lambda_{zg_{\bar{B}}}\le M^4T_1^3({M-2}).
\end{align}
where the  final inequality uses $\sum_{zg_{\bar{B}}}\lambda_{zg_{\bar{B}}}=1.$ The second last inequality uses the fact that the dimension from label $z$ in Eq. (\ref{eq: gQf-2.0}) is at most $M.$

Now let us focus on $\Delta_1. $ Applying Eq. (\ref{eq: gQf-13}) to  Eq. (\ref{eq: gQf-12}) with restriction to $u_1'\ne u_1$, we have 
\begin{align}
|\Delta_1|\le &2\sum_{uu'_1zz'g_{\bar{B}}tt' {mm'}:\ u_1\ne u_1', m\ne m'} \sqrt{\lambda_{zg_{\bar{B}}}\lambda_{z'g_{\bar{B}}}} |\bar{\alpha}_{z{m}g_{\bar{B}}} {\alpha}_{z'{m'}g_{\bar{B}}}\ip{\psi_{uzg_{\bar{B}}}}{\psi_{u'z'g_{\bar{B}}}}|\\
\le & 2M^2T_1^3\sum_{zz'g_{\bar{B}} {mm': \ m\ne m'}} \sqrt{\lambda_{zg_{\bar{B}}}\lambda_{z'g_{\bar{B}}}} |\bar{\alpha}_{z{m}g_{\bar{B}}} {\alpha}_{z'{m'}g_{\bar{B}}}|\\
\le & 2M^4T_1^3\sum_{zz'g_{\bar{B}} } \sqrt{\lambda_{zg_{\bar{B}}}\lambda_{z'g_{\bar{B}}}} \quad\quad  \mbox{/* by Eq. (\ref{eq: mm'cauchy}) and $\sum_m |\alpha_{zmg_{\bar{B}}}|^2=1$ */}\\
\le&  2M^4T_1^3 \sum_{g_{\bar{B}}} M \sum_{z} \lambda_{zg_{\bar{B}}}\le 2M^5T_1^3, 
\end{align}
where the last inequality follows similarly as $\Delta_0.$  Therefore,
\begin{align}
|A_0|\le |\Delta_0|+|\Delta_1|\le {3M^5}{T_1^3}. \label{eq: gQf-15}
\end{align}

Now let us consider $A_1$ in Eq. (\ref{eq: gQf-11.0}). Again, if $u_2\ne u_2'$, then the contribution of summation over $b$ will give 0 (similar to the case  in $A_0$). Thus, $A_1$ can be simplified as 
\begin{align}
\nonumber 
A_1=T_1\sum_{uu'_1zz'g_{\bar{B}}mat: \ {m\ne a}} &\sqrt{\lambda_{zg_{\bar{B}}}\lambda_{z'g_{\bar{B}}}} \bar{\alpha}_{z{m}g_{\bar{B}}} {\alpha}_{z'{m}g_{\bar{B}}} \times \\
&(-1)^{(m+a)\cdot (u_1+u_1')}\ip{\psi_{uzg_{\bar{B}}}}{\psi_{u'z'g_{\bar{B}}}}.   \label{eq: gQf-16}
\end{align}
Again, this has two cases $u_1=u_1'$ and $u_1\ne u_1'. $ Write $A_1=\eta_0+\eta_1$, where $\eta_0$ corresponds to $u_1=u_1'$ case and $\eta_1$ corresponds to $u_1\ne u_1'$ case. Thus,

\begin{align}
|\eta_0|\le & T_1^3M(M-1) \sum_{zz'g_{\bar{B}}m} \sqrt{\lambda_{zg_{\bar{B}}}\lambda_{z'g_{\bar{B}}}} |\bar{\alpha}_{z{m}g_{\bar{B}}} {\alpha}_{z'{m}g_{\bar{B}}}|\\
\le& T_1^3M(M-1) \sum_{zz'g_{\bar{B}}} \sqrt{\lambda_{zg_{\bar{B}}}\lambda_{z'g_{\bar{B}}}} \\
& \mbox{  /* Cauchy-Schwarz on index $m$  \&  $\sum_m |\alpha_{zmg_{\bar{B}}}|^2=1, \forall z$ */}\\ 
=&  T_1^3M(M-1) \sum_{g_{\bar{B}}} (\sum_z \sqrt{\lambda_{zg_{\bar{B}}}})^2\le T_1^3M^2(M-1) \sum_{g_{\bar{B}}} \sum_z \lambda_{zg_{\bar{B}}}\\
=& T_1^3M^2(M-1). 
\end{align}

Then, consider $\eta_1$. Notice if there is no restriction  $m\ne a$, then $\eta_1$ should be zero. Thus,  
\begin{align}
|\eta_1|\le&  T_1\sum_{uu'_1zz'g_{\bar{B}}tm} \sqrt{\lambda_{zg_{\bar{B}}}\lambda_{z'g_{\bar{B}}}} |\bar{\alpha}_{z{m}g_{\bar{B}}} {\alpha}_{z'{m}g_{\bar{B}}}\ip{\psi_{uzg_{\bar{B}}}}{\psi_{u'z'g_{\bar{B}}}}|\\
 \le & T_1^3M^2\sum_{zz'g_{\bar{B}}m} \sqrt{\lambda_{zg_{\bar{B}}}\lambda_{z'g_{\bar{B}}}} |\bar{\alpha}_{z{m}g_{\bar{B}}} {\alpha}_{z'{m}g_{\bar{B}}}|\\
 \le & T_1^3M^2\cdot M=T_1^3M^3, 
\end{align}

Combining the bounds for $A_0$ and $A_1$,  we have

\begin{align}
||\,\rv{{\omega}_{error}({\bf G}_3)}\,||^2\le \frac{3T_1^3M^5+2M^3T_1^3}{M^2T_1^4}\le \frac{5M^3}{T_1}.
\end{align}
This bound is for the case where there exists  a challenge authentication query. We now consider the case where no challenge authentication  query was queried.   In this case, after $g$ replaced by random function and further replaced by the standard quantum random oracle. It suffices to show that ${\bf E}_{k_2}(||\rv{\omega_{\cal I}({\bf G}_2}||^2)$ is negligible (recall that $\rv{\omega_{ideal}({\bf G}_2)}=0$).  Further, we assume that after Ver$_2$ and Fourier inverse transform to challenge verification query $\rv{\omega_{\cal I}'({\bf G}_2)}$ with nonce $r_q$. Since no query with nonce $r_q$ has been issued by ${\cal I}$, the state  (prior to Ver$_1$ in the challenge verification query) becomes  
\begin{align}
 \sum_{m t g_{\bar{B}}} \alpha_{mtg_{\bar{B}}} \rv{m, t}_{Y_1}\rv{\psi_{mtg_{\bar{B}}}}_{Z'}\rv{g_{\bar{B}}}_{D_{\bar{B}}}\otimes \rv{\phi}_{D_B},   \label{eq: gQf-19}
 \end{align}
where $B=\{m|r_q: m\in {\cal B}\}$ as before and $\sum_{mtg_{\bar{B}}}|\alpha_{mtg_{\bar{B}}}|^2\le 1$.  Now since $m|r_q$ was not queried to the random oracle $g$,  after the verification of Ver$_k^-$, it will become
\begin{align}
\rv{\omega_{\cal I}({\bf G}_2)}=\frac{1}{T_1^{1/2}} \sum_{m t g_{\bar{B}}} \alpha_{mtg_{\bar{B}}} \rv{m}_{Y_1}\rv{\psi_{mtg_{\bar{B}}}}_{Z'} \rv{g_{\bar{B}}}_{D_{\bar{B}}} \rv{t}_{D_{m|r_q}}\otimes \rv{\phi}_{D_{B-\{m|r_q\}}},   \label{eq: gQf-20}
 \end{align}

So in this case,  $||\,\rv{\omega_{\cal I}({\bf G}_2)}\,||^2\le 1/T_1$! As a summary, $||\rv{\omega_{error}({\bf G}_2)}||^2\le \frac{5M^3}{T_1}$, negligible. Combining with  the relation at Eq. (\ref{eq: G1'G2}) between ${\bf G}_1', {\bf G}_2$, we conclude the lemma.   $\hfill\blacksquare$

\section{Proof of Theorem \ref{thm: gQf}} \label{app: gQf} 

{\bf Theorem \ref{thm: gQf}. }   {\em For keyed functions $g(k_1, \cdot): {\cal M}\times \{0, 1\}^\nu\rightarrow {\cal T}_1$ and $f(k_2, \cdot): {\cal M}\times {\cal T}_1\times \{0, 1\}^\nu\rightarrow {\cal T}_2$ with $k_1, k_2\leftarrow {\cal K}$,  $g(k_1, \cdot)$ is  a pseudorandom function with $M=O(T_1^{1/3}2^{-\log^2 \nu})$  and  $f(k_2, \cdot)$ is $({\cal FULL}^{g(k_1, \cdot)}, {\cal COMP}^{g(k_1, \cdot)})$-reducible. Then,  the $AQA$ framework with $f$ and $g$ is secure. }  \\ 

Before we provide the formal proof details, we  give the proof road map as a reading guide. 
\begin{itemize} 
\item[1.]  In the original security game ${\bf G}_0$, the outer authentication reduces the real adversary $O$  to a basis-respecting adversary ${\cal I}$. This is summarized at  Eq. (\ref{eq: gQf-1.5}).
\item[2.]  The pseudorandomness of $g$ allows to replace it in {\bf G}$_0$ by a completely random function, resulting in security game ${\bf G}_1$. This is summarized at Eq. (\ref{eq: gQf-2}). 
\item[3.]  The regular verification is made unitary as in Section \ref{sect: alter-ver}. Tracing out the auxiliary register $R$ in $Z$ (due to $U_q$ in preparing the challenge verification query) is temporarily removed. Tracing out $R$ at the end of game is   the same as tracing out it before the challenge verification, as the challenge verification will not touch the traced registers. Similarly, tracing the ancilla registers for regular verification at the end of the game is the same at right after each verification query. This will  result in a security game ${\bf G}_1'$.  The advantage of this change is that the final output  state in ${\bf G}_1'$, $\omega_{\cal I}({\bf G}_1')$,  now is a pure state.   Lemma \ref{le: purify} summarizes the relation between ${\bf G}_1'$ and ${\bf G}_1$. 
\item[4.] We write $\rv{{\omega_{\cal I}({\bf G}_1')}}=\rv{\omega_{ideal}}+\rv{\omega_{error}}$, where $\rv{\omega_{ideal}}$ is the ideal part (that later is shown to be simulatable by an ideal adversary) and $\rv{\omega_{error}}$ is an error term that we want to show that $\rv{\omega_{error}}$ has a small squared norm in average (see Lemma \ref{le: error-bound}). This implies that  $\rv{\omega_{\cal I}}({\bf G}_1')$ is close to $\rv{\omega_{ideal}}$ (see Eq. (\ref{eq: gQf-b-1})). 
\item[5.]  Construct an ideal adversary ${\cal I}_{ideal}$ in ${\bf G}_1'$ so that the final output state $\rv{\omega_{{\cal I}_{ideal}}({\bf G}_1'}=\rv{\omega_{ideal}}.$ This is summarized in Lemma \ref{le: gQf-ideal}.
\item[6.]  ${\cal I}_{ideal}$ (in ${\bf G}_1'$) uses the oracle access to the completely random function $g(\cdot)$. When $g(\cdot)$ is replaced by $g(k_1, \cdot)$, it becomes an ideal adversary in ${\bf G}_0$. The closeness between   $\rv{\omega_{{\cal I}_{ideal}}({\bf G}_1'}$ 
and $\rv{\omega_{\cal I}({\bf G}_1'}$ is used to show $\omega_{\cal I} ({\bf G}_0)\approx \omega_{{\cal I}_{ideal}}({\bf G}_0)$. This is done in the paragraph after Eq. (\ref{eq: gQf-b-2}). From Item 1, this further indicates $\omega_O({\bf G}_0)\approx \omega_{{\cal I}_{ideal}}({\bf G}_0)$. The theorem follows. 
\end{itemize}

\vspace{.10in} \noindent {\bf Proof. } The correctness holds obviously. We now focus on the soundness. Let  ${\omega_A}$ be   the finally  verified  state $\omega_q$ involving adversary $A$ with implicit parameter set $\Theta$ (including  $k=(k_1, k_2)$ and random  parameters specifying $g$ and $f$).  For simplicity, we assume $\Theta=\{k\}$ only,  as the proof does not explicitly use other parameters and will be almost identical to this simplified  case.   Denote $\omega_q'$  involving adversary $A$ (the state after $U_q$ in the model),  by   ${\omega'_{A}}.$  We use Ver$_2(\cdot)$ to represent the verification of the  outer authentication (i.e., the authentication using $f(k_2, \cdot)$) and use Ver$_1(\cdot)$ to represent the verification of the inner authentication (i.e., the authentication using $g(k_1,\cdot)$). In both cases, the verification is defined via   Eq. (\ref{eq: syn-1}) for the regular verification queries and via Eq. (\ref{eq: syn-3}) for the challenge verification query.

Given  $O\in {\cal FULL}$ against  the AQA framework, we can formulate it to $O_f\in {\cal FULL}^{g(k_1, \cdot)}(f)$. Specifically, given access to $g(k_1, \cdot)$ oracle, $O_f$ invokes $O$ and answers its queries. Each authentication  query from $O$ can be answered by an oracle query to $g(k_1, \cdot)$  oracle, followed by  Fourier transform by himself and then an authentication  query to $f(k_2, \cdot)$ oracle. The challenge authentication query from $O$, if any,  induces the challenge  authentication  query of $O_f$ to $f(k_2, \cdot)$. Further,  each verification query from $O$ can be decomposed in a similar but reverse manner. The final verification query to $f(k_2, \cdot)$ by oracle $O_f$ (due to the challenge verification  query from $O$)  will be his  challenge verification query.  Besides, ${O}_f$ follows  $O$ for the remaining (intermediate) operators. From our formulation of $O_f$, we know 
${\omega_{O}'}={\omega_{O_f}'}. $     As $f$ is  $({\cal FULL}^{g(k_1, \cdot)}, {\cal COMP}^{g(k_1, \cdot)})$-reducible, there exists   ${\cal I}_f\in {\cal COMP}^{g(k_1, \cdot)}_{O_f}(f)$ s.t.
\begin{align}
\mbox{Ver}_2({\omega'_{O_f}}) \mbox{ and } \mbox{Ver}_2({\omega'_{{\cal I}_f}}). \label{eq: gQf-1}
\end{align}
are indistinguishable, where, by the  reducibility definition,  the distinguisher is also allowed to make one query to $g(k_1, \cdot)$ oracle and ${\cal I}_f$ can not make query with nonce $r_J$ to $f, g$ oracles.

This ${\cal I}_f$ gives an adversary ${\cal I}\in  {\cal COMP}^{g(k_1, \cdot), f(k_2, \cdot)}_O$ against AQA protocol: since ${\cal I}_f$ follows $O_f$ till reaching $\omega_{J}$ (no challenge authentication query can be defautly regarded as $J=q+1$, in which case,  it completely follows $O_f$),  ${\cal I}$ follows $O$ will also reach the same $\omega_{J}$. Then, ${\cal I}$ exactly follows ${\cal I}_f$ (recall that ${\cal I}$ has access to $f(k_2, \cdot)$ oracle and $g(k_1, \cdot)$ oracle so it can act the same as ${\cal I}_f$). Especially,  ${\cal I}$ will not make regular authentication and regular verification queries any more after the challenge authentication query $A_J$ as it can be simulated with oracle access to $f, g$; also, the same as ${\cal I}_f$, ${\cal I}$ will not make query with nonce $r_J$ to $f, g$ oracles after query $A_J$.  Thus,  ${\omega'_{{\cal I}}}={\omega'_{{\cal I}_f}}$.

 As a summary, we have
\begin{align}
\mbox{Ver}_2(\omega_{O}')=\mbox{Ver}_2(\omega_{O_f}')\approx \mbox{Ver}_2(\omega_{{\cal I}_f}')=\mbox{Ver}_2(\omega_{{\cal I}}'). 
\end{align} 
Especially,  $\mbox{Ver}_2(\omega'_O)\approx \mbox{Ver}_2(\omega'_{{\cal I}})$, which is still indistinguishable if   further applying  inverse Fourier transform on $Y_1$ and making one oracle query to $g(k_1, \cdot)$,  as the  distinguisher of Eq. (\ref{eq: gQf-1}) is allowed to make one query to $g(k_1, \cdot$). That is, 
$\omega_O\approx \omega_{{\cal I}}.$   

Denote the security game of AQA protocol  with real functions $g(k_1, \cdot)$ and $f(k_2, \cdot)$,   by ${\bf G}_0$. We will consider adversary ${\cal I}$ with access to $f, g$ oracles, or real  adversary $O$. We use $A({\bf G})$ to indicate variable $A$ in game ${\bf G}.$ So we have 
\begin{align}
\omega_{O}({\bf G}_0)\approx \omega_{{\cal I}}({\bf G}_0). \label{eq: gQf-1.5}
\end{align}

Then, we modify ${\bf G}_0$ so that $g(k_1, \cdot)$ is replaced by a completely random function $g$. Denote this game by ${\bf G}_1$.  By the pseudorandomness of $g(k_1, \cdot)$,
\begin{align}
{\omega}_{{\cal I}}({\bf G}_1) \mbox{ and } \omega_{{\cal I}}({\bf G}_0) \label{eq: gQf-2}
\end{align}
are indistinguishable, given the oracle  access to  $g(\cdot)/g(k_1, \cdot)$ (where $g(\cdot)$ represents the purely random function from ${\cal M}$ to ${\cal T}_1$) and $f(k_2, \cdot)$ as well.

Now let us analyze ${\omega'_{{\cal I}}({\bf G}_1)}$. Toward this, we first consider   a variant ${\bf G}_1'$ of ${\bf G}_1$, where Ver$_k$ for the (regular) verification query is replaced by Ver$_k'$ in Eq. (\ref{eq: syn-2}) (by challenger), followed by $\mbox{cSWAP}$ (by adversary ${\cal I}$) after receiving the query response. More specifically, the  adversary's  register $Z'$ in ${\bf G}_1'$ is  divided $N+1$ parts $ZB_1\cdots B_{N}R$ for a fixed $N$ (that is larger than the number of regular verification queries), where $B_i$ is an ancilla register $B$ in Eq. (\ref{eq: syn-4}) (with initial value $\sper$) when  ${\cal I}$ applies $\mbox{cSWAP}_{B_iF_0Y_0}$ on the response of challenger to the $i$th regular verification query.   Further, after $\mbox{cSWAP}_{B_iF_0Y_0}$,  $B_i$  will never be touched in ${\bf G}_1'$. As shown  at the end of  Section \ref{sect: syntax}, if we trace out $B_i$, then the verification in ${\bf G}_1'$ is identical to Ver$_k$ in {\bf G}$_1$.  Another change in ${\bf G}_1'$ from ${\bf G}_1$ is that ${\cal I}$ will not perform the  optional  tracing operation (as indicated in  Definition \ref{def: basis-resp}, applied to $\omega_{q-1}$) of ${\cal I}$ in ${\bf G}_1$. Suppose that this optional  tracing is on an ancilla register $R$.  So the effective difference between  ${\bf G}_1$ and   ${\bf G}_1'$ is that if  ${\bf G}_1'$  traces out $B_i$ for each $i$ after $\mbox{cSWAP}_{B_iF_0Y_0}$ operation  and  $R$ right before the challenge verification query, then it becomes ${\bf G}_1$. Further, we argue that if ${\bf G}_1'$ traces $B_i$'s and $R$ at the end of game (i.e., tracing $B_i$'s and $R$ directly on $\omega_{\cal I}({\bf G}_1')$), it still results in $\omega_{\cal I}({\bf G}_1)$.  Indeed, since $B_i$ is not touched after cSWAP$_{B_iY_0F_0}$, tracing out right after cSWAP$_{B_iY_0F_0}$ is equivalent to tracing out it at the end of game. Formally, this holds as $I_{ \neg B_{i}}\otimes \tr_{B_i}$ and $A_{\neg B_{i}}\otimes I_{B_i}$ commute, where $\neg B_{i}$ is the register $Z'$ with  $B_i$ removed and $A_{\neg B_{i}}$   is the product of operators on $\neg B_{i}$ after cSWAP$_{B_iF_0Y_0}$ is applied. Similarly, tracing out $R$ can be done after the challenge verification.   So we have  the following lemma. 
\begin{lemma}
Tracing out $R B_1\cdots B_N$ in $\omega_{\cal I}({\bf G}_1')$ will result in $\omega_{\cal I}({\bf G}_1)$.  \label{le: purify} 
\end{lemma}

Then,  ${\omega'_{{\cal I}}({\bf G}'_1)}$ is a pure state on register $Y_1Z'$  (parameterized by $g, k_2$) and so we write it as $\rv{\omega'_{{\cal I}}({\bf G}'_1)}$ or even  simply $\rv{\omega'_{{\cal I}}}$ when the context is clear. So $\rv{\omega_{{\cal I}}'}$ is a superposition over the computational basis with symbols in ${\cal M}\times {\cal T}_1\times {\cal T}_2\times {\cal Z}'$ (for some domain ${\cal Z}'$), parameterized by $g$ and $k_2$.  By  our adversary model, the nonce $r_q$ is either not queried before or it is equal to the nonce $r_{J}$ in the challenge authentication  query. We first consider the latter case and leave the former case for later.  Then, by Schmidt decomposition,  the challenge authentication query (at $A_J$) of ${\cal I}$ can be written as  
\begin{align}
\rv{\omega'_{J}}=&\sum_{z}\sqrt{\lambda_{z}}\left(\sum_{{m}} \alpha_{zm} \rv{m}_{Y_1}\right) \rv{\psi_{z}}_{Z'},  \label{eq: gQf-2.0} 
\end{align} 
Then, the response to the  challenge authentication query of ${\cal I}$ will be 
\begin{align} 
\rv{\omega_{J}({\bf G}'_1)}=&\frac{1}{\sqrt{MT_1}}\sum_{zu}\sqrt{\lambda_{z}}\sum_{{m}} \alpha_{z{m}} (-1)^{({m}, {t})\cdot u}\rv{u, f(k_2, u|r_q)} \rv{\psi_{z}},  \label{eq: gQf-2.05} 
\end{align}
where $\sum_m |\alpha_{zm}|^2=1,\sum_{z}\lambda_z=1$, $\{\psi_z\}_z$ orthonormal with dimension of $z$  at most $M$ and $t=g(m, r_q)$ with $g$ a purely random function.   

Observing  that  ${\cal I}$ is computational-basis-respecting (w.r.t. $Y_1$), the queries to $f(k_2, \cdot|r)$ and $g(k_1, \cdot|r)$ oracles with $r\ne r_J$ and intermediate operators and finally $\Pi V_{{\cal I}_f}$ are all computational-basis-respecting (w.r.t challenge register $Y_1$), the final challenge verification state can be rewritten as   
\begin{align}
\rv{\omega'_{{\cal I}}({\bf G}'_1)}=\frac{1}{\sqrt{MT_1}}\sum_{zu}\sqrt{\lambda_{z}}\sum_{{m}} \alpha_{z{m}} (-1)^{({m}, {t})\cdot u}\rv{u, f(k_2, u|r_q)}_{Y_1} \rv{\psi_{uz}}_{Z'},  \label{eq: gQf-2.1}
\end{align}
where $||\,\rv{\psi_{uz}}_{Z'}\,||\le 1$ (due to the projector $\Pi$ only on $Z$).  After Ver$_2$, it becomes

\begin{align}
\frac{1}{\sqrt{MT_1}}\sum_{zu}\sqrt{\lambda_{z}}\sum_{{m}} \alpha_{z{m}} (-1)^{({m}, {t})\cdot u}\rv{u}_{Y_1} \rv{\psi_{uz}}_{Z'},  \label{eq: gQf-3}
\end{align}

After inverse Fourier Transform on $Y_1$, it becomes 
\begin{align}
\frac{1}{{MT_1}}\sum_{zu}\sqrt{\lambda_{z}}\sum_{{mab}} \alpha_{z{m}} (-1)^{({m+a}, {t+b})\cdot u}\rv{a, b}_{Y_1} \rv{\psi_{uz}}_{Z'},  \label{eq: gQf-4}
\end{align}
with $t=g(m, r_q)$. After Ver$_1$, it becomes
\begin{align}
\rv{\omega_{{\cal I}}({\bf G}'_1)}{=} \frac{1}{{MT_1}}\sum_{zu}\sqrt{\lambda_{z}}\sum_{{ma}} \alpha_{z{m}} (-1)^{({m+a}, {t+b})\cdot u}\rv{a}_{Y_1} \rv{\psi_{uz}}_{Z'},  \label{eq: gQf-5}
\end{align}
where  $t=g(m, r_q)$ and $b=g(a, r_q)$. Write $\rv{\omega_{{\cal I}}({\bf G}'_1)}=\rv{\omega_{ideal}}+\rv{\omega_{error}},$  where $\rv{\omega_{ideal}}$ corresponds to the partial sum with $m=a$ and $\rv{\omega_{error}}$ corresponds to the partial sum with $m\ne a$. That is, 
\begin{align}
\rv{\omega_{ideal}}&=\sum_{z}\sqrt{\lambda_{z}}\sum_{{m}} \alpha_{z{m}} \rv{m}_{Y_1} \otimes \frac{1}{{MT_1}} \sum_u \rv{\psi_{uz}}_{Z'},  \label{eq: gQf-5.1}\\
\rv{\omega_{error}}&=\frac{1}{{MT_1}}\sum_{zu}\sqrt{\lambda_{z}}\sum_{{ma:\ m\ne a}} \alpha_{z{m}} (-1)^{({m+a}, {t+b})\cdot u}\rv{a}_{Y_1} \rv{\psi_{uz}}_{Z'}. \label{eq: gQf-5.2}
\end{align}

The following lemma claims that ${\bf E}_{g, k_2}(||\,\rv{\omega_{error}}\, ||^2)$ is small (see Appendix \ref{app: error-bound}). 
\begin{lemma}
${\bf E}_{g, k_2}(||\,\rv{\omega_{error}({\bf G}'_1)}\, ||^2)$ is negligible.  \label{le: error-bound}
\end{lemma}

So far we have considered the case where $r_q$ has been queried. When it was not queried before, we let the verified result $\rv{\omega_{{\cal I}}({\bf G}'_1)}=\rv{\omega_{ideal}}+\rv{\omega_{error}}$, where $\rv{\omega_{ideal}}:=0$. We show ${\bf E}_{g, k_2}(||\rv{\omega_{error}}||^2)$ is still small (which is still done  in Lemma \ref{le: error-bound}).

Then, we construct an ideal adversary ${\cal I}_{ideal}$ in {\bf G}$_1'$ so that $\rv{\omega_{{\cal I}_{ideal}}}=\rv{\omega_{ideal}}.$ Once we have this,  we know that
\begin{align}
&{\bf E}_{g, k_2}(|\,\op{\omega_{\cal I}}-\op{\omega_{ideal}}\,|_1) \label{eq: gQf-6}\\
\le &{\bf E}_{g, k_2}(2|\,\rv{\omega_{ideal}}\lv{\omega_{error}}\,|_1+|\,\op{\omega_{error}}\,|_1)\\
\le & {\bf E}_{g, k_2}(2\sqrt{\ip{\omega_{ideal}}{\omega_{ideal}}\cdot \ip{\omega_{error}}{\omega_{error}}}+\ip{\omega_{error}}{\omega_{error}}) \label{eq: gQf-7}\\
\le  & 3{\bf E}_{g, k_2}(\sqrt{\ip{\omega_{error}}{\omega_{error}}})\le 3\sqrt{{\bf E}_{g, k_2}(\ip{\omega_{error}}{\omega_{error}})}  \label{eq: gQf-7.0} \\
= &3\sqrt{{\bf E}_{g, k_2}(||\,\rv{\omega_{error}}\,||^2)}={\bf negl}(\nu), \label{eq: gQf-b-1} 
\end{align}
where Eqs. (\ref{eq: gQf-7})(\ref{eq: gQf-7.0}) hold from Cauchy-Schwarz inequality and the fact that   $||\,\rv{\omega_{error}}\,||^2=|\,\op{\omega_{error}}\,|_1 $. Notice that  
\begin{align} 
\omega_{\cal I}({\bf G}_1)=\tr_{RB_1\cdots B_N}(\omega_{\cal I}({\bf G}_1')) \mbox{ and } \omega_{{\cal I}_{ideal}}({\bf G}_1)=\tr_{RB_1\cdots B_N}(\omega_{{\cal I}_{ideal}}({\bf G}_1')). 
\end{align}    
By \cite[Sect 8.3.1]{NC00}, partial trace is a trace-preserving quantum operation and hence \cite[Theorem 9.2]{NC00} implies that 
\begin{align}
{\bf E}_{g, k_1}(|\omega_{\cal I}({\bf G}_1)-\omega_{ideal}({\bf G}_1)|_1)\le \mbox{Eq.} (\ref{eq: gQf-6})<{\bf negl}(\nu).  \label{eq: gQf-b-2} 
\end{align}

We will  construct an  ideal adversary ${\cal I}_{ideal}$ in ${\bf G}_1'$  so that $\rv{\omega_{{\cal I}_{ideal}}({\bf G}_1')}=\rv{\omega_{ideal}}. $  Once this is done, the adaptation to ${\cal I}_{ideal}$ in ${\bf G}_1$ is simple:  the game replaces $\mbox{cSWAP}_{B_iY_0F_0}\circ \mbox{Ver}'_k$ with Ver$_k$ (so ${\cal I}_{ideal}$ in ${\bf G}_1$ in answering a  verification query does nothing) and finally ${\cal I}_{ideal}$ in ${\bf G}_1$ traces out $R$.        In our construction, ${\cal I}_{ideal}$ in ${\bf G}_1'$ (hence in ${\bf G}_1$) will not use $g(\cdot)$, other than the authentication and verification queries through {\em oracle access}. Therefore, if  ${\bf G}_1$ uses  $g(k_1, \cdot)$,   ${\cal I}_{ideal}$ is an adversary in ${\bf G}_0$; if ${\bf G}_1$ uses  $g(\cdot)$,   ${\cal I}_{ideal}$ is an adversary in ${\bf G}_1$. By Pseudorandomness of $g(k_1, \cdot)$, $\omega_{{\cal I}_{ideal}}({\bf G}_1)\approx \omega_{{\cal I}_{ideal}}({\bf G}_0)$. We have already know previously that  $\omega_{\cal I}({\bf G}_1)\approx \omega_{\cal I}({\bf G}_0)$ (from pseudorandomness of $g(k, \cdot)$). Since ${\bf E}_{g, k_2}(|\omega_{\cal I}({\bf G}_1)-\omega_{{ideal}}({\bf G}_1)|_1)$ is negligibly, it follows $\omega_{{\cal I}_{ideal}}({\bf G}_1)\approx \omega_{\cal I}({\bf G}_1)$ and hence $\omega_{{\cal I}_{ideal}}({\bf G}_0)\approx \omega_{\cal I}({\bf G}_0)$. This concludes our theorem.

It remains to construct ${\cal I}_{ideal}$ in ${\bf G}_1'$.  Essentially,  ${\cal I}_{ideal}$ can be constructed from ${\cal I}$ as follows (details will be given soon). Till  query $J$, ${\cal I}_{ideal}$ follows ${\cal I}$. If ${\cal I}$ does not make a challenge authentication  query, then $\rv{\omega_{ideal}}=0$. Otherwise, after receiving the reply $\rv{\omega_{J{\cal I}}}$ from the  challenge authentication  query, ${\cal I}$ will apply queries to $g(k_1, \cdot|r)$ and $f(k_2, \cdot|r)$ with $r\ne r_q$, intermediate unitaries $U_i$'s on $Y_1Z'$  and finally unitary  $V_{{\cal I}_f}$ on $Y_1Z$, followed by a projector $\Pi$ on register $Z$. Then, ${\cal I}_{ideal}$ performs similarly, except that instead of operating on $Y_1Z'$, it operates on  $AZ'$ (for an ancilla register $A$, isomorphic to $Y_1$). In other words, it uses ancilla register $A$ to play the role of $Y_1$ and this happens only after the challenge authentication query.  The details of  ${\cal I}_{ideal}$ are    as follows.

\begin{itemize}

\item[1.] ${\cal  I}_{ideal}$ follows ${\cal I}$ in ${\bf G}_1'$ till right after the challenge authentication query (at some $A_J$), which has the state $\rv{\omega_{J}}$. Then, it simulates oracles $f, g$ using the secret key $k_2$ and $g$ (note: $g$ can be perfectly simulated in quantum polynomial time, due to Proposition \ref{prop: 0RO}).
\item[2.] $ {\cal I}_{ideal}$ creates $$\rv{\Phi_{k_2}}_{AA'}=\frac{1}{\sqrt{MT_1}}\sum_{x}\rv{x, f(k_2,x|r_q)}_{A}\rv{x, f(k_2,x|r_q)}_{A'}$$ (with access to oracle $f(k_2, \cdot)$, maintained by himself), where $A\otimes A'$ is isomorphic to $Y\otimes Y$.
 \item[3.] 
 After challenge authentication query with result $\rv{\omega_J}$, recall that  ${\cal I}$ will apply $U_i$'s  or queries to $f, g$ oracles  and finally applying $\Pi V_{{\cal I}_f}$, where $U_i$ is on $Y_1Z'$,  $f, g$ oracles work on $Y_0F_0$ (part of $Z$) and $\Pi$ is on $Z$ and $V_{{\cal I}_f}$ is on $Y_1Z'$ but all of them are computational-basis-respecting (w.r.t. $Y_1$). So collectively, it is a  computational-basis-respecting (w.r.t. $Y_1$) operator and we denote it by $V_{Y_1Z'}$. Under the attack of ${\cal I}$, $\rv{\omega_{\cal I}({\bf G}_1')}=\Pi V_{Y_1Z'}\rv{\omega_J({\bf G}_1')}.$ The attack of ${\cal I}_{ideal}$ will act similarly, except it applies $V$ to $AZ'$ (instead of $Y_1Z'$). This will result in $\rv{\omega''_{{\cal I}_{ideal}}({\bf G}_1')}=\Pi V_{AZ'}\rv{\omega_J({\bf G}_1')}_{Y_1Z'}\otimes \rv{\Phi_{k_2}}_{AA'}.$
      
  \item[4.] Finally, ${\cal I}_{ideal}$ makes the projector $\op{\Phi_{k_2}}_{AA'}$ (i.e., it applies projective measurement  $(\op{\Phi_{k_2}}, I-\op{\Phi_{k_2}})$ and discards the outcome 1). From Lemma below, the result is $\rv{\omega_{ideal}}_{Y_1Z'}\otimes \op{\Phi_{k_2}}_{AA'}$. Tracing out $\op{\Phi_{k_2}}_{AA'}$ gives   $\rv{\omega_{ideal}}$.
\end{itemize}
 This concludes our  theorem. $\hfill\square$

\begin{lemma} $\rv{\omega_{{\cal I}_{ideal}}({\bf G}_1')}=\rv{\omega_{ideal}({\bf G}_1')}$. \label{le: gQf-ideal}
\end{lemma}
\noindent {\em Proof. } The state after the challenge authentication query is  Eq. (\ref{eq: gQf-2.05}):
\begin{align} 
\rv{\omega_{J}({\bf G}'_1)}=&\frac{1}{\sqrt{MT_1}}\sum_{zu}\sqrt{\lambda_{z}}\sum_{{m}} \alpha_{z{m}} (-1)^{({m}, {t})\cdot u}\rv{u, f(k_2, u|r_q)}_{Y_1} \rv{\psi_{z}}. 
\end{align}
 When ${\cal I}$ applies  $V_{Y_1Z'}$ to  $\rv{\omega_{J}({\bf G}'_1)}$, by Eq.(\ref{eq: gQf-2.1}), we will have   
\begin{align}
\rv{\omega_{{\cal I}}'({\bf G}_1')}=\frac{1}{\sqrt{MT_1}}\sum_{zu}\sqrt{\lambda_{z}}\sum_{{m}} \alpha_{z{m}} (-1)^{({m}, {t})\cdot u}\rv{u, f(k_2, u|r_q)}_{Y_1} \rv{\psi_{uz}}_{Z'}.  \label{eq: gQf-3-1} 
\end{align}
In Step 3, ${\cal I}_{ideal}$ applies $V_{AZ'}$ to $\rv{\omega_{J}({\bf G}_1')}\otimes \rv{\Phi_{k_2}}_{AA'}$. By Eq. (\ref{eq: gQf-3-1}), it will transform this joint state $\rv{\omega_{J}({\bf G}_1')}\otimes \rv{\Phi_{k_2}}_{AA'}$ to  
\begin{align}
\frac{1}{{{MT_1}}}\sum_{zu}\sqrt{\lambda_{z}}\sum_{{mx}} \alpha_{z{m}} (-1)^{({m}, {t})\cdot u}\rv{u, f(k_2, u|r_q)}_{Y_1} \rv{\psi_{xz}}_{Z}\rv{x, s}_A\rv{x, s}_{A'},   \label{eq: gQf-9}
\end{align}
where $s=f(k_2, x|r_q)$.
Projecting register $AA'$ on $\rv{\Phi_{k_2}}$ and using the fact $\ip{x, s, x, s}{\Phi_{k_2}}=\frac{1}{\sqrt{MT_1}}$, it becomes
\begin{align}
\frac{1}{(MT_1)^{3/2}}\sum_{zu}\sqrt{\lambda_{z}}\sum_{{mx}} \alpha_{z{m}} (-1)^{({m}, {t})\cdot u}\rv{u, f(k_2, u|r_q)}_{Y_1} \rv{\psi_{xz}}_{Z'} \rv{\Phi_{k_2}}. 
\end{align}
Tracing out the tensor product system $\rv{\Phi_{k_2}}$ on $AA'$ and verifying $Y_1$ by challenger (using challenge verification $\mbox{Ver}_k^-$), it becomes
\begin{align}
\sum_{z}\sqrt{\lambda_{z}}\sum_{{m}} \alpha_{z{m}} \rv{m}_Y \otimes \frac{1}{MT_1}\sum_x \rv{\psi_{xz}}_{Z'}.
\end{align}
This is exactly $\rv{\omega_{ideal}}$, desired!   $\hfill\blacksquare $

\section{ Proof of Theorem \ref{thm: gcomp}} \label{app: gcomp} 

\noindent {\bf Theorem  \ref{thm: gcomp}. }   {\em Let ${\cal R}$ be the domain of nonce and ${\cal M}$ be the domain of message.  If $f(k, \cdot):  {\cal M}\times {\cal R} \rightarrow {\cal T}$ is a $2q$-wise independent function with $k\leftarrow {\cal K}$ and $|{\cal M}|=O(|{\cal T}|^{1/2} 2^{-\log^2\nu})$, then  $f(k, \cdot)$   is $({\cal FULL}_q^{W}, {\cal COMP}_q^{W})$-reducible with  $W$ independent of $k$. } 

\vspace{.10in} \noindent {\bf Proof. } For an adversary $O\in {\cal FULL}_q^{W}$, we need to find ${\cal I}\in {\cal COMP}_{qO}^{W}$ to satisfy the reducibility condition: $\omega_O\approx \omega_{\cal I}$, where the distinguisher is allowed to make one query to oracle $W$.  Toward this, we fix nonces ${\bf r}$ for simplicity. Then, $O$ will issue  $q$ authentication and verification  queries, including regular authentication or verification query and challenge authentication or verification query.  The regular query is for learning and will be given on register $Y_0F_0$ (part of $Z$), where $Y_0$ is the message input register and $F_0$ is the one qubit decision register. The challenge authentication query is optional and will be given on register $Y_1$ and  the final query is  a challenge verification query on $Y_1$, verified using Ver$^-_k$. We will not explicitly mention the query to oracle ${W}$ as that can be integrated  into  operators between authentication/verification queries. Then,  $O$ finally will receive the verified state $\omega_O$ (on $ZY_1$).  Denote this game by ${\bf G}_0$.

\vspace{.05in}\noindent {\bf Game G}$_1$. We modify {\bf G}$_0$ so that $f(k, \cdot)$ is replaced by random oracle $f(\cdot)$ (i.e., a purely random function from ${\cal M}$ to ${\cal T}$). By Lemma \ref{le: Q=RF}, the final states in {\bf G}$_1$ and ${\bf G}_0$ are perfectly indistinguishable (note: since $k$ is independent of $W$, the oracle access to $W$ by distinguisher does not affect the indistinguishability as the indistinguishability in Lemma \ref{le: Q=RF} is information theoretical so it can simulate the oracle by himself). Further, we can replace $\rv{f}$ with its uniform superposition $\frac{1}{\sqrt{N}}\sum_f\rv{f}$ (i.e., the standard random oracle $StO$):  since register $\rv{f}$ is a control register for all the operators in the game (see Section \ref{sect: quantum_intro} for control register), measuring $\rv{f}$ at the beginning or the end of the game does not change the final joint state $\omega_O$ on $ZY_1$ registers.  Here $N$ is the total number of $f$'s.

\vspace{.05in} \noindent {\bf Game } ${\bf G}_2$. \quad We modify ${\bf G}_1$ to ${\bf G}_2$, similar to the modification from ${\bf G}_1$ to ${\bf G}_1'$ in Theorem \ref{thm: gQf}. 
Specifically, the adversary $O$'s  register $Z'$ in ${\bf G}_2$ is  divided into $N+1$ parts $ZB_1\cdots B_{N}$ for a fixed $N$ ($N$ larger than number of verification queries), where $B_i$ is used as  the ancilla register $B$ in  Eq. (\ref{eq: syn-2}) (with initial value $\sper$) for the $i$th verification query.   Precisely,     the challenger replaces Ver$_k$ with Ver$_k'$ in Eq. (\ref{eq: syn-2}) in response to a  verification query and when receiving the reply, $O$ applies  $\mbox{cSWAP}_{B_iF_0Y_0}$. Then, each $B_i$ after this will never be touched in ${\bf G}_2$. We assume that  $O$ in both ${\bf G}_1$ and ${\bf G}_2$ will  not apply an optional tracing operation on other ancilla registers as well  when preparing $\omega_q'$. This is for simplicity only  as a distinguisher can trace out them   by itself before performing the distinguishing task (because tracing by $O$ or by distinguisher does not affect the result as this  tracing operation on these  ancilla registers commutes with the Ver$^-_k$, noticing that   these  traced registers will not be used by  Ver$^-_k$ at all).    Similar to Lemma \ref{le: purify}, we have 
\begin{lemma}
Tracing out $B_1\cdots B_N$ in $\rv{\omega_{O}({\bf G}_2)}$ will result in $\omega_{O}({\bf G}_1)$.  \label{le: purify-f} 
\end{lemma} 

Then,  ${\omega'_{{\cal I}}({\bf G}_2)}$ is a pure state on register $Y_1Z'$  (parameterized by $g, k_2$) and so we write it as $\rv{\omega'_{\cal I}({\bf G}_2)}$ or even  simply $\rv{\omega'_{\cal I}}$ when the context is clear. So $\rv{\omega_{{\cal I}}'}$ is a superposition over computational basis states with symbols in ${\cal M}\times {\cal T}\times {\cal Z}'$ (for some domain ${\cal Z}'$), entangled with $\rv{g}$.  By  our adversary model, the nonce $r_q$ is either not queried before or it is equal to the nonce $r_{J}$ in the challenge authentication  query. We first consider the latter case and leave the former case for later. Then, by Schmidt decomposition,  we can write the challenge authentication query and its response as 

\begin{align}
\rv{\omega'_{J}({\bf G}'_1)}=&\sum_{z}\sqrt{\lambda_{z}}\left(\sum_{{m}} \alpha_{zm} \rv{m}_{Y_1}\right) \rv{\psi_{z}}_{Z'}, \\
\rv{\omega_{J}({\bf G}'_1)}=&\frac{1}{\sqrt{MT}}\sum_{zu}\sqrt{\lambda_{z}}\sum_{{m}} \alpha_{z{m}} (-1)^{({m}, {t})\cdot u}\rv{u, f(k_2, u|r_q)} \rv{\psi_{z}},  
\end{align}
where $\sum_m |\alpha_{zm}|^2=1,\sum_{z}\lambda_z=1$, $\{\psi_z\}_z$ orthonormal with dimension of $z$  at most $M$ and $t=g(m, r_q)$ with $g$ a purely random function and $M=|{\cal M}|$ and $T={\cal T}|.$

Now before proceeding, we characterize ${\bf G}_2$. We consider two cases: $O$ makes a challenge authentication  query at query $A_J$ for some $1\le J<q$ (so $r_q=r_J$), or, it never makes a challenge authentication  query (so $r_q$ has never been queried). Consider the first case. Assume that   a challenge authentication  query is made at some $A_J$ with nonce $r_J$ (which is $r_q$). Let  $B=\{m|r_q: m\in {\cal M}\}\subseteq {\cal M}\times {\cal R}$, $\bar{B}={\cal M}\times {\cal R}-B,$ $f_A$ is a function from $A\rightarrow {\cal T}$ and $\rv{\phi}_{D_E}=\frac{1}{T^{|E|/2}}\sum_{f_E}\rv{f_E}_{D_E}$ with $f_E$ enumerated over every function from $E$ to ${\cal T}$.  Notice that $r_J$  was not queried before the challenge authentication query. Thus,  by Schmidt decomposition,  $\rv{\omega_{J}'}$ (the challenge authentication query) can be written as 
\begin{align} 
\rv{\omega_{J}'}=\left(\sum_{zf_{\bar{B}}}\sqrt{\lambda_{zf_{\bar{B}}}}\Big{(}\sum_{{m}} \alpha_{z{m}f_{\bar{B}}} \rv{{m}, 0}_{Y_1} \Big{)}\rv{\psi_{zf_{\bar{B}}}}_{Z'}\rv{f_{\bar{B}}}_{D_{\bar{B}}}\right)\otimes \rv{\phi}_{D_B},
\end{align} 
where the distribution of $f_{\bar{B}}$ is absorbed into $\lambda_{zf_{\bar{B}}}$ (i.e., $\sum_{zf_{\bar{B}}}\lambda_{zf_{\bar{B}}}=1$) and $\{\rv{\psi_{zf_{\bar{B}}}}\}_z$ for each $f_{\bar{B}}$ is a set of orthonormal states of size at most $M$ and $\sum_{m}|\alpha_{zmf_{\bar{B}}}|^2=1$ for each $z, f_{\bar{B}}$. 
 After the query, it becomes
\begin{align}
\rv{\omega_{J}}=\frac{1}{T^{1/2}}\sum_{zf_{\bar{B}}}\sqrt{\lambda_{zf_{\bar{B}}}}\sum_{{mt}} \Big{(}\alpha_{z{m}f_{\bar{B}}} \rv{{m}, t}_{Y_1} \Big{)}\rv{\psi_{zf_{\bar{B}}}}_{Z'}\rv{f_{\bar{B}}}_{D_{\bar{B}}}\rv{t}_{D_{m|r_q}}\otimes \rv{\phi}_{D_{B-\{m|r_q\}}}.  \label{eq: gcomp-1}
\end{align}
Then, $O$ applies a unitary $V$ on registers $Y_1$ and $Z'$ (integrating the authentication and verification queries after query $A_J$ and the intermediate unitaries on $Z'$), followed by a final projector $\Pi$ on $Z$ (part of $Z'$),  mapping  $\rv{{m}, {t}}\otimes \rv{\psi_{zf_{\bar{B}}}}\otimes \rv{f_{{\bar{B}}}}_{D_{\bar{B}}}\mapsto \rv{\Gamma_{{m t}zf_{\bar{B}}}}\otimes \rv{f_{{\bar{B}}}}_{D_{\bar{B}}}$, as $D_{\bar{B}}$ is a control register for $V$ (i.e., it does not change $D_{\bar{B}}$ in the computational basis). Further,  we rewrite $\rv{\Gamma_{mtzf_{\bar{B}}}}$ as
\begin{align}
\rv{\Gamma_{mtzf_{\bar{B}}}}=\sum_{ab} \beta_{ab}^{mtzf_{\bar{B}}}\rv{a, b}_{Y_1}\otimes \rv{\gamma_{ab}^{mtzf_{\bar{B}}}}_{Z'},
\end{align}
where $\{\rv{\gamma_{ab}^{mtzf_{\bar{B}}}}\}_{a, b}$  is a collection of vectors for register $Z'$ with norm at most 1 (due to projector  $\Pi$) and $\sum_{ab}|\beta_{ab}^{mtzf_{\bar{B}}}|^2=1$.  So the joint state after $\Pi V$ is 
\begin{align}
\rv{\omega_q'}=\left(\frac{1}{T^{1/2}}\sum_{zf_{\bar{B}}}\sqrt{\lambda_{zf_{\bar{B}}}} \sum_{mtab} \alpha_{z{m}f_{\bar{B}}}\beta_{ab}^{mtzf_{\bar{B}}}\rv{a, b}\otimes \rv{\gamma_{ab}^{mtzf_{\bar{B}}}} \rv{f_{\bar{B}}}_{D_{\bar{B}}}\rv{t}_{D_{m|r_q}}\right)\otimes \rv{\phi}_{D_{B-\{m|r_q\}}}.   \label{eq: gcomp-2}
\end{align}

 We divide $\rv{\omega_q'}$ into two parts: $\rv{\omega_q'}=\rv{\omega'_{ideal}}+\rv{\omega'_{error}}$, where $\rv{\omega'_{ideal}}$ is  the part with $a=m$ while $\rv{\omega'_{error}}$ is the remaining part (i.e., $m\ne a$). 
 Then, after the verification, it becomes $\rv{\omega_O}=\rv{\omega_{ideal}}+\rv{\omega_{error}}$, where 
{\small 
\begin{align}
\rv{\omega_{ideal}}=\left(\frac{1}{T^{1/2}}\sum_{zf_{\bar{B}}}\sqrt{\lambda_{zf_{\bar{B}}}} \sum_{mt} \alpha_{z{m}f_{\bar{B}}}\beta_{mt}^{mtzf_{\bar{B}}}\rv{m}_{Y_1}\otimes \rv{\gamma_{mt}^{mtzf_{\bar{B}}}}_{Z'} \rv{f_{\bar{B}}}_{D_{\bar{B}}}\rv{t}_{D_{m|r_q}}\right)\otimes \rv{\phi}_{D_{B-\{m|r_q\}}}.   \label{eq: gcomp-4}
\end{align}
}
and 
{\small 
\begin{align}
\rv{\omega_{error}}=\left(\frac{1}{T}\sum_{zf_{\bar{B}}}\sqrt{\lambda_{zf_{\bar{B}}}} \sum_{mtab: m\ne a} \alpha_{z{m}f_{\bar{B}}}\beta_{ab}^{mtzf_{\bar{B}}}\rv{a}\otimes \rv{\gamma_{ab}^{mtzf_{\bar{B}}}} \rv{f_{\bar{B}}}_{D_{\bar{B}}}\rv{t}_{D_{m|r_q}}\rv{b}_{D_{a|r_q}}\right)\otimes \rv{\phi}_{D_{B-\{m|r_q, a|r_q\}}}.   \label{eq: gcomp-5}
\end{align}
} 

In the following, we upper bound $||\,\rv{\omega_{error}}\,||$ which turns out to be small. Toward this, let us first look at  the inner product between 
\begin{align}
    &\rv{a}_{Y_1}\rv{f_{\bar{B}}}_{D_{\bar{B}}}\rv{t}_{D_{m|r_q}}\rv{b}_{D_{a|r_q}}\otimes \rv{\phi}_{D_{B-\{m|r_q, a|r_q\}}}. \mbox{ and } \\
    &\rv{a'}_{Y_1}\rv{f'_{\bar{B}}}_{D_{\bar{B}}}\rv{t'}_{D_{m'|r_q}}\rv{b'}_{D_{a'|r_q}}\otimes \rv{\phi}_{D_{B-\{m'|r_q, a'|r_q\}}},
\end{align}
 with $m\ne a$ and $m'\ne a'$. We have   the following cases: 
 \begin{itemize}
\item If $(a, b)\ne (a', b')$ or $f_{\bar{B}}\ne f_{\bar{B}}'$, the inner product is 0. 
\item If $(a, b)=(a', b')$ and  $f_{\bar{B}}= f_{\bar{B}}'$ but $m'\ne m$,  the inner product is $1/T$. 
\item If $(a, b)=(a', b')$,  $f_{\bar{B}}= f_{\bar{B}}'$ and  $m'=m$ but $t\ne t'$, the inner product is 0.
\item If $(a, b)=(a', b')$ and  $f_{\bar{B}}= f_{\bar{B}}'$ and $(m, t)=(m', t')$, the inner product is 1. 
 \end{itemize} 
  Therefore, we can write $||\,\rv{{\omega}_{error}}\,||^2=(A_0+A_1)/T^2$, 
  where 
\begin{align}
A_0= \sum_{z'zf_{\bar{B}}t mab: a\ne m}\sqrt{\lambda_{zf_{\bar{B}}}\lambda_{z'f_{\bar{B}}}}
\bar{\alpha}_{z{m}f_{\bar{B}}}{\alpha}_{z'mf_{\bar{B}}}\bar{\beta}_{ab}^{mtzf_{\bar{B}}} {\beta}_{ab}^{mtz'f_{\bar{B}}}
\ip{\gamma_{ab}^{mtzf_{\bar{B}}}}{\gamma_{ab}^{mtz'f_{\bar{B}}}}, \label{eq: gcomp-10}
\end{align}

\begin{align}
\nonumber 
A_1=\frac{1}{T} \sum_{z'zf_{\bar{B}} m'mtt'ab: |\{a, m', m\}|=3}&\sqrt{\lambda_{zf_{\bar{B}}}\lambda_{z'f_{\bar{B}}}}
\bar{\alpha}_{z{m}f_{\bar{B}}}{\alpha}_{z'm'f_{\bar{B}}}\times \\ 
&\bar{\beta}_{ab}^{mtzf_{\bar{B}}}{\beta}_{ab}^{m't'z'f_{\bar{B}}}\ip{\gamma_{ab}^{mtzf_{\bar{B}}}}{\gamma_{ab}^{m't'z'f_{\bar{B}}}}, \label{eq: gcomp-7}
\end{align}
Consider $A_1$ first. We have 
\begin{align}
|A_1|\le&  \frac{1}{T} \sum_{z'zf_{\bar{B}}tt' m'm:\ m'\ne m}\sqrt{\lambda_{zf_{\bar{B}}}\lambda_{z'f_{\bar{B}}}}
|\bar{\alpha}_{z{m}f_{\bar{B}}}{\alpha}_{z'm'f_{\bar{B}}}| \sum_{ab} |\beta_{ab}^{mtzf_{\bar{B}}} \bar{\beta}_{ab}^{m't'z'f_{\bar{B}}}|\\
\le & {T}\sum_{z'zf_{\bar{B}} m'm: m\ne m'}\sqrt{\lambda_{zf_{\bar{B}}}\lambda_{z'f_{\bar{B}}}}
|\bar{\alpha}_{z{m}f_{\bar{B}}}{\alpha}_{z'm'f_{\bar{B}}}| \\
& \mbox{ /* by Cauchy-Schwarz with $\sum_{ab} |\beta_{ab}^u|^2=1$ */}\\
\nonumber 
\le& {T}\sum_{f_{\bar{B}}zz'} \frac{1}{2}\sum_{m'm} (\lambda_{zf_{\bar{B}}}|\bar{\alpha}_{z{m}f_{\bar{B}}}|^2+\lambda_{z'f_{\bar{B}}}|{\alpha}_{z'm'f_{\bar{B}}}|^2)\\
= & {T} \cdot M\sum_{f_{\bar{B}}zz'} \lambda_{zf_{\bar{B}}}=M^2T, \quad\quad\quad /*\sum_{m}|\alpha_{zmf_{\bar{B}}}|^2=1 , \sum_{z f_{\bar{B}}} \lambda_{zf_{\bar{B}}}=1 */ 
\label{eq: gcomp-9}
\end{align}
where we note  that the dimension of Schmidt decomposition from  $z$ or $z'$ is at most $M.$ Then, we focus on $A_0$. Notice that

\begin{align}
|A_0|
\le&  \sum_{z'zf_{\bar{B}}t mab}\sqrt{\lambda_{zf_{\bar{B}}}\lambda_{z'f_{\bar{B}}}}
|\alpha_{z{m}f_{\bar{B}}}\bar{\alpha}_{z'mf_{\bar{B}}}\beta_{ab}^{mtzf_{\bar{B}}} \bar{\beta}_{ab}^{mtz'f_{\bar{B}}}
\ip{\gamma_{ab}^{mtzf_{\bar{B}}}}{\gamma_{ab}^{mtz'f_{\bar{B}}}}|, \label{eq: gcomp-10} \\
\le & \sum_{z'zf_{\bar{B}}t mab}\sqrt{\lambda_{zf_{\bar{B}}}\lambda_{z'f_{\bar{B}}}}
|\alpha_{z{m}f_{\bar{B}}}\bar{\alpha}_{z'mf_{\bar{B}}}\beta_{ab}^{mtzf_{\bar{B}}} \bar{\beta}_{ab}^{mtz'f_{\bar{B}}}| \\
\le & T\sum_{z'zf_{\bar{B}} m}\sqrt{\lambda_{zf_{\bar{B}}}\lambda_{z'f_{\bar{B}}}}  
|\alpha_{z{m}f_{\bar{B}}}\bar{\alpha}_{z'mf_{\bar{B}}}|,\quad   \mbox{/* as $\sum_{ab}|\beta_{ab}^{u}|^2=1$ */} \label{eq: gcom-10.0} \\
 \le & T\sum_{z'zf_{\bar{B}}}\sqrt{\lambda_{zf_{\bar{B}}}\lambda_{z'f_{\bar{B}}}},\quad   \mbox{/* as $\sum_{m}|\alpha_{zmf_{\bar{B}}}|^2=1$ for {\em any} $zf_{\bar{B}}$ */} \\
=& T\sum_{f_{\bar{B}}} (\sum_z \sqrt{\lambda_{zf_{\bar{B}}}})^2\le TM\sum_{f_{\bar{B}}}\sum_{z}\lambda_{zf_{\bar{B}}}=MT.  \label{eq: gcom-10.5} 
\end{align}
where Eqs. (\ref{eq: gcom-10.0})-(\ref{eq: gcom-10.5}) all have used Cauchy-Schwarz inequality.  
Therefore,
\begin{align}
||\,\rv{{\omega}_{error}}\,||^2\le \frac{1}{T^2}\cdot (M^2T+MT)\le \frac{2M^2}{T}.  \label{eq: gcomp-11}
\end{align}

Next, we consider the case where no challenge authentication  query is made.  Since no query with nonce $r_q$ has been issued, the state for the challenge verification query can be written as   
\begin{align}
\rv{\omega_O'}= \sum_{m t, f_{\bar{B}}} \alpha_{mtf_{\bar{B}}} \rv{m, t}_{Y_1}\rv{\varphi_{mtf_{\bar{B}}}}_{Z'}\rv{f_{\bar{B}}}_{D_{\bar{B}}}\otimes \rv{\phi}_{D_B},   \label{eq: gQf-19}
 \end{align}
where $B=\{m|r_q: m\in {\cal B}\}$ as before and $\sum_{mtf_{\bar{B}}}|\alpha_{mtf_{\bar{B}}}|^2\le 1$.  Now since $m|r_q$ was not queried to the random oracle $f$,  the verification gives
\begin{align}
\rv{\omega_O}=\frac{1}{T^{1/2}} \sum_{m t f_{\bar{B}}} \alpha_{mtf_{\bar{B}}} \rv{m}_{Y_1}\rv{\varphi_{mtf_{\bar{B}}}}_{Z} \rv{f_{\bar{B}}}_{D_{\bar{B}}} \rv{t}_{D_{m|r_q}}\otimes \rv{\phi}_{D_{B-\{m|r_q\}}},   \label{eq: gQf-20}
 \end{align}
So in this case,  $||\,\rv{\omega_O}\,||^2\le 1/T$,  as $\sum_{mtf_{\bar{B}}}|\alpha_{mtf_{\bar{B}}}|^2\le 1. $  Therefore, similar to Eq. (\ref{eq: gQf-6}) (without the expectation), we have
 \begin{align}
|\, \op{\omega_O}-\op{\omega_{ideal}}\, |_1\le& 3\sqrt{\max(2M^2/T, 1/T)}\le \frac{5M}{T^{1/2}}. \label{eq: gcomp-11a} 
 \end{align}

  Now if we can construct  ${\cal I}\in {\cal COMP}^W_O$ in ${\bf G}_2$, with access to standard random oracle   to achieve  state  $\rv{\omega_{ideal}}$ (that is, $\rv{\omega_{{\cal I}}({\bf G}_2)}=\rv{\omega_{ideal}({\bf G}_2)}$), then we have $|\omega_O({\bf G}_2)-\omega_{{\cal I}}({\bf G}_2)|_1\le \frac{5M}{T^{1/2}}$, negligible! Here we recall that for a pure state $\rv{\sigma}$, its matrix version is denoted by $\sigma$).  Further, if we adapt ${\cal I}$ to ${\bf G}_1$, where the challenger uses Ver$_k$ to verify (which is equivalent to trace out  $B_1B_2\cdots B_N$ (of $Z'$) in ${\bf G}_2$), then ${\cal I}$ will achieve $\omega_{ideal}({\bf G}_1)$.   As a quantum operator (including the partial trace operation) reduces the trace distance (see \cite[Theorem 9.2]{NC00}),   this gives 
$|\omega_O({\bf G}_1)-\omega_{{\cal I}}({\bf G}_1)|_1\le \frac{5M}{T^{1/2}}$. 
Finally, $StO$ in ${\bf G}_1$ is replaced by $f(k, \cdot)$, we get ${\bf G}_0$. By the perfect indistinguishability between $StO$ and the $2q$-independence  of $f(k, \cdot),  $ we have $\omega_{\cal I}({\bf G}_1)$ and $\omega_{\cal I}({\bf G}_0)$ (under adversary ${\cal I}$) are perfectly indistinguishable and   $\omega_O({\bf G}_1)$ and  $\omega_O({\bf G}_0)$ (under adversary $O$) are also perfectly indistinguishable, where the distinguisher is access to registers $Y_1Z$ (but not register $D$). So  $\omega_O({\bf G}_0)$ and $\omega_{{\cal I}}({\bf G}_0) $ are indistinguishable. This will conclude our theorem.

It remains to construct ${\cal I}$ in ${\bf G}_2$ that has the access to $StO$ to achieve $\rv{\omega_{ideal}}$. Toward this, ${\cal I}$ will use more ancilla registers (besides $Z'$). ${\cal I}$ is described as follows. 
\begin{itemize}
    \item[1.]  ${\cal I}$ first creates  auxiliary registers ${M}' {T}'{Z}_0$ where $M'T'$ is isomorphic to $MT$ (i.e., $Y_1$) and $Z_0$ is a qubit register.
\item[2.] ${\cal I}$ follows $O$ (on $Z'Y_1$), until it reaches the state $\rv{\omega_{J}}$ (the state right after  the challenge authentication query $A_J$). If no challenge authentication  query is made, it creates a dummy invalid authentication message (such as $\rv{\aleph}_Y$) on  $Y_1$ register in  $\rv{\omega_{\cal I}'}$ which will be verified to $\rv{\omega_{\cal I}}=0$. Otherwise, $\rv{\omega_{J}}$ will be the response to the challenge authentication  query and then ${\cal I}$ creates $\rv{\omega_{J}}_{MTZ'D}\rv{0}_{M'T'Z_0}$ and continues Step 3.
\item[3.] Then, ${\cal I}$ coherently copies $MT$ registers into $M'T'$ and applies  the unitary $V$ of the real adversary on $M'T'Z'D$ registers, followed by projector $\Pi$ on $Z$ (part of $Z'$), where $V$ integrates the regular authentication/verification queries and intermediate unitaries by $O$. But here ${\cal I}$ applies $V_{M'T'Z'D}$ while $O$ applies $V_{MTZ'D}$. Then, ${\cal I}$  compares $MT$ and $M'T'$ in the computational basis. If they are equal, then wrote 0 on $Z_0$; otherwise, it writes $1$ to $Z_0$.   Then, it applies projector $\op{0}_{Z_0}$ on  $Z_0$ (i.e., it applies  the projector measurement $(\op{0}, \op{1})$ and we are concerned with the outcome is 0).
 \item[4.] It then applies unitary $$\rv{m}_M\rv{t}_T\rv{m'}_{M'}\rv{t'}_{T'}\mapsto \rv{m}_M\rv{t}_T\rv{m+m'}_{M'}\rv{t+t'}_{T'}.$$ Since the measurement on $Z_0$ has outcome 0, it always has \begin{align}
     \rv{m}_M\rv{t}_T\rv{m}_{M'}\rv{t}_{T'}\mapsto \rv{m}_M\rv{t}_T\rv{0}_{M'}\rv{0}_{T'}.
  \end{align}
That is, after the measurement, the state on $M'T'Z_0$ is $\rv{0}_{M'T'Z_0}$, which is in tensor product with $Y_1Z'$ registers and is traced out, leaving the state on $MTZ'$ being   $\rv{\omega_{ideal}}$.
\end{itemize}
The verification  that following the action of ${\cal I}$ above (starting from $\rv{\omega_{J}}$ in the expression at Eq. (\ref{eq: gcomp-1}))  will indeed result in  $\rv{\omega_{ideal}}$, is routine and straightforward. But for completeness, we give it in the following claim.   $\hfill\square$ 

\vspace{.10in} \noindent {\bf Claim. } {\em Under the attack of ${\cal I}$, the verified result on $MTZ'D$ is $\rv{\omega_{ideal}}$} 

\vspace{.05in} \noindent {\em Proof. } If challenge authentication query is not made, $\rv{\omega_{\cal I}}=0=\rv{\omega_{ideal}}$ holds as desired; otherwise, we can start from Eq. (\ref{eq: gcomp-1}): 

\begin{align}
\rv{\omega_{J}}=\frac{1}{T^{1/2}}\sum_{zf_{\bar{B}}}\sqrt{\lambda_{zf_{\bar{B}}}}\sum_{{m}} \Big{(}\alpha_{z{m}f_{\bar{B}}} \rv{{m}, t}_{Y_1} \Big{)}\rv{\psi_{zf_{\bar{B}}}}_{Z'}\rv{f_{\bar{B}}}_{D_{\bar{B}}}\rv{t}_{D_{m|r_q}}\otimes \rv{\phi}_{D_{B-\{m|r_q\}}},  \label{eq: gcomp-100}
\end{align}
which is the same state as ${\bf G}_2$ involving adversary $O$. 

After attaching $\rv{0}_{M'T'Z_0}$ to it and coherently copying  $MT$ to $M'T'$, it becomes 
{\small 
\begin{align*}
\rv{\omega_{J}}=\frac{1}{T^{1/2}}\sum_{zf_{\bar{B}}}\sqrt{\lambda_{zf_{\bar{B}}}}\sum_{{mt}} \Big{(}\alpha_{z{m}f_{\bar{B}}} \rv{{m}, t}_{Y_1}\rv{m, t}_{M'T'}\rv{0}_{Z_0} \Big{)}\rv{\psi_{zf_{\bar{B}}}}_{Z'}\rv{f_{\bar{B}}}_{D_{\bar{B}}}\rv{t}_{D_{m|r_q}}\otimes \rv{\phi}_{D_{B-\{m|r_q\}}}, 
\end{align*}
} 
Then, ${\cal I}$ simulates the operation of the real adversary $O$ (except replacing register $Y_1=MT$ with $M'T'$). After the challenge authentication query, in the attack by $O$, $\Pi V_{MTZ'D_{\bar{B}}}$ is applied to $\rv{\omega_{J}}$, resulting in Eq. (\ref{eq: gcomp-2}).  In the simulation of ${\cal I}$, it  applies operator $\Pi V_{M'T'Z'D_{\bar{B}}}$ to $\rv{\omega_J}_{MTZ'D}\otimes \rv{\Phi_{k_2}}_{AA'}$. By Eq. (\ref{eq: gcomp-2}), this will result in  

{\small 
\begin{align*}
\rv{\omega_{\cal I}''}=\left(\frac{1}{T^{1/2}}\sum_{zf_{\bar{B}}}\sqrt{\lambda_{zf_{\bar{B}}}} \sum_{mtab} \alpha_{z{m}f_{\bar{B}}}\beta_{ab}^{mtzf_{\bar{B}}}\rv{m, t}_{MT}\rv{a, b}_{M'T'}\rv{0}_{Z_0}\otimes \rv{\gamma_{ab}^{mtzf_{\bar{B}}}}_{Z'} \rv{f_{\bar{B}}}_{D_{\bar{B}}}\rv{t}_{D_{m|r_q}}\right)\otimes \rv{\phi}_{D_{B-\{m|r_q\}}}.  
\end{align*}
} 

Then, ${\cal I}$ writes the bit $(a, b)==(m, t)$ to $Z_0$ (with $\rv{0}_{Z_0}$ for equality and $\rv{1}_{Z_0}$ for inequality) and projects to $\rv{0}_{Z_0}$. This updates $\rv{\omega''_{\cal I}}$ to 
{\small 
\begin{align*}
\rv{\omega_{\cal I}'''}=\left(\frac{1}{T^{1/2}}\sum_{zf_{\bar{B}}}\sqrt{\lambda_{zf_{\bar{B}}}} \sum_{mt} \alpha_{z{m}f_{\bar{B}}}\beta_{mt}^{mtzf_{\bar{B}}}\rv{m, t}_{MT}\rv{m, t}_{M'T'}\rv{0}_{Z_0}\otimes \rv{\gamma_{mt}^{mtzf_{\bar{B}}}}_{Z'} \rv{f_{\bar{B}}}_{D_{\bar{B}}}\rv{t}_{D_{m|r_q}}\right)\otimes \rv{\phi}_{D_{B-\{m|r_q\}}}.  
\end{align*}
} 
Then, adding register $MT$ to $M'T'$ (which changes  $M'T'Z_0$ back to $\rv{0}_{M'T'Z_0}$), will update $\rv{\omega_{\cal I}'''}$ to $\rv{\omega_{\cal I}'}\otimes \rv{0}_{M'T'Z_0}$, where 

{\small 
\begin{align*}
\rv{\omega_{\cal I}'}=\left(\frac{1}{T^{1/2}}\sum_{zf_{\bar{B}}}\sqrt{\lambda_{zf_{\bar{B}}}} \sum_{mt} \alpha_{z{m}f_{\bar{B}}}\beta_{mt}^{mtzf_{\bar{B}}}\rv{m, t}_{MT}\otimes \rv{\gamma_{mt}^{mtzf_{\bar{B}}}}_{Z'} \rv{f_{\bar{B}}}_{D_{\bar{B}}}\rv{t}_{D_{m|r_q}}\right)\otimes \rv{\phi}_{D_{B-\{m|r_q\}}}.  
\end{align*}
} 

Then, it traces out $\rv{0}_{M'T'Z_0}$ and sends $\rv{\omega_{\cal I}'}$ for verification.  Now since $t$ is valid, the verification by challenger will result in $\rv{\omega_{ideal}}$ in Eq. (\ref{eq: gcomp-4}), desired!     $\hfill\blacksquare$  \\ 

\noindent {\bf Remark. } It is worth pointing out that although the $2q$-wise independence is defined over the full domain ${\cal M}\times {\cal R}$, the superposition considered in this step is only over the message space ${\cal M}$, mainly because the challenge nonce $r_q$ is fixed for one query across the message superposition. This explains why the resulting bound depends on $|{\cal M}|$, not $|{\cal M}|\cdot |{\cal R}|$.

\section{Supporting Materials for Analysis of Clifford Authentication Scheme}   \label{app: Clifford} 
\subsection{Background on Stabilizer Codes and  Clifford Operations}
Let $X$ and $Z$ be the Pauli NOT and phase qubit operators and $Y=iXZ$.  Let ${\cal P}_n$ be the Pauli group of $n$-qubit operators consisting of $\mu A_1\otimes A_2\otimes \cdots \otimes A_n$ with $\mu \in \{\pm 1, \pm i\}$ and $A_i\in \{I_2, X, Z, Y\}. $ When $\mu=1$, $P$ is {\em canonic}.  Since each  eigenvalue of $I_2, X, Z, Y$ is either  1 or $-1$,  so is any $P\in {\cal P}_n$ with $\mu=\pm 1.$   A {\em stabilizer code} on $n$-qubit is defined by an Abelian subgroup ${\cal S}\subseteq {\cal P}_n$ that does not contain $-I_{2^n}$ (the identity operator of $n$-qubit). In this case, $\mu$ in $\mu A_1\otimes \cdots\otimes A_n$ must be $1$ or $-1$,  as $A_i^2=I_2$ always so $\mu=\pm i$ will imply the square of this product operator is $-I_{2^n}$.  The code space is ${\cal C}=\{\rv{\psi}\mid S\rv{\psi}=\rv{\psi}, \forall S\in {\cal S}\}.$  In other words, the code space  consists of all common eigenvectors of eigenvalue 1 of all operators in ${\cal S}$.  The Abelian group ${\cal S}$ can be specified by a set of generators: $g_1, \cdots, g_{n-k}$ and then ${\cal C}$ will have a dimension of $2^k.$ So each member in ${\cal S}$ is a product of some of the generators. So to check if $\rv{\psi}\in {\cal C}$, it is necessary and sufficient to check if $g_i\rv{\psi}=\rv{\psi}$ for each $i.$

 For ${\bf a}, {\bf b}\in \mathbb{F}_2^n$, $X^{\bf a}Z^{\bf b}$ represents $X_1^{a_1}Z_1^{b_1}\otimes \cdots \otimes X_n^{a_n}Z_n^{b_n}$. 
Each Pauli operator in ${\cal P}_n$ can be mapped to a binary vector: $P=i^kX^{\bf a}Z^{\bf b}\mapsto ({\bf a}, {\bf b})\in \mathbb{F}_2^{2n}.$ Especially, when $({\bf a}, {\bf b})$ is given, then $P$ is known, up to a phase factor. We denote this mapping by $r(\cdot):$ $r(P)=({\bf a}, {\bf b})$. Note for $P, Q\in {\cal P}_n$, if $P$ is mapped to $({\bf a}, {\bf b})$ and $Q$ is mapped to $({\bf c}, {\bf d})$, then $PQ$ will be mapped to $({\bf a}, {\bf b})+({\bf c}, {\bf d}),$ where the addition is coordinate-wise over $\mathbb{F}_2$. Using $XZ=-ZX$, it is easy to show that $P, Q$ commute if and only if ${\bf a}\cdot {\bf d}+{\bf b}\cdot {\bf d}=0$, where $\cdot$ is the standard inner product over $\mathbb{F}_2$.   Let $\Lambda=\left(\begin{array}{cc} 0 & I_n\\ I_n &0\end{array}\right)$. Then, this  commutation condition can be expressed as $({\bf a}, {\bf b})\Lambda ({\bf c}, {\bf d})^T=0.$ 

For stabilizer group ${\cal S}$ with generators $g_1, \cdots, g_t$, assume  $r(g_i)=({\bf a}_i, {\bf b}_i)$ (called the {\bf parity-check vector} of $g_i$). Then, $({\bf a}_i, {\bf b}_i)\Lambda ({\bf a}_j, {\bf b}_j)^T=0$ for every  $i, j\in [t].$  The set of vectors $r({\cal S})$ forms a linear subspace in $\mathbb{F}_2^{2n}$, generated by its basis $({\bf a}_i, {\bf b}_i), i=1, \cdots, t$.  Let ${\bf G}$ be the $t\times 2n$ matrix over $\mathbb{F}_2$ with the $i$th row being $({\bf a}_i, {\bf b}_i).$ It is called the {\bf parity-check matrix} of ${\cal S}$.  When ${\bf G}$ for ${\cal S}$ is known, then ${\cal S}$ is determined, up to the phase for each $g_i.$  If we want to determine an unknown ${\cal S}$, it is very useful to first find its  parity-check matrix ${\bf G}$. 

The group of Clifford operators of $n$-qubit consists of every unitary operator $U$ so that $U{\cal P}_n U^\dag={\cal P}_n$. That is, under the conjugate operation, it maps a Pauli operator to a (maybe different) Pauli operator.  For a stabilizer code ${\cal C}$ with stabilizer generators $g_1, \cdots, g_t$,  ${\cal C}'=\{U\rv{\psi}\mid \rv{\psi}\in {\cal C}\}$ is a stabilizer code with stabilizer generators $Ug_iU^\dag, i=1, \cdots, t.$ 

\subsection{Proof of Preparation Lemmas}
In this section, we present two lemmas that are useful to understand our attack. The first one gives some  simple  linear space properties. 

\vspace{.10in} \noindent {\bf Lemma \ref{le: cap}.}    {\em Let $\alpha_1, \cdots, \alpha_n, \beta_1, \cdots, \beta_s$ with $s\le n$ be linearly independent row vectors in a $2n$-dimensional linear space $V$ over field $F$. Let subspace $V_0=\langle \alpha_1, \cdots, \alpha_n\rangle$. For $b=1, \cdots, s$, let  $V_b$ be a variant space of  $V_0$ with basis vector $\alpha_b$ replaced by $\beta_b$.  Then, the following holds. 
\begin{itemize}
\item[1.]   $\cap_{i=0}^s V_i=< \alpha_{s+1}, \cdots, \alpha_n>.$  
\item[2.] For each $i$, if we  are given a  basis $(\alpha_{i1}, \cdots, \alpha_{in})$ of $V_i$, then  $\cap_{i=0}^s V_i$ can be computed in $O(sn^3)$ time by outputting   a basis  $\alpha_{s+1}', \cdots, \alpha_n'$ (s.t. $\cap_{i=0}^s V_i= <\alpha_{s+1}', \cdots, \alpha_n'>$). 
 \item[3.] In Item 2, we   can further find  $(\alpha_1', \cdots, \alpha_s')$ and $\beta_1', \cdots, \beta_s'$ in $O(sn^4)$ time with  $\beta_i'\in V_i$ so that  $(\alpha_1', \cdots, \alpha_n', \beta_1', \cdots, \beta_s')$ are linearly independent and $V_0=<\alpha_1', \cdots, \alpha_n'>$.  
\end{itemize}   
}         

\noindent {\bf Proof. } {\bf 1}. \quad If $\gamma \in V_0\cap V_1$, then there exists ${\bf x}, {\bf y}\in F^n$ so that 
\begin{align}
\alpha=\sum_{i=1}^n x_i\alpha_i=\sum_{i=2}^n y_i\alpha_i+y_1 \beta_{1}.
\end{align} 
So $\sum_{i=2}^n (x_i-y_i)\alpha_i+ x_1 \alpha_{1}-y_1 \beta_{1}=0$. The independence condition implies that $x_1=y_1=0$ and $x_i=y_i$ for $i>1$. 
So $\alpha=\sum_{i=2}^n x_i\alpha_i.$ Hence, $V_0\cap V_1=\langle \alpha_2, \cdots, \alpha_n\rangle$. Starting from this, we can easily use induction to  similarly show that $V_0\cap \cdots \cap V_i=\langle \alpha_{i+1}, \cdots, \alpha_n\rangle$. The case $i=s$ is our conclusion. 

\noindent {\bf 2}. \quad We first consider the problem $\Omega$: given two subspaces $U, W\subseteq F^{2n}$,  compute a basis of $U\cap W$, where a basis $u_1, \cdots, u_t$ for $U$ and a  basis $w_1, \cdots, w_d$ for $W$  are given. To solve this, we notice that for any $\gamma\in U\cap W$,  $\gamma=\sum_{i=1}^t x_i u_i=\sum_{i=1}^d y_iw_i$ for some row vectors ${\bf x}\in F^t$ and ${\bf y}\in F^d$. Finding  ${\bf x}$ and ${\bf y}$ is equivalent to solve the linear system:  $({\bf x}, {\bf y}) {{\bf u}\choose  -{\bf w}}=0$, where ${\bf u}$ (resp. ${\bf w}$) is the matrix with rows $u_1, \cdots, u_t$ (resp. rows $w_1, \cdots, w_d$).  This can be done by Gaussian elimination in $O(n^3)$ time. This will output a basis for the solution space: $({\bf x}_1, {\bf y}_1), \cdots, ({\bf x}_\ell, {\bf y}_\ell)$ with some $\ell$ (to be determined).   Hence, ${\bf x}_j{\bf u} \in U\cap W$ for $j=1, \cdots, \ell.$ They form the basis of $U\cap W;$  otherwise, there exists $\lambda_1, \cdots, \lambda_\ell\in F$ satisfying ${\bf 0}=\sum_{j=1}^\ell \lambda_j {\bf x}_j{\bf u}=(\sum_{j=1}^\ell \lambda_j{\bf x}_j){\bf u}$. Since $u_1, \cdots, u_t$ is a basis of $U$, every coordinate of $\sum_{j=1}^\ell \lambda_j{\bf x}_j$ must be zero. Thus, $\sum_{j=1}^\ell \lambda_j{\bf x}_j=0$.  Note that since ${\bf x}_i{\bf u}={\bf y}_i{\bf w}$ for each $i$, it follows that $(\sum_{j=1}^\ell \lambda_j {\bf y}_j){\bf w}=0$. We again have $\sum_{j=1}^\ell \lambda_j {\bf y}_j=0$ as  $w_1, \cdots, w_d$ is  a basis of $W.$ Hence,  $\sum_{j=1}^\ell \lambda_j ({{\bf x}_j,  {\bf y}_j})=0.$ But $({\bf x}_j, {\bf y}_j)$ for $j=1, \cdots, \ell$ is the basis for the solution space, it follows that $\lambda_j=0$ for every $j.$ Thus, we have proved that $\sum_{j=1}^\ell \lambda_j {\bf x}_j{\bf u}=0$ implies $\lambda_j=0$ for all $j$. Thus, ${\bf x}_j{\bf u}$ for $j=1, \cdots, \ell$ form a basis of $U\cap W$ and so $\ell=\dim(U\cap W)$.  We use $({\bf x}_1{\bf u}, \cdots, {\bf x}_\ell {\bf u})\leftarrow \Omega({\bf u}, {\bf w})$ to denote the $O(n^3)$ time  computation procedure. 

Then, we use $\Omega$ to iteratively compute $\cap_{i=0}^s V_i$. It starts with $U=V_0$ and $W=V_1$ (specified using their given basis). Compute a basis $(\gamma_1, \cdots, \gamma_\ell)\leftarrow \Omega(U, W)$ for $U\cap W$. Then, it defines $U=<\gamma_1, \cdots, \gamma_\ell)$ and $W=V_2$ and runs $\Omega$ again to compute a basis of $(V_0\cap V_1)\cap V_2$. Iterate this until it computes a basis for $\cap_{i=0}^s V_i.$  Define this basis $\alpha_{s+1}', \cdots, \alpha_n'$, where the rank $n-s$ has been asserted in item 1. Since $\Omega$ has been invoked $s$ times,  the time complexity is $O(sn^3)$. 

\noindent {\bf 3. } \quad $(\alpha_1', \cdots, \alpha_s')$ can be computed as follows.  
\begin{itemize}
\item Initialize $\Xi=\{\alpha_{s+1}', \cdots, \alpha_n'\}$ and $i=1$
\item For $j=1$ to $n$ do 
\begin{itemize}
\item If $\alpha_{0j}$ is independent of $\Xi$, then $\alpha_i':=\alpha_{0j}$ and add $\alpha_i'$ to $\Xi$ and $i=i+1$.  
\end{itemize}  
\item Output $(\alpha_1', \cdots, \alpha_s')$. 
  \end{itemize}
This algorithm is guaranteed to find $\alpha_1', \cdots, \alpha_s'$ as rank($V_0)=n$. This implies $V_0=<\alpha_1', \cdots, \alpha_n'>$. The independence "if" condition in the algorithm can be verified by checking if ${\bf x}{\alpha_{0j}\choose \Xi}=0$ has a non-zero solution of ${\bf x}$, where  we overload $\Xi$ as a matrix with  its member  vectors as its rows.   This check  can be done in $O(n^3)$ again and so $\alpha_1', \cdots, \alpha_s'$ can be found by enumerating $j$'s in $O(n^4)$ time.   Further, $(\beta'_1, \cdots, \beta_s')$ can be computed as follows. 
\begin{itemize}
\item Let $\Xi_1=\{\alpha_{1}', \cdots, \alpha_n'\}$ and $i=1$
\item For $j=1$ to $n$ do (unless $i>s$) 
\begin{itemize}
\item If $\alpha_{ij}$ is independent of $\Xi_1$, then $\beta_i':=\alpha_{ij}$ and $i=i+1$ and reset $j=1$.  
\end{itemize}  
\item Output $(\beta_1', \cdots, \beta_s')$. 
  \end{itemize}
Since $V_i=<\{\alpha_j\}_{j=1, j\ne i}^n, \beta_i>=<\alpha_{i1}, \cdots, \alpha_{in}>$, there must exist some $j$ so that $\alpha_{ij}=\sum_{j'=1, j'\ne i}^n \lambda_{j'} \alpha_{j'}+\lambda_i\beta_i$ for some $\lambda_i\ne 0.$  Further, since $\beta_i$ is independent of $(\alpha_1, \cdots, \alpha_n)$ (i.e., including $\alpha_i$), $\alpha_{ij}$ is also independent  of $\Xi_1.$ Thus, $\beta_{i}'$ can always be found. Further, the independence of $(\alpha_1, \cdots, \alpha_n, \beta_1, \cdots, \beta_s)$ implies the independence of $(\alpha_1', \cdots \alpha_n', \beta_1', \cdots, \beta_s')$. Clearly as above, finding one $\beta_i'$ needs $O(n^4)$ time and so finding $(\beta_1', \cdots, \beta_s')$ takes $O(sn^4)$ time.     $\hfill\square$ 

\vspace{.05in} Next, we give two simple results concerning the stabilizer code. 

\vspace{.10in} \noindent {\bf Fact \ref{fact: ind}.}   {\em Let $U$ be a Clifford unitary and $g_i=UZ_iU^\dag$ for $i=1, \cdots, n$ and $A_i=UX_iU^\dag$ for $i=1, \cdots, s$. Then,  $g_1, \cdots, g_n, A_1, \cdots, A_s$ are linearly independent. }  

\noindent {\bf Proof. } Otherwise, there exists  ${\bf a}\in \mathbb{F}_2^{n}$ and ${\bf b}=\mathbb{F}_2^s$ so that $\prod_{i=1}^n g_i^{a_i}\cdot \prod_{j=1}^s A_j^{b_j}=\mu I$ with some complex unit factor $\mu.$  So $U\prod_{i=1}^n Z_i^{a_i}\cdot \prod_{j=1}^s X_j^{b_j}U^\dag=\mu I$. Both sides do  left multiplication  by $U^\dag$ and right multiplication by $U$. This is equivalent to 
$\prod_{i=1}^n Z_i^{a_i}\cdot \prod_{j=1}^s X_j^{b_j}=\mu I. $ Since $r(X_1), \cdots, r(X_s), r(Z_1), \cdots, r(Z_n)$ are linearly independent, this implies that $a_i=b_j=0$ for each $i, j.$  $\hfill\square$

\vspace{.10in} \noindent {\bf Lemma  \ref{le: basisG}.} {\em Let $U$ be a $n$-qubit Clifford unitary  and $g_i=UZ_iU^\dag$ for $i=1, \cdots, n$ and $A_i=UX_i U^\dag$ for $i=1, \cdots, s$.  Let $\rv{\theta_i}=\rv{0^{i-1}}\rv{+}_i\rv{0^{n-i}}$ for $i=1, \cdots, s$ and $\rv{\theta_0}=\rv{0^n}.$  Then, the following holds. 
\begin{itemize}
\item[1.] The stabilizer group for $U\rv{\theta_i}$ is ${\cal S}_i:=< \{g_j\}_{j=1, j\ne i}^n, A_i> $ for $i\ge 0$, where $A_0=I.$ 
\item[2.]  The stabilizer group ${\cal S}'$ for the code spanned by $\{U\rv{\theta_i}\}_{i=0}^s$ and the stabilizer group ${\cal S}$ for the code spanned by $\{U\rv{m}\rv{0^{n-s}}\}_{m\in \{0, 1\}^s}$ both are $< g_{s+1}, \cdots, g_n>$. 
\item[3.] 
    If ${\bf G}$ is the parity-check matrix of ${\cal S}$ and ${\bf G}_i$ is the parity check matrix of ${\cal S}_i$, then ${\cal L}^{\mbox{\tiny row}}({\bf G})=\cap_{i=0}^s {\cal L}^{\mbox{\tiny row}}({\bf G}_i)$, where ${\cal L}^{\mbox{\tiny row}}(A)$ of a matrix $A$  is the linear space spanned by the rows of $A$.   
\end{itemize}
}

\noindent {\bf Proof. } {\bf 1. }  Since the stabilizer group of $\rv{\theta_i}$ is $<\{Z_j\}_{j=1, j\ne i}^n, X_i>$ (where $X_0=I$ by default as the 0th qubit does not exist), we know that $U\rv{\theta_i}$ has the stabilizer group 
${\cal S}_i=<\{UZ_iU^\dag\}_{j=1, j\ne i}, UX_iU^\dag>$.  

\noindent {\bf 2} and {\bf 3. }  First, $\{\rv{m}\rv{0^{n-s}}\}_{m\in \{0, 1\}^s}$ is a stabilizer code with  $<Z_{s+1}, \cdots, Z_n>$ as its stabilizer group.  Hence, $\{U\rv{m}\rv{0^{n-s}}\}_{m\in \{0, 1\}^s}$ is a stabilizer code with the stabilizer group ${\cal S}=<g_{s+1}, \cdots, g_n>$.  Let $\alpha_i=r(UZ_iU^\dag)$ for $i=1, \cdots, n$ and $\beta_j=r(UX_jU^\dag)$ for $j=1, \cdots, s$. Then, ${\cal L}^{\mbox{\tiny row}}({\bf G})=<\alpha_{s+1}, \cdots, \alpha_n>$.  

Assume ${\bf G}'$ is a parity-check matrix  (not unique) of ${\cal S}'$. Since ${\cal S}'$ stabilizes all $U\rv{\theta_i}$, ${\cal S}'=\cap_{i=0}^s {\cal S}_i$ and hence ${\cal L}^{\tiny \mbox{low}}({\bf G}')=\cap_{i=0}^s {\cal L}^{\tiny \mbox{low}}({\bf G}_i).$   On the other hand, from item 1 of the current lemma, ${\cal L}^{\mbox{\tiny row}}({\bf G}_i)=<\{\alpha_j\}_{j=1, j\ne i}^n, \beta_i>$, where $\beta_0=0$ by default for consistency.  By Lemma  \ref{le: cap}(1), we know $\cap_{i=0}^s {\cal L}^{\mbox{\tiny row}}({\bf G}_i)= <\alpha_{s+1}, \cdots, \alpha_{n}>,$ where the independence condition (of Lemma \ref{le: cap}) follows from Fact \ref{fact: ind}. Therefore, ${\cal L}^{\mbox{\tiny row}}({\bf G}')=<\alpha_{s+1}, \cdots, \alpha_n>$.  

We have proved that ${\cal L}^{\mbox{\tiny row}}({\bf G})={\cal L}^{\mbox{\tiny row}}({\bf G}')=<\alpha_{s+1}, \cdots, \alpha_n>=\cap_{i=0}^s {\cal L}^{\mbox{\tiny row}}({\bf G}_i)$.  Further,  for each $j\ge s+1$,  $g_j\in {\cal S}_i$ for any $i\le s$. 
So $g_j\in {\cal S}'$, for $j=s+1, \cdots, n.$  Since $r(g_j)=\alpha_j$ and $-I\not\in {\cal S}'$ (a code containing stabilizer $-I$ can  not contain a non-zero codeword), $g_j$ is the only element in ${\cal S}'$ with $r(g_j)=\alpha_j$.  From ${\cal L}^{\mbox{\tiny row}}({\bf G}')=<\alpha_{s+1}, \cdots, \alpha_n>$, we have  ${\cal S}'=<g_{s+1}, \cdots, g_n>$, which is ${\cal S}$.        The result follows. $\hfill\square$

\section{Nonce} \label{app: nonce} 

 In the classical  authentication, nonce is an element to avoid the replay attack.  In Ethereum, the nonce of an account is the number of transactions sent from this account. The signature generation of the transaction will take  this nonce as part of its input. After that,  it increases by one. In TLS, the MAC field is generated with the TLS sequence number as part of  input to guarantee the uniqueness of the input in  the current session. In both cases, the message is concatenated with a nonce (or sequence number) before being authenticated. Since the nonce (or sequence number) is known to the receiver, the replay attack is   avoided. In our model, we assume that a unique {\em classical} nonce is known to both sender and receiver before authenticating a message. We do not specify  how a nonce is  initialized and how it evolves. But we require that  {\em within the lifetime of the shared secret key between sender and receiver, the nonce at the sender is unique and the nonce at the receiver is also unique}. Especially, if a receiver receives an authentication message with a previously checked   nonce, it will simply reject without verification; if a sender receives a request to generate an authentication message for a previously  used  nonce, it will simply ignore it.

With this convention in mind,  sender and receiver in a particular session can do the following to evolve the nonce (but our security model does not depend on it).
\begin{itemize}
\item[1.] Initially, sender chooses a random number $r_s\in \{0, 1\}^{\nu/3}$ and receiver chooses a random number $r_v\in \{0, 1\}^{\nu/3}$, sending his number to each other. The nonce is initially defined as  $r_s|r_v|0^{\nu/3}$ and later for each message it increases by 1. But keep in mind: if adversary intervenes, sender and receiver could see a different initial nonce. That is, the exchange of $r_s$ and $r_v$ is not authenticated.

 \item[2.] Our uniqueness restriction at sender and receiver seems to require the sequential communication when authenticating multiple messages. But it is not necessary. We can adopt the TCP-like strategy. The receiver maintains a file for  nonces of   window size $w$ to record the status of the nonces with    $nonce_c$ the first entry and $nonce_c+w-1$ the last entry. That is, $nonce_c$ represents  the lower bound of currently acceptable   nonces. Whenever receiving an authentication message with nonce $r$, it checks if $nonce_c\le r< nonce_c+w$ holds and $r$ has not been processed so far. If it does not hold, it rejects; otherwise, it verifies the authentication message and marks nonce $r$ as ``used''. If $r=nonce_c$, update $nonce_c=nonce_c+1.$ If the receiver has a large memory, we can set $w=\infty. $ This means that the protocol can be completely asynchronous. This allows a relay or  adversary to delay an authentication message arbitrarily  long before delivery.  
     
 \item[3.] If a quantum message of nonce $nonc_c$ is lost (e.g., by observing that authentication message with this nonce has not been  received after a timeout), it advances $nonce_c=nonce_c+1$.  This could happen if an adversary intercepts the  message and chooses not to deliver.   Note that we cannot expect the sender to retransmit a lost   message because the sender generally does not have a copy for it, due to the no-cloning theorem.
 \item[4.] When sender and receiver are out of this moderate synchronization, they re-initialize the nonce as in item 1.

\end{itemize}

\noindent{\bf Remark. } It is important that the nonce evolving procedure is not authenticated. Sender can have an initial nonce $nonce$ and receiver can have  $nonce'$. But when an adversary asks the sender to generate an authentication message, the sender   will use $nonce$; when it sends this (maybe modified) authentication message with $nonce$ to the receiver, the receiver  will might find $nonce$ invalid (e.g., out of nonce window).  But certainly, our  security model allows this type of attack.

\end{document}